\documentclass[11pt]{article}
\pdfoutput=1
\usepackage{jheppubmod}
\usepackage[punctsep]{collref}
\usepackage{graphicx}
\usepackage{amssymb}
\usepackage{bbm}
\usepackage{microtype}
\usepackage{mathrsfs}
\usepackage{amsmath,amssymb,mathtools}
\usepackage{slashed}
\usepackage{hyperref}
\usepackage{circuitikz}
\usepackage{caption}
\usepackage{xcolor}
\usepackage{dsfont}
\usepackage{verbatim}
\usepackage{subfig}
\usepackage{amsmath,amssymb,amscd,amsfonts,mathtools,csquotes}
\usepackage{xifthen}
\usepackage{xcolor}
\usepackage{soul}
\definecolor{markgreen}{RGB}{230,243,230}
\definecolor{darkolivegreen}{rgb}{0.33, 0.42, 0.18}
\definecolor{darkpastelgreen}{rgb}{0.01, 0.75, 0.24}
\DeclareMathOperator{\Tr}{Tr}

\usepackage[toc,page]{appendix}
\usepackage{epsfig}
\usepackage{epstopdf}
\usepackage{latexsym}
\usepackage{graphicx}
\usepackage{booktabs}
\usepackage{bbm}
\usepackage{color}
\usepackage{physics}
\usepackage{tensor}
\usepackage{verbatim}
\usepackage{subfig}
\usepackage{tikz}
\usepackage{ifthen}
\usepackage{array}
\usetikzlibrary{matrix}
\usetikzlibrary{decorations.markings,calc,shapes,decorations.pathmorphing,patterns,decorations.pathreplacing,arrows,arrows.meta}
\usetikzlibrary{positioning}
\usepackage{hyperref}
\usetikzlibrary{patterns}
\usetikzlibrary{positioning}
\newdimen\mydim
\pdfoutput=1
\makeatletter
\def\@fpheader{\relax}

\newcommand*{\ov}[1]{
  $\m@th\overline{\mbox{#1}}$
}
\newcommand*{\ovA}[1]{
  $\m@th\overline{\mbox{#1}\raisebox{3mm}{}}$
}
\newcommand*{\ovB}[1]{
  $\m@th\overline{\mbox{#1\rule{0pt}{3mm}}}$
}
\newcommand*{\ovC}[1]{
  $\m@th\overline{\mbox{#1\strut}}$
}
\newcommand*{\ovD}[1]{
  $\m@th\overline{\mbox{#1\vphantom{\"A}}}$
}
\newcommand*{\ovE}[1]{
  $\m@th\overline{\raisebox{0pt}[1.2\height]{#1}}$
}
\newcommand*{\ovF}[1]{
  $\m@th\overline{\raisebox{0pt}[\dimexpr\height+1mm\relax]{#1}}$
   Package `calc' can be used as alternative for `\dimexpr'.
}
\newcommand*{\ovG}[1]{
  $\m@th\overline{\raisebox{0pt}[\dimexpr\height+1mm\relax]{#1\vphantom{A}}}$
}
\makeatother
\newboolean{showcomments}
\setboolean{showcomments}{false}
\newcommand\rem[1]{\ifthenelse{\boolean{showcomments}}{{#1}}{}}
\newcommand{\be}{\begin{equation}}
\newcommand{\ee}{\end{equation}}

\usepackage{xifthen}
\newcommand{\dalembert}[1][]{\ifthenelse{\isempty{#1}}{\Box}{#1\Box}}
\usetikzlibrary{decorations.pathmorphing}
\tikzset{snake it/.style={decorate, decoration=snake}}

\newcommand{\Rint}{{\int_{-\infty}^{\infty}}}

\title{\Large Fermion-Monopole Scattering: From Instantons to Rotor and Back}
\author{Hao Geng$^{a}$, Zekai Wang$^{b}$}
\affiliation{$^{a}$Gravity, Spacetime, and Particle Physics (GRASP) Initiative, Harvard University, 17 Oxford St., Cambridge, MA, 02138, USA.}
\affiliation{$^{b}$Department of Physics, Harvard University, 17 Oxford St., Cambridge, MA, 02138, USA.}
\emailAdd{haogeng@fas.harvard.edu, zekai$\_$wang@g.harvard.edu}

\abstract{It has recently been confirmed that Abelian instantons and the fermion-rotor model produce the same anomalous Callan-Rubakov correlators in the weak-coupling and low-energy limit. Their relation is less clear for single-fermion scattering, where the monopole unitarity puzzle concerns the identity of the outgoing state. We extend the Abelian instanton analysis from a Dirac monopole to a smooth 't Hooft-Polyakov monopole. The resulting gauge-invariant low-energy theory retains both the photon and the dynamical phase of the W-boson condensate inside the monopole core. In the weak-coupling and point-core limit, we exhibit SU(2) instantons that reduce to winding configurations of the compact rotor, with matching effective actions and fermion zero-mode wavefunctions. We call these configurations \textit{isorotation instantons}. Both the instantons and the winding rotor configurations are on shell even in the absence of fermion insertions. In both descriptions, the fermion zero modes generate the 't Hooft vertices responsible for the anomalous Callan-Rubakov correlators. We also construct an explicit dictionary between rotor operators and operators in the gauge-invariant theory. The rotor twist combines the phase of the W-boson condensate at the time the fermion crosses the core with a Wilson line along its outgoing trajectory. Only the zero-winding sector contributes to the twist-dressed fermion two-point function, which reduces to the free chiral propagator in the weak-coupling and low-energy limit. This dictionary gives an explicit four-dimensional uplift of the twist-dressed outgoing fermion. The non-instantonic two-point function resolves the monopole unitarity puzzle while preserving electric charge and flavor quantum numbers.}

\begin{document}
\maketitle
\flushbottom
\pagebreak

\section{Introduction}
A magnetic monopole can catalyze fermion-number violation even when the wavelength of the incident fermion is much larger than the core radius~\cite{Rubakov:1981rg,Rubakov:1982fp,Callan:1982ah,Callan:1982au}. The lowest angular momentum channel gives the fermion access to the core. In this channel, the magnetic field ties the direction of propagation of a massless fermion to its electric charge. For a minimally charged 't Hooft-Polyakov monopole in the $SU(2)$ gauge theory considered here, an incoming fermion has electric charge $-\frac{e}{2}$, while the outgoing fermion of the same flavor has electric charge $+\frac{e}{2}$. If the monopole is not excited by the very low-energy incoming fermion, the electric charge seems to be not conserved in this process. An outgoing anti-fermion has the same electric charge as an ingoing fermion, but for more than two flavors it transforms in a flavor representation inequivalent to that of the incoming fermion. How can a single incident fermion scatter into a state with both its electric charge and its flavor conserved? This is the monopole unitarity puzzle \cite{callan_monopole_nodate} .

One way to approach the unitarity puzzle is to ask how to construct the outgoing fermion state. In the amplitude approach, the angular momentum carried by an electrically charged object and a magnetically charged object gives the pair a helicity that enters the construction of multiparticle states~\cite{Csaki:2020inw,Csaki:2020yei,Csaki:2021ozp,Csaki:2022ebw,Csaki:2022tvb,Khoze:2023kiu}. A different proposal places the outgoing fermion in a twisted sector, with a topological defect connecting it to the monopole~\cite{vanBeest:2023dbu,vanBeest:2023mbs}. In Polchinski's fermion--rotor model~\cite{Polchinski:1984uw}, the rotor itself can supply this dressing~\cite{Loladze:2024ayk,Loladze:2025jsq}. A related description lets the fermion Fock space depend on the rotor angle~\cite{Hamada:2022eiv} and admits an explicit construction of a rotor-dressed semiton~\cite{Hamada:2026jgj}. Other studies follow electric charge into the monopole core~\cite{Brennan:2023tae}, determine the energies of dyonic bound states~\cite{Hook:2024vhf}, or study scattering from dynamical dyons and rotors~\cite{Bogojevic:2024kch,Bogojevic:2024xtx,Koundouros:2026rnb}. For the anomalous Callan--Rubakov amplitudes, a complementary approach identifies the Abelian gauge configurations whose fermion zero modes generate the correlators~\cite{Csaki:2024ajo}. For related work on boundary scattering and topological defects, see~\cite{Tachikawa:2026cxd,Arias-Tamargo:2026urw,Wei:2026fsn,Arias-Tamargo:2026kbv,Ohmori:2026tip,Cordova:2026dtw,Chen:2023hmm,Wei:2025zyd,Copetti:2024rqj,Copetti:2024dcz,Shimamori:2025ntq,Ueda:2025ecm,Antinucci:2026uuh,OBrien:2026bje}, and for a twistorial description of scattering from line defects, see~\cite{Garner:2023izn,Garner:2024tis}. See also \cite{Khoze:2026ueo,Tong:2026apr} for the recent works. The broader literature includes studies of generalized symmetries and their phases~\cite{Wiesiolek:2022oeb,Chen:2023czk,Bah:2025zzk,Bartsch:2026wqq,Cordova:2023ent,Sun:2023xxv,Cordova:2023bja,Antinucci:2023ezl,Nagoya:2023zky,Choi:2023vgk,Nagoya:2024gtq,Kan:2024fuu,Brennan:2023kpw,DelZotto:2024tae,Nardoni:2024sos,Copetti:2024onh,Copetti:2026ncv,Harder:2026csj,Bhardwaj:2023idu,Bhardwaj:2023bbf,Bhardwaj:2024qrf,Bhardwaj:2024ydc,Wen:2025thg,Lu:2025rwd}, applications to particle physics~\cite{Khoze:2024hlb,Bolognesi:2024kkb,Candela:2025gwp,Craig:2026rdf,Cordova:2023her,Cordova:2024ypu,DelZotto:2024ngj,Delgado:2024pcv,Platschorre:2025byo,Choi:2025vxr,Hong:2025qbw,Choi:2026oqz,Li:2024nuo,Koren:2024xof,Delgado:2026lwj,Cordova:2022ieu,Heidenreich:2023pbi}, and developments in other field theories~\cite{Cvetic:2023pgm,Gould:2024yzt,Gutperle:2024vyp,Bharadwaj:2024gpj,Zeng:2024tuq,Xu:2025hfs,Zakharov:2026nly,Lu:2026itw,Sarma:2026bqi,Davighi:2023mzg,Berean-Dutcher:2025ohp,Derda:2025flq,Tizzano:2026rgr,Aharony:2023amq,Kristjansen:2024map,Freivogel:2026ujn,ihojin:2025pjj,Guo:2026mcc}. Reviews and introductions can be found in~\cite{Bhardwaj:2023kri,Shao:2023gho,Galati:2023yxy,Choi:2024bcq,Rizi:2024gsj,Schafer-Nameki:2024wvw,McCullough:2024evr,RiedelGarding:2025vqd,Kaidi:2026urc,Onder:2024vmb}. In fact, the above proposals for the massless fermion-scattering process are recently unified in \cite{Geng:2026xob}, and they are found to be mutually consistent with each other.

Polchinski's fermion-rotor model describes this exchange of electric charge through a compact collective coordinate of the monopole~\cite{Polchinski:1984uw}. This compact collective coordinate is conventionally called a rotor. A fermion passing through the core acquires a phase set by the rotor angle at the time of passage. In the infrared, the corresponding rotor operator acts as a twist on the outgoing fermion~\cite{Loladze:2024ayk,Loladze:2025jsq,Geng:2026xob}, as anticipated from the proposal that the outgoing state belongs to a twisted sector~\cite{vanBeest:2023dbu,vanBeest:2023mbs}. A long-standing puzzle regarding this result of the rotor dressed outgoing fermions is about the energy conservation. This is because an isolated compact rotor has an energy gap of order $e^2 m_{W}$, which could be much higher than the energy of the ingoing fermion. This puzzle is recently resolved in \cite{Geng:2026xob}. The same rotor also enters the Callan--Rubakov amplitude. Its angle can wind around the Euclidean time circle, and the fermion zero modes in a winding background generate the anomalous fermion correlators~\cite{Geng:2026xob} that describes the Callan-Rubakov processes.

In a low energy effective description that the monopole is described by a 't Hooft line in $U(1)$ gauge theory with a dynamical photon field, the anomalous fermion correlators were computed in \cite{Csaki:2024ajo}. It was found in \cite{Csaki:2024ajo} that some instanton-like configurations of the photon field are the underlying mechanism for these anomalous correlators. These configurations were called \textit{Abelian instantons} in \cite{Csaki:2024ajo}. In fact, it was found in \cite{Geng:2026xob} the Abelian instantons and the winding configurations of the quantum mechanical rotor give exactly the same anomalous fermion correlators in the weak-coupling limit $e\rightarrow0$. However, these Abelian instanton configurations are constraint instantons and they are, in turn, stabilized by the fermion insertions. This is in contrast to the winding rotor configurations, which are stable saddles by themselves. This motivates the following questions: what is the relation between these two descriptions? And what is the twist operator which is missed in Abelian instanton calculation? 

To answer these questions, we study the $SU(2)$ 't Hooft-Polyakov monopole \cite{tHooft:1974kcl,Polyakov:1974ek} in the BPS limit coupled to an even number $N_f$ of massless left-handed $SU(2)$ fermion doublets.
At energy scale $E\ll m_W$ we hold the BPS profiles fixed and retain both the photon $a_\mu$ and the phase $\theta$ of the charged $W$-boson field as dynamical fields in the $s$-wave sector. These are the correct degrees of freedom in the low-energy regime, because in the 't Hooft-Polyakov monopole background the $W$-boson is massive outside the monopole core and it becomes condensed inside the monopole core. The monopole core is of size $m_{W}^{-1}$, so in the low-energy limit the monopole is a point like object. Thus, the 't Hooft-Polyakov monopole is really a localized $W$-boson condensation and the $W$-boson is only dynamical inside the core, and the phase $\theta$ captures its low-energy dynamics.

We find that when the phase $\theta$ winds around the Euclidean time circle, it sources a radial electric field. The resulting instanton configurations solve the equations of motion of the gauge field even in the absence of any fermion insertions. This is the key distinction between the UV-complete 't Hooft-Polyakov monopole we study in this paper and the Dirac monopole considered in \cite{Csaki:2024ajo}, as in the latter case there is no $W$-boson and so no $\theta$. Our on-shell gauge field configurations in fact fully reduce to the winding rotor configurations in \cite{Geng:2026xob}.  We call these instanton configurations \textit{isorotation instantons}.  We perform a careful analysis of these isorotation instantons, the fermion zero modes sourced by them, and the corresponding anomalous fermion correlators. We found that the result and every ingredient in the weak-coupling limit $e\rightarrow0$ fully reduce to those for the winding rotor configurations in the fermion-rotor model in \cite{Geng:2026xob}. We also carefully check some of the proposals in \cite{Csaki:2024ajo}. We confirm and improve some of their results. 

Furthermore, we analyze the Heisenberg time-evolution of a single incoming fermion through the monopole core in our gauge theory description. We find that outgoing fermions are attached to a Wilson line segment along the outgoing trajectory, who ends on the phase field $\theta$ at the core at the time of passage of the fermion operator. We find that this composite operator exactly reduces to the twist operator in the rotor description \cite{Loladze:2024ayk,Loladze:2025jsq,Geng:2026xob} with the symmetry properties correctly captured. Thus, it should be taken as the explicit 4d uplift of the proposed resolution to the monopole unitarity puzzle in \cite{Maldacena:1995pq,vanBeest:2023dbu,vanBeest:2023mbs,Loladze:2024ayk,Loladze:2025jsq} that the outgoing fermion is dressed by twist line connecting it back to the monopole core. We also compute the relevant two-point functions of the incoming fermion with an inverse twist line dressed outgoing fermion. In the weak-coupling, point-core limit the result is the free chiral propagator, diagonal in flavor matching \cite{Loladze:2025jsq}. Therefore, the pole and its residue of this two point function give the amplitude for propagation into the proposed dressed channel. In our calculation retaining all relevant gauge fields, it is clear that this two-point function is not instantonic, unlike the anomalous fermion correlators for the Callan-Rubakov effect. We emphasize that even though this two-point function and the anomalous fermion correlators are mediated by different gauge field configurations, they are not inconsistent interpretations about the fermion-monopole scattering process. However, it is an interesting questions to understand their detailed relationship. This resolves a long-standing puzzle in the literature regarding the fate of the outgoing fermion in fermion-monopole scattering. 

This paper is organized as follows. In Sec.~\ref{sec:directanalysisi}, we perform a direct analysis of the monopole catalysis retaining all relevant gauge fields without reducing to the rotor as in \cite{Geng:2026xob}. This provides a UV-completion of the Abelian instanton proposal in \cite{Csaki:2024ajo}. We find that as opposed to the Dirac monopole considered there, the UV-completion allows on-shell gauge field configurations that induce the monopole catalysis which we call isorotation instantons. In Sec.~\ref{sec:reducetorotor}, we provide an explicit matching between the analysis in Sec.~\ref{sec:directanalysisi} and the fermion-rotor model analysis of the monopole catalysis in \cite{Geng:2026xob}. In Sec.~\ref{sec:resolveunitaritypuzzle}, we provide the gauge theory resolution of the monopole unitarity puzzle and match it to the various proposals in \cite{Maldacena:1995pq,vanBeest:2023dbu,vanBeest:2023mbs,Loladze:2024ayk,Loladze:2025jsq}. We conclude our paper with discussions in Sec.~\ref{sec:conclusion}. Appendix.~\ref{sec:derivation1}, Appendix.~\ref{sec:derivation2}, Appendix.~\ref{sec:derivation3} and Appendix.~\ref{sec:derivation4} contain the technical derivations of some results that we will use in the main text.
\\
\\
\textbf{Note Added}: \textit{During the final stage of this work, we are notified about the work \cite{Csaki:2026pyv}, which also gives an $SU(2)$ extension of the Abelian instanton called the sourced instanton. This work overlaps with part of our Section.~\ref{sec:directanalysisi}.}

\section{Instantons around the 't Hooft-Polyakov Monopole}\label{sec:directanalysisi}

In this section, we study the Callan--Rubakov effect directly in the four-dimensional $SU(2)$ chiral gauge theory. Our aim is to identify the field configurations responsible for the anomalous fermion correlators obtained in the fermion--rotor model~\cite{Geng:2026xob}. In the core of a smooth 't Hooft--Polyakov monopole, the phase of the charged $W$-boson condensation is dynamical and it can wind around the Euclidean time circle. This winding sources a radial electric field and gives a finite-action instanton solution to the equations of motion of the gauge field even in the absence of fermion insertions. This property distinguishes the UV-complete ’t Hooft–Polyakov monopole from the Dirac monopole considered in \cite{Csaki:2024ajo}. However, in both descriptions, the anomalous fermion correlators arise when the fermion insertions saturate the instanton’s fermion zero modes.

The results in this section are important for us. In Sec.~\ref{sec:reducetorotor}, we show how these instantons and their fermion zero mode wavefunctions reduce to those of the winding rotor configuration we studied in \cite{Geng:2026xob}. We then use this correspondence in Sec.~\ref{sec:resolveunitaritypuzzle} to express the twist dressing of the outgoing fermion in terms of the photon and the phase of the localized $W$-boson condensation inside the monopole core. This gives a four-dimensional realization of the proposed resolution of the monopole unitarity puzzle in \cite{vanBeest:2023dbu,vanBeest:2023mbs,Loladze:2024ayk,Loladze:2025jsq}.

\subsection{The Full Theory and an Equivalent Description}
Following \cite{Geng:2026xob}, we consider a minimally charged BPS 't Hooft--Polyakov monopole sitting at the origin $r=0$, coupled to an even number $N_f$ of massless left-handed $SU(2)$ fermion doublets. Outside the monopole, the expectation value $v$ of the adjoint Higgs field breaks $SU(2)$ to $U(1)$ and gives the $W$-boson a mass $m_W=ev$. In the unitary gauge, the neutral component $\bar A^3_\mu$ of the monopole background is the Dirac monopole potential, and the $W$-boson has a radial profile $g(r)=\frac{m_Wr}{\sinh(m_Wr)}$. Since $g(0)=1$ and $g(r)$ decays exponentially for $m_Wr\gg1$, the $W$-bosons are locally condensed inside the monopole core. Therefore, the $W$-boson is massive outside the monopole and condensed inside the monopole. This is important for the identification of the relevant low-energy degrees of freedom.

At energies $E\ll m_W$, we keep the BPS profiles as a background and allow the phase $\theta$ of the charged $W$-boson field and the photon $a_\mu$ to be dynamical. We are interested in the $s$-wave sector. Thus, we have the following expansions of the $SU(2)$ gauge fields
\begin{equation}
    W^\pm_\mu=e^{\pm i\theta(t,r)}\bar W^\pm_\mu\,,
    \qquad A^3_\mu=\bar A^3_\mu+a_\mu\,,
    \qquad a=a_\mu dx^{\mu}=a_t(t,r)\,dt+a_r(t,r)\,dr\,.\label{eq:originalexpansion}
\end{equation}
Under the residual $U(1)$ gauge transformation $a_\mu\to a_\mu+\partial_\mu\delta$, the phase transforms as $\theta\to\theta-e\delta$. Thus, gauge invariance implies that the kinetic term of $\theta(t,x)$ must involve the gauge invariant combination $\partial_\mu\theta+ea_\mu$, weighted by the radial profile of the $W$-boson condensation. Integrating over the spherical angles gives the radial gauge Lagrangian
\begin{equation}
\begin{split}
\mathcal{L}_{\text{gauge}}&=\int r^2 d\Omega\Bigg[-\frac{1}{4}(\partial_{\mu}a_{\nu}-\partial_{\nu}a_{\mu})(\partial^{\mu}a^{\nu}-\partial^{\nu}a^{\mu})-(\partial_{\mu}\theta+ea_{\mu})(\partial^{\mu}\theta+ea^{\mu})\bar{W}_{\nu}^{+}\bar{W}^{-\nu}\Bigg]\,,\\&=\int r^2 d\Omega\Bigg[-\frac{1}{4}(\partial_{\mu}a_{\nu}-\partial_{\nu}a_{\mu})(\partial^{\mu}a^{\nu}-\partial^{\nu}a^{\mu})-\frac{g^2(r)}{e^2r^2}(\partial_{\mu}\theta+ea_{\mu})(\partial^{\mu}\theta+ea^{\mu})\Bigg]\,,\\&=-\frac{4\pi r^2}{4}(\partial_{\mu}a_{\nu}-\partial_{\nu}a_{\mu})(\partial^{\mu}a^{\nu}-\partial^{\nu}a^{\mu})-\frac{4\pi g^2(r)}{e^2}(\partial_{\mu}\theta+ea_{\mu})(\partial^{\mu}\theta+ea^{\mu})\,.\label{eq:atheta}
\end{split}
\end{equation}
We notice that Equ.~(\ref{eq:originalexpansion}) in fact obeys the Gauss' law constraints from $W^{\pm}_0$ \cite{Geng:2026xob}, so it is a consistent reduction. Additionally, we have the fermion sector
\begin{equation}
\mathcal{L}_{\text{fermion}}=\sum_{f}\psi^{\dagger}_{f}(t,r)\begin{pmatrix}
i\partial_{t}-i\partial_{r} +\frac{e}{2}(a_{t}-a_{r}) &-i\frac{g(r)}{r}e^{-i\theta(t,r)} \\
i\frac{g(r)}{r}e^{i\theta(t,r)}  & i\partial_{t}+i\partial_{r} -\frac{e}{2}(a_{t}+a_{r})
\end{pmatrix}\psi_{f}(t,r)\,,\label{eq:Lfermion}
\end{equation}
which interacts with the 2d photon and $\theta(t,r)$. In \cite{Geng:2026xob}, we studied the above system in the $e\rightarrow0$ limit by focusing on the coupling between the fermion and the zero modes sector of the 2d photon $a_{\mu}(t,r)$ and the $W$-boson phase $\theta(t,r)$. This is because the effects of other modes are suppressed by the coupling $e$ and can therefore be ignored in the $e\rightarrow0$ limit.

The off-diagonal terms in Equ.~(\ref{eq:Lfermion}) play an important role inside the monopole core by providing the charge depositing boundary condition for the fermions, and they can be ignored outside the core. This is because the function $\frac{g(r)}{r}$ goes to $\frac{1}{r}$ as $m_{W}r\rightarrow0$ and decays as $e^{-m_{W}r}$ as $m_{W}r\rightarrow\infty$. Following \cite{Geng:2026xob}, in this subsection we first construct an equivalent theory in which the same boundary condition for the fermions is dynamically imposed, with the IR properties of the fermions correctly captured. Then we will analyze the Abelian instantons in the context of \cite{Csaki:2024ajo} in this equivalent theory in the following subsections. Instead of a Dirac monopole, we are dealing with a genuine 't Hooft-Polyakov monopole, which enables a direct reduction to the analysis that used the fermion-rotor model in \cite{Geng:2026xob}.

To get the equivalent theory, let's first analyze the Heisenberg time-evolution of the fermions from Equ.~(\ref{eq:Lfermion})
\begin{equation}
    \begin{pmatrix}
i\partial_{t}-i\partial_{r} +\frac{e}{2}(a_{t}-a_{r}) &-i\frac{g(r)}{r}e^{-i\theta(t,r)} \\
i\frac{g(r)}{r}e^{i\theta(t,r)}  & i\partial_{t}+i\partial_{r} -\frac{e}{2}(a_{t}+a_{r})
\end{pmatrix}\begin{pmatrix}\psi_{f,1}(t,r)\\\psi_{f,2}(t,r)\end{pmatrix}=0\,.\label{eq:diracequ}
\end{equation}
We are interested in the scattering modes of the fermions with energy $E\ll m_{W}$. Following \cite{Geng:2026xob}, let's analyze Equ.~(\ref{eq:diracequ}) in different regimes of $r>0$ and match the results.
\begin{itemize}
    \item\textbf{The near core regime $r\ll m_{W}^{-1}$}:
    
    In this regime, we can ignore the time variation. Therefore, we have
    \begin{equation}
        \psi_{f}(t,r)\sim \tanh\frac{m_{W}r}{2}e^{-\frac{ie}{2}\int_{0}^{r}a_{t}(t,s)ds}\begin{pmatrix}e^{-i\big(\frac{\theta(t,r_{m})}{2}-\frac{e}{2}\int_{0}^{r}a_{r}(t,s)ds\big)}\\-e^{i\big(\frac{\theta(t,r_{m})}{2}-\frac{e}{2}\int_{0}^{r}a_{r}(t,s)ds\big)}\end{pmatrix}C(t)\,,
    \end{equation}
    where $m_{W}r_{m}\ll1$.
    \item \textbf{The asymptotic regime $E^{-1}\ll r$}:
    
    In this regime, we can ignore the off diagonal terms in Equ.~(\ref{eq:diracequ}). Thus, we have
   \begin{equation}
    \psi_{f}(t,r)=\begin{pmatrix}
       e^{-\frac{ie}{2}\int_{0}^{r}\big(a_{t}-a_{r}\big)(t+r-s,s)ds} F(t+r)\\e^{-\frac{ie}{2}\int_{0}^{r}\big(a_{t}+a_{r}\big)(t-r+s,s)ds}G(t-r)
    \end{pmatrix}\,.
\end{equation}
    \item\textbf{The matching regime $m_{W}^{-1}\ll r\ll E^{-1}$}:

    The results in the above two regimes should be matched in this intermediate regime. In this regime, we have
    \begin{equation}
         F(t+r)\approx F(t)\,,\quad G(t-r)\approx G(t)\,,\quad a_{\mu}(t\pm r\mp s,s)\approx a_{\mu}(t, s),\quad\text{and }\tanh\frac{m_{W}r}{2}\rightarrow1\,.
    \end{equation}
As a result, the matching gives
\begin{equation}
    F(t)=e^{-i\frac{\theta(t,r_{m})}{2}}C(t)\,,\quad G(t)=-e^{i\frac{\theta(t,r_m)}{2}}C(t)\,.
\end{equation}
\end{itemize}
As a result, in the IR limit and away from the core, we have
\begin{equation}
    \psi_{f}(t,r)=\begin{pmatrix} &e^{-\frac{ie}{2}\int_{0}^{r}\big(a_{t}-a_{r}\big)(t+r-s,s)ds}\psi_{f,1}(t+r)\\&-e^{i\theta(t-r,r_{m})}e^{-\frac{ie}{2}\int_{0}^{r}\big(a_{t}+a_{r}\big)(t-r+s,s)ds}\psi_{f,1}(t-r)  \end{pmatrix}\,.\label{eq:finalpsiIR}
\end{equation}
Thus, the ingoing negative charged fermion will be converted to an outgoing positive charged fermion with a mixed $\theta(t,r)$ and photon dressing. The result Equ.~(\ref{eq:finalpsiIR}) is equivalently captured by the following unfolded Lagrangian
\begin{equation}
    \mathcal{L}_{\text{fermion unfolded}}=\sum_{f}\psi_{f}^{\dagger}(t,x)\bigg(i\partial_{t}+i\partial_{x}-\frac{e}{2}\text{sign}(x)a_{t}(t,|x|)-\frac{e}{2}a_{r}(t,|x|)+\theta(t,r_{m})\delta(x)\bigg)\psi_{f}(t,x)\,,\label{eq:fermionunfolded1}
\end{equation}
where $-\infty<x<\infty$ and $\psi_{f}(t,x)$ only has one component with $\psi_{f}(t,x)$ modeling the incoming fermions for $x<0$ and the outgoing fermions for $x>0$. This theory enjoys the following U(1) gauge invariance
\begin{equation}
\begin{split}
    &a_{t}(t,|x|)\rightarrow a_{t}(t,|x|)+\partial_{t}\delta(t,|x|)\,,\quad a_{r}(t,|x|)\rightarrow a_{r}(t,|x|)+\text{sign}(x)\partial_{x}\delta(t,|x|)\,,\\&\theta(t,r_{m})\rightarrow\theta(t,r_{m})-e\delta(t,0)\,,\quad \psi_{f}(t,x)\rightarrow e^{-\frac{ie}{2}\text{sign}(x)\delta(t,|x|)}\psi_{f}(t,x)\,.\label{eq:ordinarygaugetransform}
    \end{split}
\end{equation}
where we note that $\partial_{r}=\text{sign}(x)\partial_{x}$.

As a simplification, we can perform an anomaly free transformation
\begin{equation}
    \psi_{f}(t,x)= e^{i\frac{\theta(t,r_{m})}{2}\text{sign}(x)}\Psi_{f}(t,x)\,\label{eq:framefermion}
\end{equation}
which transforms Equ.~(\ref{eq:fermionunfolded1}) to
\begin{equation}
    \mathcal{L}_{\text{fermion unfolded}}=\sum_{f}\Psi_{f}^{\dagger}(t,x)\bigg(i\partial_{t}+i\partial_{x}-\frac{e}{2}\text{sign}(x)\tilde{a}_{t}(t,|x|)-\frac{e}{2}\tilde{a}_{r}(t,|x|)\bigg)\Psi_{f}(t,x)\,,\label{eq:fermionunfolded2}
\end{equation}
where we defined
\begin{equation}
    \tilde{a}_{t}(t,|x|)=a_{t}(t,|x|)+\frac{1}{e}\dot{\theta}(t,r_{m})\,,\quad\tilde{a}_{r}(t,|x|)=a_{r}(t,|x|)\,.\label{eq:aatilde}
\end{equation}
Now the gauge invariance is
\begin{equation}
    \begin{split}
    &\tilde{a}_{t}(t,|x|)\rightarrow \tilde{a}_{t}(t,|x|)+\partial_{t}\delta(t,|x|)-\partial_{t}\delta(t,0)\,,\quad \tilde{a}_{r}(t,|x|)\rightarrow \tilde{a}_{r}(t,|x|)+\text{sign}(x)\partial_{x}\delta(t,|x|)\,,\\&\Psi_{f}(t,x)\rightarrow e^{-\frac{ie}{2}\text{sign}(x)\big(\delta(t,|x|)-\delta(t,0)\big)}\Psi_{f}(t,x)\,,
    \end{split}
\end{equation}
i.e. effectively an ordinary U(1) gauge transform with parameter $\tilde{\delta}(t,|x|)$ such that $\tilde{\delta}(t,0)=0$.

\subsection{Fermion Determinant and the Quantum Effective Action}
As discussed in \cite{Csaki:2024ajo}, the quantum effective action of the photon and the $W$-boson phase $\theta(t,r)$ from the fermion determinant is important for the analysis of the monopole catalysis. Here we list the result of the fermion determinant. This result is exact. We provide the detailed derivation of this quantum effective action and the proof of its exactness in Appendix.~\ref{sec:derivation1}.

With a gauge invariant counter term added, the fermion determinant in our theory is
\begin{equation}
    \begin{split}
        &\frac{\det^{N_{f}}(i\partial_{+}-\frac{e}{2}\text{sign}(x)\tilde{a}_{t}(t,|x|)-\frac{e}{2}\tilde{a}_{r}(t,|x|))}{\det^{N_{f}}(i(\partial_{+}))}=e^{i\Gamma[\tilde{a}]}\,,\\&\Gamma[\tilde{a}]=-\frac{N_{f}e^2}{8\pi}\Big[\int_{r\geq0}dtdr(-\tilde{a}_{t}^2+\tilde{a}_{r}^2)+\int_{r,r'\geq0}dtdrdt'dr'\partial_{\mu}\tilde{a}^{\mu}(t,r)G_{D}(t-t',r,r')\partial_{\nu}\tilde{a}^{\nu}(t',r')\Big]\,,
    \end{split}
\end{equation}
where $\partial_{+}\equiv\partial_{t}+\partial_{x}$ and $G_{D}(t-t',r,r')$ is the Green's function for a massless scalar field obeying Dirichlet boundary condition at $r=0$ or $r'=0$
\begin{equation}
    G_{D}(t-t',r,r')=\Box_{D}^{-1}=\frac{i}{4\pi}\log\frac{(r-r')^2-(t-t')^2+i\epsilon^{+}}{(r+r')^2-(t-t')^2+i\epsilon^{+}}\,.
\end{equation}
This effective action can be written in the standard Schwinger form as
\begin{equation}
    \Gamma[\tilde{a}]=-\frac{N_{f}e^2}{8\pi}\int_{r\geq0}dtdr\tilde{a}_{\mu}\Big(\eta^{\mu\nu}-\partial^{\mu}\frac{1}{\Box_{D}}\partial^{\nu}\Big)\tilde{a}_{\nu}(t,r)\,.\label{eq:Gamma}
\end{equation}
However, let's notice a subtlety regarding the gauge invariance of this quantum effective action. In fact, this effective action is only invariant under the gauge transform with the gauge parameter obeying the Dirichlet boundary condition
\begin{equation}
    \tilde{a}_{\mu}(t,r)\rightarrow\tilde{a}_{\mu}(t,r)+\partial_{\mu}\tilde{\delta}(t,r)\,,\quad \tilde{\delta}(t,0)=0\,,
\end{equation}
as only for these transformations do we have
\begin{equation}
    \frac{1}{\Box_{D}}\Box=1\,.
\end{equation}
As an important implication for us, this subtlety tells us that the effective action $\Gamma[\tilde{a}]\neq\Gamma[a]$, even though from Equ.~(\ref{eq:aatilde}) the gauge fields $\tilde{a}_{\mu}$ and $a_{\mu}$ are gauge equivalent.\footnote{However, $\Gamma[\tilde{a}(a,\theta)]$ is gauge invariant under the ordinary gauge transform in Equ.~(\ref{eq:ordinarygaugetransform}).}

\subsection{The Isorotation Instantons and Some of Its Properties}\label{sec:abelianinstanton}
Starting from this subsection, we work in the Euclidean signature
\begin{equation}
    \tau=it\,,\quad a_{\tau}=-ia_{t}\,,
\end{equation}
and we compactify the Euclidean time $\tau=\tau+\beta$. 
The Euclidean action in the photon and $\theta(\tau,x)$ sector from Equ.~(\ref{eq:atheta}) is
\begin{equation}
    S^{E}_{\text{gauge}}=\int d\tau dr\Big(\pi r^2 (\partial_{i}a_{j}-\partial_{j}a_{i})(\partial^{i}a^{j}-\partial^{j}a^{i})+\frac{4\pi g^2(r)}{e^2}(\partial_{i}\theta+ea_{i})(\partial^{i}\theta+ea^{i})\Big)\,.\label{eq:Euclideanatheta}
\end{equation}
If one considers a Dirac monopole then the 2d effective action has no $g^{2}(r)$ term. In that case there is no finite action saddles which could source a nonzero electric field in the $r$-direction. In this subsection, we will show that the 2d effective action Equ.~(\ref{eq:Euclideanatheta}) for the 't Hooft-Polyakov monopole admits finite action stable saddles.
We call these source-free saddle the \textit{isorotation instanton}: a finite-action solution of the Euclidean equations on $\mathbb{R}^3 \times S^1$, in which the above field $\theta(x,\tau)$ winding integer times around the $S^1$ in the asymptotic regime, carrying integer $SU(2)$ instanton number. Interestingly, isorotation instantons can be identified with 4d pure $SU(2)$ monopole-instantons \cite{Lee:1997vp,Unsal:2007jx,Unsal:2007vu,Unsal:2008ch,Poppitz:2008hr,Poppitz:2012sw,Poppitz:2021cxe} for particular values of $\beta m_{W}$.\footnote{In fact, the monopole-instantons in $\mathbb{R}^{3}\times S^{1}$ and the BPST instantons in $\mathbb{R}^{4}$ are smoothly connected through calorons \cite{Harrington:1978ve,Kraan:1998pm}.}

We have the equations of motion from Equ.~(\ref{eq:Euclideanatheta})
\begin{equation}
    \begin{split}
4\pi\partial_{i}\Big(r^2(\partial^{i}a^{j}-\partial^{j}a^{i})\Big)-\frac{8\pi g^2(r)}{e^2}(\partial_{j}\theta+ea^{j})&=0\,,\\
\partial_{i}\Big(g^{2}(r)(\partial^{i}\theta+ea^{i})\Big)&=0\,,
    \end{split}
\end{equation}
where the second equation is in fact redundant, as it is automatically satisfied if the first equation is satisfied. The on-shell action is therefore only a boundary term
\begin{equation}
    S^{E}_{\text{gauge, on-shell}}=2\pi\int_{0}^{\beta}d\tau r^2f^{r\tau}(\partial_{\tau}\theta+ea_{\tau})\big|_{r=\infty}\,,\quad f_{ij}\equiv \partial_i a_j-\partial_j a_i\,,\label{eq:Sos}
\end{equation}
where we assumed that the solutions are regular at $r=0$. 

The following configurations an isorotation instanton
\begin{equation}
    \theta(\tau,r)=\frac{2\pi w\tau}{\beta} f(r)\,,\quad a_{\tau}(\tau,r)=0\,,\quad a_{r}(\tau,r)=-\frac{2\pi w\tau}{e\beta}f'(r)\,,\label{eq:solution}
\end{equation}
where $w\in\mathbb{Z}$ as asymptotically the $2\pi$-periodic field $\theta(\tau,r)$ must be single-valued and $f(r)=\coth m_{W}r-\frac{1}{m_{W}r}\rightarrow1$ as $m_{W}r\rightarrow\infty$. In fact, this solution must be the minimal action configuration under the constraint that $\theta(\tau,r)$ has the asymptotic winding number $w$. This is because the action in Equ.~(\ref{eq:Euclideanatheta}) is quadratic and positive definite.\footnote{It is the sum of two terms, each one of which is a perfect square.} The value of its on-shell action can be evaluated using Equ.~(\ref{eq:Sos}) as
\begin{equation}
    S^{E}_{\text{gauge, on-shell, $w$}}=\frac{8\pi^3 w^2}{e^2 m_{W}\beta}\,,\label{eq:Sosw}
\end{equation}
Furthermore, the electric field in this solution is
\begin{equation}
    \vec{E}=-\frac{2\pi w}{e\beta}f'(r)\hat{r}, \label{eq:E} 
\end{equation}
and so the $4d$ $SU(2)$ instanton number of this solution is
\begin{equation}
    Q=\frac{e^2}{32\pi^2}\int d^4xF_{ij}^{a}\tilde{F}^{aij}=\frac{e^2}{8\pi^2}\int d^4x E^{a}_{i}B^{ai}=\frac{e^2}{8\pi^2}4\pi\beta\int r^2dr E_{r}B_{r}=-w\,.
\end{equation}
In fact, the $SU(2)$ electric field and magnetic field of the isorotation instantons are related as \footnote{The magnetic field here should be understood as the color magnetic field $B^a_i = \frac{1}{2}\epsilon_{ijk}F^{ajk} = m_{W}f'(r)/e$, which is not gauge invariant 't Hooft field strength \cite{tHooft:1974kcl} \begin{equation}
    \mathcal{F}_{\mu\nu} \equiv F^a_{\mu\nu}\frac{\Phi^a}{|\Phi|} - \varepsilon^{abc} \frac{\Phi^a}{|\Phi|^3} (D\Phi^b_{\mu}) (D\Phi^c_{\nu}).
\end{equation}}
\begin{equation}
    E_{i}^{a}=-\frac{2\pi w}{\beta m_{W}}B_{i}^{a}\,. 
\end{equation}
Therefore, if the value of $\beta m_{W}$ equals $2\pi|w|$, then these configurations are self-dual or anti-self-dual. Moreover, the total action in the gauge field sector consists of the gauge field action in the monopole background (magnetic) and Equ.~(\ref{eq:Sosw}) (electric)\footnote{Note that the full action also includes the Higgs field contribution, which is the same as the magnetic field contribution for our BPS 't Hooft-Polyakov monopole. We only consider the gauge field sector so we ignore this piece.}
\begin{equation}
    S_{\mathrm{magnetic}} = \frac{1}{2}\int_0^{\beta}d \tau\int d^3 xB^a_iB^a_i = \frac{2\pi \beta m_W^2}{e^2} \left[r^2f(r)f'(r)\right]\Big|^{\infty}_0 = \frac{2\pi \beta m_W}{e^2}
\end{equation}
\begin{equation}
    S^{E}_{\text{gauge tot}}=S_{\text{magnetic}}+S_{\text{electric}}=\frac{2\pi \beta m_{W}}{e^2}+\frac{8\pi^3 w^2}{e^2 m_{W}\beta}\Big|_{\beta m_{W}=2\pi|w|}=\frac{8\pi^2 |w|}{e^2}\,
\end{equation}
which is the same as the action for an $SU(2)$ pure Yang-Mills (anti-)instanton with instanton number $Q=-w$. In fact, the full gauge field configuration
\begin{equation}
    A^{\text{tot}}=\Big(a_{\tau}d\tau+a_{r}dr-\frac{\cos\vartheta}{e}d\varphi\Big)T^{3}+e^{i\theta(\tau,r)}\bar{W}^{+}T^{+}+e^{-i\theta(\tau,r)}\bar{W}^{-}T^{-}\,,
\end{equation}
is gauge equivalent, with the gauge transform $G=e^{-\varphi T^{3}}e^{-i\vartheta T^{2}}e^{-i\theta(\tau,r)T^{3}}$, to
\begin{equation}
    A^{G,a}_{\tau}=(a_{\tau}+\frac{1}{e}\partial_{\tau}\theta)\hat{r}^{a}\,,\quad A^{G,a}_{i}=-\frac{\epsilon_{aij}x^{j}}{er^2}(1-g(r))+(a_{r}+\frac{1}{e}\partial_{r}\theta)\hat{r}_{i}\hat{r}^{a}\,,
\end{equation}
which, by Equ.~(\ref{eq:solution}), is exactly the same as monopole-instanton configurations (see \cite{Poppitz:2021cxe} for a detailed review) if $\beta m_{W}=2\pi |w|$.

Furthermore, the $U(1)$ instanton number is
\begin{equation}
    Q_{U(1)}=\frac{(\frac{e}{2})^2}{8\pi^2}\int F\wedge F=-\frac{w}{2}\,,
\end{equation}
where we used the fact that the elementary $U(1)$ charge from our $SU(2)$
gauge theory is $\frac{e}{2}$. Thus, isorotation instantons have half-integer $U(1)$ instanton numbers. This property is the same as that for the Abelian instantons in \cite{Csaki:2024ajo}. However, we should note that the solution Equ.~(\ref{eq:solution}) is not gauge equivalent to the photon vortex configurations in \cite{Csaki:2024ajo}. This can be seen by comparing the asymptotic behavior of the electric field in our Equ.~(\ref{eq:solution}) and the photon vortex configuration. In our case, we have from Equ.~(\ref{eq:E})
\begin{equation}
    \vec{E}\sim-\frac{2\pi w}{em_{W}\beta r^2}\hat{r}+\mathcal{O}(e^{-m_{W}r})\,,
\end{equation}
which goes to zero as $m_{W}\rightarrow\infty$. However, in their case for a vortex around $(\tau',r')$ in the weak-coupling limit $e\rightarrow0$ one has
\begin{equation}
    \vec{E}^{\text{vor}}\sim \mathcal{O}(\frac{1}{r^3})\,,\label{eq:Evor}
\end{equation}
which is not sensitive to $m_{W}$. We will see in Sec.~\ref{sec:vortices} that the fermion insertions will drive the isorotation instanton configurations in Equ.~(\ref{eq:solution}) to the photon vortex configurations.

\subsection{The Fermion Zero Modes}\label{sec:zeromodes}

Having understood the isorotation instantons, let's study their effects on the fermions. Since these configurations have nonzero instanton numbers, we expect that they will support fermion zero modes by index theorems \cite{Poppitz:2008hr}. The fermion zero modes obey
\begin{equation}
    \big(\partial_{\tau}-i\partial_{x}+i\frac{e}{2}\text{sign}(x)\tilde{a}_{\tau}(\tau,|x|)+\frac{e}{2}\tilde{a}_{r}(\tau,|x|)\big)\Psi_{f}(\tau,x)=0\,,\label{eq:zeromodeseq}
\end{equation}
and are normalizable. Furthermore, in our case, the fermion $\Psi_{f}(\tau,x)$ has the standard anti-periodic spin structure under $\tau\rightarrow\tau+\beta$.

Since we are studying the 2d fermion zero modes around the isorotation instanton background Equ.~(\ref{eq:solution}), we can write the 2d photon $a_{\mu}(\tau,r)$ and the $W$-boson phase $\theta(\tau,r)$ as
\begin{equation}
    \theta(\tau,r)=\frac{2\pi w\tau}{\beta}f(r)+\delta\theta(\tau,r)\,,\quad a_{\tau}(\tau,r)=\delta a_{\tau}(\tau,r)\,, \quad a_{r}(\tau,r)=-\frac{2\pi w\tau}{e\beta}f'(r)+\delta a_{r}(\tau,r)\,,\label{eq:configuration} 
\end{equation}
where we use $\delta$ to denote the dynamical parts. The dynamical part of the photon must be asymptotically zero. However, $\delta\theta(\tau,r)$ can be asymptotically finite. This is because $\theta(\tau,r)$ is the $W$-boson phase, and the $W$-boson is already locally condensed in the monopole background.
Moreover, all of these dynamical modes are periodic under $\tau\rightarrow\tau+\beta$. Let's define $\lambda(\tau,x)$ and $\sigma(\tau,x)$ such that
\begin{equation}
   \text{sign}(x) \delta\tilde{a}_{\tau}(\tau,|x|)=\partial_{\tau}\lambda(\tau,x)-\partial_{x}\sigma(\tau,x)\,,\quad \delta\tilde{a}_{r}(\tau,|x|)=\partial_{x}\lambda(\tau,x)+\partial_{\tau}\sigma(\tau,x)\,,\label{eq:introducelambdasigma}
\end{equation}
where for consistency $\sigma(\tau,x)$ must be even in $x$ and $\lambda(\tau,x)$ must be odd. As a result, the solution of Equ.~(\ref{eq:zeromodeseq}), in the limit that $m_{W}^{-1}$ is much less than any length scale,\footnote{In this limit, we have $f(x)=\text{sign}(x)$ and $f'(x)=2\delta(x)$, and as a result $xf'(x)=0$. While $f(0)$ is still zero.} is of the following form
\begin{equation}
    \Psi_{f}(\tau,x)=e^{i\frac{\pi w(\tau-ix)f(x)}{\beta}-\frac{e}{2}i\lambda(\tau,x)-\frac{e}{2}\sigma(\tau,x)}u_{f}(\tau-ix)\,,
\end{equation}
where the specific form of $u_{f}(\tau-ix)$ is determined by normalizability and the antiperiodic spin structure of $\Psi_{f}(\tau,x)$. The function $u_{f}(\tau-ix)$ can be expanded as
\begin{equation}
    u_{f}(\tau-ix)=\sum_{r}u_{r}e^{i\frac{2\pi (\tau-ix)}{\beta}r}\,,
\end{equation}
where $r\in\mathbb{Z} \text{ }(\mathbb{Z}+\frac{1}{2})$ if $w$ is odd (even).\footnote{Note that the $r$ here shouldn't be confused with the $r$ we used and will use later for the radial coordinate.} The asymptotic properties of $\delta\theta(\tau,r)$ and $\delta a_{\mu}(t,r)$ ensure that
\begin{equation}
    \lambda(\tau,x),\sigma(\tau,x)\sim o(|x|)\,,\quad \text{as }|x|\rightarrow\infty\,.
\end{equation}
Therefore, they won't affect the normalizability of $\Psi_{f}(\tau,x)$ and thus the normalizability implies that $w<0$ and $u_{r}\neq0$ iff $\frac{w}{2} < r < -\frac{w}{2}$. To see this, we just to have to note that for the $r$-th mode we have
\begin{equation}
    \Psi_{f,r}(\tau,x) \sim e^{\frac{\pi x}{\beta}(2r+w  \mathrm{sign}(x))}\,,\quad\text{as $|x|\rightarrow\infty$}\,.
\end{equation}
Therefore it is exponentially decay for 
\begin{equation}
\begin{cases}
        2r + w < 0, \quad \mathrm{when} \quad x>0\,,  \\
        2r - w > 0, \quad \mathrm{when} \quad x<0 \,.
\end{cases}
\end{equation}
As a result, for each fermion flavor there are $-w$ zero modes of $\Psi_{f}(\tau,x)$ iff $w<0$,\footnote{If $w>0$, there will be $w$ zero modes of $\Psi_{f}^{\dagger}(\tau,x)$ for each flavor. As in \cite{Geng:2026xob}, we focus on $w<0$ cases in this paper and the results naturally generalize to $w>0$ cases.} and these zero modes are
\begin{equation}
    \Psi_{f,r}^{0}(\tau,x)=\sqrt{\mu}e^{-\frac{e}{2}i\lambda(\tau,x)-\frac{e}{2}\sigma(\tau,x)} e^{i\frac{\pi\omega(\tau-ix)f(x)}{\beta}+i\frac{2\pi(\tau-ix)}{\beta}r}\,,\label{eq:zeromoderesult}
\end{equation}
where $\mu$ is a mass scale that we introduce to match the dimension of the 2d fermion operators $\Psi_{f}(\tau,x)$.

\subsection{Isorotation Instantons and Monopole Catalysis}\label{sec:puttingtogether}
With the above results equipped, we are ready to compute the anomalous fermion correlators. These correlators describe the monopole catalysis of the fermions, i.e. the Callan-Rubakov effect. Their physical origin is the ABJ anomaly induced global symmetry breaking $U(1)_{\text{flavor}}\rightarrow\mathbb{Z}_{N_{f}}$. Their computations follow the 't Hooft method \cite{tHooft:1976snw,Csaki:2024ajo,Geng:2026xob}.

For simplicity, we only consider one explicit example, and the general results are easily inferred. The example we consider is $N_{f}=2$ and we are interested in the following gauge invariant correlator
\begin{equation}
    \langle T\psi_1(\tau_1,x_{1})\psi_2(\tau_2,x_2)e^{\frac{ie}{2}\big(\text{sign}(x_1)\int_{P_{L}}^{(\tau_1,|x_1|)}a+\text{sign}(x_2)\int_{P_{L}}^{(\tau_2,|x_2|)}a\big)}\rangle\,,\label{eq:dressed2pt}
\end{equation}
where we have introduced the Wilson line dressing to ensure the observable is gauge invariant;\footnote{Here $P_{L}$ means $(\tau_{*},+\infty)$ with $\tau_{*}$ arbitrary. In fact, there are many such gauge invariant correlators with the difference by the choice of the particular Wilson line dressing. Their results with the same in the $e\rightarrow0$ limit.} otherwise, the correlator should be zero.\footnote{This is because we are in a fully covariant description with no gauge fixing.} We note that this correlator should be zero if the $U(1)_{\text{flavor}}$ symmetry is not broken. In fact, this correlator is $\mathbb{Z}_{N_{f}}=\mathbb{Z}_{2}$ symmetric. Thus, the nonvanishing of this correlator is consistent with the ABJ anomaly breaking $U(1)_{\text{flavor}}\rightarrow\mathbb{Z}_{N_{f}}$. The correlators of this type will be referred as \textit{anomalous correlators} and the corresponding fermion insertions will be called \textit{anomalous fermion insertions}.

Now, let's go to the frame Equ.~(\ref{eq:framefermion}), Equ.~(\ref{eq:fermionunfolded2}), and Equ.~(\ref{eq:aatilde})
\begin{equation}
\begin{split}
    &\langle T\psi_1(\tau_1,x_{1})\psi_2(\tau_2,x_2)e^{\frac{ie}{2}\big(\text{sign}(x_1)\int_{P_{L}}^{(\tau_1,|x_1|)}a+\text{sign}(x_2)\int_{P_{L}}^{(\tau_2,|x_2|)}a\big)}\rangle\,,\\&=\langle Te^{i\big(\text{sign}(x_{1})+\text{sign}(x_{2})\big)\frac{\theta(\tau_{*},r_{m})}{2}}\Psi_1(\tau_1,x_{1})\Psi_2(\tau_2,x_2)e^{\frac{ie}{2}\big(\text{sign}(x_1)\int_{P_{L}}^{(\tau_1,|x_1|)}\tilde{a}+\text{sign}(x_2)\int_{P_{L}}^{(\tau_2,|x_2|)}\tilde{a}\big)}\rangle\,.\label{eq:target1}
    \end{split}
\end{equation}
For a winding configuration in Equ.~(\ref{eq:configuration}), the Wilson line evaluates to
\begin{equation}
  W_{i}[\tilde{a}]= e^{\frac{ie}{2}\text{sign}(x_i)\int_{P_{L}}^{(\tau_i,|x_i|)}\tilde{a}}=e^{\frac{ie}{2}\text{sign}(x_i)(\lambda(\tau_i,|x_{i}|)-\lambda(P_{L}))}e^{\frac{ie}{2}\text{sign}(x_i)\int_{P_{L}}^{(\tau_i,|x_i|)} *d\sigma}\,.\label{eq:wilsonline}
\end{equation}
To proceed with the calculation of Equ.~(\ref{eq:target1}), let's introduce some notations
\begin{equation}
    \epsilon_{i}\equiv\text{sign}(x_{i})\,,\quad X_{i}=(\tau_{i},x_{i})\,,\quad P_{i}=(\tau_{i},|x_{i}|)\,,\quad Q=\epsilon_{1}+\epsilon_{2}\,,
\end{equation}
and we denote Equ.~(\ref{eq:target1}) as $\mathcal{C}(X_1,X_2)$. Thus, we have
\begin{equation}
    \begin{split}
\mathcal{C}(X_{1},X_{2})=\frac{1}{Z}\int &\frac{Da_{\mu}D\theta\prod_{f=1}^{2}D\Psi^{\dagger}_{f}D\Psi_{f}}{\text{Vol}(U(1))}\\&\times e^{-S^{E}_{\text{gauge}}[a,\theta]-S_{\text{fermion}}[\Psi^{\dagger}.\Psi;\tilde{a}]}e^{i\frac{Q\theta(\tau_{*},r_{m})}{2}}\Psi_{1}(X_1)\Psi_{2}(X_{2})W_{1}[\tilde{a}]W_{2}[\tilde{a}]\,,\label{eq:2pt}
    \end{split}
\end{equation}
where the denominator is the source-free partition function
\begin{equation}
    Z=\int \frac{DaD\theta\prod_{f=1}^{2}D\Psi^{\dagger}_{f}D\Psi_{f}}{\text{Vol}(U(1))}\times e^{-S^{E}_{\text{gauge}}[a,\theta]-S_{\text{fermion}}[\Psi^{\dagger}.\Psi;\tilde{a}]}\,.\label{eq:denominator}
\end{equation}
We will first compute the numerator in Equ.~(\ref{eq:2pt}) and then the denominator of it. 

The numerator in Equ.~(\ref{eq:2pt}) can be computed by the standard 't Hooft procedure \cite{tHooft:1976snw,Geng:2026xob}, and it has contributions only from the $w=-1$ isorotation instantons Equ.~(\ref{eq:configuration}), as we discussed in Sec.~\ref{sec:zeromodes}, these zero modes saturate the anomalous fermion insertions in Equ.~(\ref{eq:2pt}). The fermionic part of the numerator in Equ.~(\ref{eq:2pt}) can be computed as
\begin{equation}
\begin{split}
    &\frac{1}{(\det D_{0})^2}\int\prod_{f=1}^{2}D\Psi_{f}^{\dagger}D\Psi_{f}\Psi_{1}(X_1)\Psi_{2}(X_2)e^{-S_{\text{fermion}}[\Psi^{\dagger},\Psi;\tilde{a}]}\,,\\&=\big(\frac{\det'D}{\det D_0}\big)^2\frac{\Psi_{1,0}^{0}(X_1)\Psi_{2,0}^{0}(X_2)}{\sqrt{\det G^{1}[s]\det G^{2}[s]}}\,,
    \end{split}
\end{equation}
where we introduced a free field weighting $(\det D_0)^2$ for convenience and we used various notations that are introduced in the Appendix.~\ref{sec:derivation2}. In this result, $\det'D$ is the fermion determinant with zero modes removed, $\Psi_{f,0}^{0}(X_f)$ is the fermion zero mode wavefunction when $w=-1$ Equ.~(\ref{eq:zeromoderesult}) and $G^{f}[s]$ is the Gram matrix of fermion zero modes in flavor $f$ Equ.~(\ref{eq:Gram}). Using the result Equ.~(\ref{eq:resultderivation2}) in Appendix.~\ref{sec:derivation2} and the explicit form of the fermion zero mode wavefunction in Equ.~(\ref{eq:zeromoderesult}), we have
\begin{equation}
    \begin{split}
\big(\frac{\det'D}{\det D_0}\big)^2\frac{\Psi_{1,0}^{0}(X_1)\Psi_{2,0}^{0}(X_2)}{\sqrt{\det G^{1}[s]\det G^{2}[s]}}&=\frac{e^{i\varphi_2}}{\beta}e^{-\frac{\pi}{\beta}(|x_1|+|x_2|)-\frac{i\pi}{\beta}(\epsilon_1\tau_1+\epsilon_2\tau_2)}\\\times& e^{-\frac{e^2}{8\pi}\int d\tau dx (\partial_i\sigma\partial^{i}\sigma)+\frac{e}{\beta}\int d\tau\sigma(\tau,0)-\frac{e}{2}(\sigma(P_1)+\sigma(P_2))-\frac{ie}{2}\sum_{i=1}^{2}\epsilon_{i}\lambda(P_i)}\,.
    \end{split}
\end{equation}
Putting on the Wilson lines from Equ.~(\ref{eq:wilsonline}), we have
\begin{equation}
    \begin{split}
\big(\frac{\det'D}{\det D_0}\big)^2&\frac{\Psi_{1,0}^{0}(X_1)\Psi_{2,0}^{0}(X_2)}{\sqrt{\det G^{1}[s]\det G^{2}[s]}}W_{1}[\tilde{a}]W_{2}[\tilde{a}]=\frac{e^{i\varphi_2}}{\beta}e^{-\frac{\pi}{\beta}(|x_1|+|x_2|)-\frac{i\pi}{\beta}(\epsilon_1\tau_1+\epsilon_2\tau_2)}\\&\times e^{-\frac{e^2}{8\pi}\int d\tau dx (\partial_i\sigma\partial^{i}\sigma)+\frac{e}{\beta}\int d\tau\sigma(\tau,0)-\frac{e}{2}(\sigma(P_1)+\sigma(P_2))-\frac{ieQ}{2}\lambda(P_{L})+\frac{ie}{2}\sum_{i=1}^{2}\epsilon_{i}\int_{P_{L}}^{\tau_i,|x_i|} *d\sigma}\,.
    \end{split}
\end{equation}
For the $w=-1$ configurations in Equ.~(\ref{eq:configuration}), we have
\begin{equation}
    S^{E}_{\text{gauge}}[a,\theta]=S_{w}+S_{\text{gauge}}^{(2)}[\delta a,\delta\theta]\,,\quad S_{w}=\frac{8\pi^3 w^2}{e^2 m_{W}\beta}\,,
\end{equation}
and the action for the fluctuating parts is

\begin{equation}
    S^{(2)}_{\text{gauge}}=\int d\tau dr\Big[2\pi r^2(\partial_{\tau}\delta a_{r}-\partial_{r}\delta a_{\tau})^2+\frac{4\pi g(r)^2}{e^2}(\partial_{i}\delta\theta+e\delta a_{i})^2\Big]\,.
\end{equation}
Let's define
\begin{equation}
    S^{(2)}_{\text{eff}}=S_{\text{gauge}}^{(2)}+\frac{e^2}{8\pi}\int d\tau dx(\partial_{i}\sigma)^2\,.
\end{equation}
As a result, putting everything together, we have the $(\det D_{0})^2$ weighted numerator of Equ.~(\ref{eq:2pt}) as
\begin{equation}
\begin{split}
    \frac{e^{i\varphi_2}}{\beta}e^{-\frac{\pi}{\beta}(|x_1|+|x_2|)-\frac{i\pi}{\beta}(\epsilon_1\tau_1+\epsilon_2\tau_2)}e^{-S_{-1}}\int&\frac{D\delta a_{\mu}D\delta\theta}{\text{Vol}(U(1))}e^{-S_{\text{eff}}^{(2)}}e^{\frac{iQ}{2}\delta\theta(\tau_{*},r_{m})}\\\times& e^{\frac{e}{\beta}\int d\tau\sigma(\tau,0)-\frac{e}{2}(\sigma(P_1)+\sigma(P_2))-\frac{ieQ}{2}\lambda(P_{L})+\frac{ie}{2}\sum_{i=1}^{2}\epsilon_{i}\int_{P_{L}}^{\tau_i,|x_i|} *d\sigma}\,.\label{eq:numerator}
    \end{split}
\end{equation}

The denominator of Equ.~(\ref{eq:2pt}) with $(\det D_0)^2$ weight can be easily obtained from the results in Appendix.~\ref{sec:derivation1}. The result is
\begin{equation}
    \frac{Z}{(\det D_0)^2}=\int \frac{D\delta a_{\mu}D\delta\theta}{\text{Vol}(U(1))} e^{-S^{(2)}_{\text{eff}}}\,.\label{eq:denominatorresult}
\end{equation}

Combining the results of the numerator Equ.~(\ref{eq:numerator}) and the denominator Equ.~(\ref{eq:denominatorresult}), we have the two-point function
\begin{equation}
\begin{split}
    \mathcal{C}(X_1,X_2)= &\frac{e^{i\varphi_2}}{\beta}e^{-\frac{\pi}{\beta}(|x_1|+|x_2|)-\frac{i\pi}{\beta}(\epsilon_1\tau_1+\epsilon_2\tau_2)}e^{-S_{-1}}\\&\times\frac{\int\frac{D\delta a_{\mu}D\delta\theta}{\text{Vol}(U(1))}e^{-S_{\text{eff}}^{(2)}}e^{\frac{iQ}{2}\delta\theta(\tau_{*},r_{m})} e^{\frac{e}{\beta}\int d\tau\sigma(\tau,0)-\frac{e}{2}(\sigma(P_1)+\sigma(P_2))-\frac{ieQ}{2}\lambda(P_{L})+\frac{ie}{2}\sum_{i=1}^{2}\epsilon_{i}\int_{P_{L}}^{\tau_i,|x_i|} *d\sigma}}{\int \frac{D\delta a_{\mu}D\delta\theta}{\text{Vol}(U(1))} e^{-S^{(2)}_{\text{eff}}}}\,.\label{eq:Catheta}
    \end{split}
\end{equation}
The detailed calculations of the path integrals in Equ.~(\ref{eq:Catheta}) are provided in Appendix.~\ref{sec:derivation3}, and the result is
\begin{equation}
    \mathcal{C}(X_1,X_2)=\frac{e^{i\varphi_2}}{\beta}\delta_{Q,0}e^{-\frac{\pi\big(r_1+r_2+i(\epsilon_1\tau_1+\epsilon_2\tau_2)\big)}{\beta}-\frac{2\pi^2 I}{\beta}+\sum_{n=1}^{\infty}\frac{e^{-\frac{2\pi n\big(r_1+r_2+i(\epsilon_1\tau_1+\epsilon_2\tau_2)\big)}{\beta}}}{n+\frac{4\pi^2 I}{\beta}n^2}}\,,
\end{equation}
which exactly matched Equation. (3.77) in \cite{Geng:2026xob}! This is the first evidence that the isorotation instanton calculations can be fully mapped to the rotor model. We will provide a more explicit matching in Sec.~\ref{sec:reducetorotor}. Furthermore, we also have the result that, in the weak-coupling limit, the Gaussian integral of $\sigma$ localizes to
\begin{equation}
\begin{split}
    \sigma_{\text{cl}}(\tau,r)=\sigma_{\text{cl}}^{\perp}(\tau,r)=\int d\tau' dr'G_{\sigma}(\tau,r;\tau', r')J(\tau',r')=-\frac{1}{e}\sum_{i=1}^{2}\sum_{n=1}^{\infty}\frac{e^{-\frac{2\pi n\big(r+r_i-i\epsilon_i(\tau-\tau_i)\big)}{\beta}}}{n+\frac{4\pi^2 I}{\beta}n^2}\,.
    \end{split}
\end{equation}

\subsection{The Emergence of Photon Vortices}\label{sec:vortices}
As an implication of the calculations in Sec.~\ref{sec:puttingtogether}, we will show in this subsection that the Gaussian integrals localize the photon to exactly the vortex configurations proposed in \cite{Csaki:2024ajo}. In fact, we will see that to reproduce the detailed vortex configuration, the results in Sec.~\ref{sec:puttingtogether} are not enough. We will show that the detailed vortex configurations need to use all-order results in $e$ and only emerge for large values of $e^2$.\footnote{We should note that here we are still in the $s$-wave sector. In fact, the higher angular momentum modes in the $SU(2)$ gauge theory will give corrections to the $s$-wave sector theory and these corrections are controlled by $e$. Here we ignore these effects. We focus on the regime where \cite{Csaki:2024ajo} resides. We thank Zhihan Liu for pointing this out.}

As we saw in Sec.~\ref{sec:puttingtogether}, for $w=-1$ the path integral for the anomalous fermion two-point function is Gaussian in the $a_{\mu}$ and $\theta$ fluctuations in Equ.~(\ref{eq:configuration}). To the leading order in $e$, the resulting path integrals localize to Equ.~(\ref{eq:Gaussiansaddle1}), Equ.~(\ref{eq:Gaussiansaddle2}) and Equ.~(\ref{eq:Gaussiansaddle3}). With $Q=0$ the corresponding configurations for $a_{\mu}$ and $\theta$ are gauge equivalent to
\begin{equation}
    \begin{split}
        \theta_{\text{cl}}(\tau,r)&=-\frac{2\pi\tau}{\beta}f(r)+i\sum_{i=1}^{2}\sum_{n=1}^{\infty}\frac{\epsilon_i e^{-\frac{2\pi nr_i}{\beta}+i\epsilon_{i}\frac{2\pi n(\tau-\tau_{i})}{\beta}}}{n+\frac{4\pi^2 I}{\beta}n^2}\Big(1-e^{-\frac{2\pi n}{\beta}r}\Big)\,,\\ea_{\tau,\text{cl}}(\tau,r)&=-\sum_{i=1}^{2}\sum_{n=1}^{\infty}\frac{\frac{2\pi n}{\beta} e^{-\frac{2\pi n(r+r_i)}{\beta}+i\epsilon_{i}\frac{2\pi n(\tau-\tau_{i})}{\beta}}}{n+\frac{4\pi^2 I}{\beta}n^2}\,,\\ea_{r,\text{cl}}(\tau,r)&=\frac{2\pi\tau}{\beta}f'(r)-i\sum_{i=1}^{2}\sum_{n=1}^{\infty}\frac{\frac{2\pi n}{\beta} \epsilon_{i}e^{-\frac{2\pi n(r+r_i)}{\beta}+i\epsilon_{i}\frac{2\pi n(\tau-\tau_{i})}{\beta}}}{n+\frac{4\pi^2 I}{\beta}n^2}\,.
    \end{split}
\end{equation}
Now we can take the infrared limit under which we have $\frac{I}{\beta}\ll1$, $\frac{r+r_{i}}{\beta},\frac{\tau-\tau_{i}}{\beta},\frac{r}{\beta}\ll1$, $\frac{r+r_{i}}{I},\frac{\tau-\tau_{i}}{I},\frac{r}{I}\gg1$  with $f'(r)=\delta(r)$.\footnote{Note that in the unfolded description we effectively have $f(x)=\text{sign}(x)$, which implies that $f'(x)=2\delta(x)$. In the folded description, $r$ goes from zero to $\infty$, so we have $f'(r)=\delta(r)$.} Taking these limits, we have
\begin{equation}
    \begin{split}
\theta_{\text{cl}}(\tau,r)&=i\sum_{i=1}^{2}\epsilon_{i}\log\frac{r+r_i+i\epsilon_{i}(\tau_{i}-\tau)}{r_{i}+i\epsilon_{i}(\tau_i-\tau)}\,,\\ea_{\tau,\text{cl}}(\tau,r)&=-\partial_{r}\sum_{i=1}^{2}\log(r+r_{i}-i\epsilon_{i}(\tau-\tau_{i}))\,,\\ea_{r,\text{cl}}(\tau,r)&=\frac{2\pi\tau}{\beta}\delta(r)+\partial_{\tau}\sum_{i=1}^{2}\log(r+r_{i}-i\epsilon_{i}(\tau-\tau_{i}))\,.
    \end{split}
\end{equation}
For simplicity of the notations, we denote
\begin{equation}
    \kappa_i=\arg\big(\tau-\tau_{i}+i(r+r_i)\big)\,,\quad D_{i}=(\tau-\tau_i)^2+(r+r_{i})^2\,,
\end{equation}
in terms of which we have
\begin{equation}
\begin{split}
    \theta_{\text{cl}}(\tau,r)&=i\sum_{i=1}^{2}\epsilon_{i}\log\frac{r+r_i+i\epsilon_{i}(\tau_{i}-\tau)}{r_{i}+i\epsilon_{i}(\tau_i-\tau)}\,,\\
    a_{\text{cl}}(\tau,r)&=\frac{2\pi\tau}{e\beta}\delta(r)dr+\frac{1}{e}\sum_{i=1}^2 d\kappa_{i}-\frac{i}{2e}d\sum_{i=1}^{2}\epsilon_{i}\log D_{i}\,.\label{eq:thetaafinal}
    \end{split}
\end{equation}
Therefore, asymptotically, with $r,\tau\rightarrow\infty$, we have
\begin{equation}
    a_{\text{cl}}\sim\frac{1}{e}(d\kappa_{1}+d\kappa_{2})\,,\label{eq:dk+dk}
\end{equation}
which is consistent with a vortex configuration with winding number $\frac{1}{2}+\frac{1}{2}=1$. This is because in our case $r>0$ so the full winding angle is $\pi$ instead of $2\pi$. However, the detailed form of the photon in Equ.~(\ref{eq:thetaafinal}) is not consistent with the vortex configuration as for example in Figure 2 of \cite{Csaki:2024ajo}, because here we don't have vortex cores at the fermion insertions $(\tau_i,r_{i})$. In fact, a more careful examination shows that their vortex core is not captured by the $\mathcal{O}(\frac{1}{e})$ result of the photon field either but it is captured by the all-order in $e$ result.\footnote{It is easy to see that using Equation. (3.22) and Equation. (4.7) in \cite{Csaki:2024ajo}, we have
\begin{equation}
\begin{split}
    \text{Re } a_{\tau}=\frac{1}{2e_{\text{2D}}}\Big[\frac{r+2}{(\tau+2)^2+(r+2)^2}+\frac{r+2}{(\tau-2)^2+(r+2)^2}\Big]\,,\\\text{Re } a_{r}=-\frac{1}{2e_{\text{2D}}}\Big[\frac{\tau+2}{(\tau+2)^2+(r+2)^2}+\frac{\tau-2}{(\tau-2)^2+(r+2)^2}\Big]\,,
    \end{split}
\end{equation}
for the situation described in Figure. 2 of \cite{Csaki:2024ajo} and there is not vortex core at any places with $r>0$ but asymptotically for $r,\tau\rightarrow\infty$ it approaches to a vortex configuration.}

\begin{figure}[h]
  \centering
\includegraphics[width=\linewidth,height=.60\textheight,keepaspectratio]{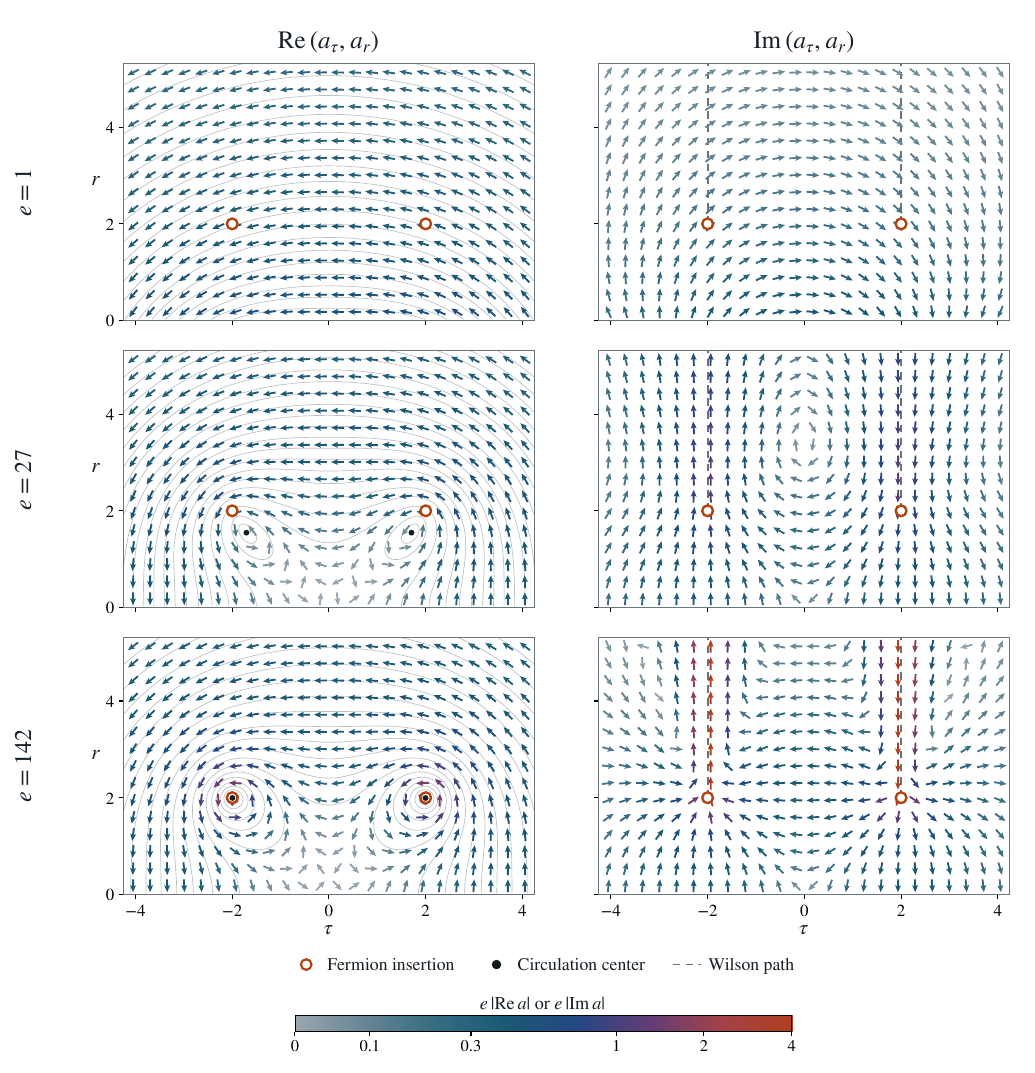}\par
  \caption{\small Real and imaginary parts of the Euclidean photon saddle $(a_{\tau,\mathrm{cl}},a_{r,\mathrm{cl}})$ at $e=1,27,142$ (top to bottom). The calculation uses the regular point-core exterior solution at $\beta\to\infty$ in the representative $\lambda=0$, $\delta\theta(\tau,0)=0$. The plot covers $r>0$ and omits the contact term proportional to $\delta(r)\,dr$. Open circles mark the insertions at $(\tau_1,r_1)=(-2,2)$ and $(\tau_2,r_2)=(2,2)$, with $\epsilon_1=-1$ and $\epsilon_2=+1$. The dashed lines show the Wilson paths from radial infinity to each insertion. Arrows indicate direction, and color gives $e$ times the Euclidean magnitude of the component pair in each panel. Gray curves trace streamlines of the real potential. The two circulation centers (filled dots) move toward the insertions as the coupling increases.}
  \label{pic:photon-configuration}
\end{figure}

The calculations for the all-order in $e$ result are performed in Appendix.~\ref{sec:derivation4}. The relevant results are given by Equ.~(\ref{eq:barsigmacl}) and Equ.~(\ref{eq:sigmaperpcl}). Putting them together, we have in the $\beta\rightarrow\infty$ limit
\begin{equation}
\begin{split}
    \sigma_{\text{cl}}(\tau,r)&=\bar{\sigma}_{\text{cl}}(r)+\sigma^{\perp}_{\text{cl}}(\tau,r)=\sigma^{\perp}_{\text{cl}}(\tau,r)\\&=\frac{1}{e}\sum_{i=1}^{2}\log(r+r_i-i\epsilon_i (\tau-\tau_{i}))+\frac{1}{2e}\sum_{i=1}^2 (Q_{\nu}-Q_0)(\frac{(\tau-\tau_i)^2+r^2+r_i^2}{2r_i r})\\&-\frac{i}{2e}\sum_{i=1}^{2}\epsilon_{i}(\tau-\tau_{i})\int_{r_i}^{\infty}\frac{ds}{rs}(Q'_{\nu}-Q'_0)(\frac{(\tau-\tau_i)^2+r^2+s^2}{2s r})\,,
    \end{split}
\end{equation}
where we have
\begin{equation}
t_i\equiv\tau-\tau_i\,,\quad
z_i(u,s)\equiv\frac{t_i^2+u^2+s^2}{2us},\quad
H(z)\equiv Q_\nu(z)-Q_0(z),\quad
\nu\equiv\frac{\sqrt{1+e^2/(2\pi^2)}-1}{2}.
\end{equation}
Finally, the corresponding configurations for $a_{\mu}$ and $\theta$ are gauge equivalent to
\begin{equation}
\begin{split}
\theta_{\mathrm{cl}}(\tau,r)
=&i\sum_{i=1}^2\epsilon_i\log\!\left(
  \frac{r+r_i-i\epsilon_i t_i}{r_i-i\epsilon_i t_i}\right)-\frac{1}{2}\sum_{i=1}^2\int_0^r du\,\frac{t_i}{ur_i}
  H'\!\bigl(z_i(u,r_i)\bigr)\\
&+\frac{i}{2}\sum_{i=1}^2\epsilon_i\int_0^r du\int_{r_i}^\infty ds\,
  \left[\frac{H'\!\bigl(z_i(u,s)\bigr)}{us}
  +\frac{t_i^2}{u^2s^2}H''\!\bigl(z_i(u,s)\bigr)\right]\,,\label{eq:theta-cl-finite-e}
  \end{split}
\end{equation}
\begin{equation}
 \begin{split}
a_{\tau,\mathrm{cl}}(\tau,r)
=&-\frac{1}{e}\sum_{i=1}^2\frac{1}{r+r_i-i\epsilon_i t_i}-\frac{1}{2e}\sum_{i=1}^2\frac{r^2-r_i^2-t_i^2}{2r^2r_i}
   H'\!\bigl(z_i(r,r_i)\bigr)\\
&+\frac{i}{2e}\sum_{i=1}^2\epsilon_i t_i\int_{r_i}^\infty ds\,
  \left[\frac{r^2-s^2-t_i^2}{2r^3s^2}H''\!\bigl(z_i(r,s)\bigr)
  -\frac{H'\!\bigl(z_i(r,s)\bigr)}{r^2s}\right]\,,\label{eq:atau-cl-finite-e}
  \end{split}
\end{equation}
\begin{equation}
\begin{split}
a_{r,\mathrm{cl}}(\tau,r)
=&\frac{2\pi\tau}{e\beta}\,\delta(r)
   -\frac{i}{e}\sum_{i=1}^2\frac{\epsilon_i}{r+r_i-i\epsilon_i t_i}+\frac{1}{2e}\sum_{i=1}^2\frac{t_i}{rr_i} H'\!\bigl(z_i(r,r_i)\bigr)\\
&-\frac{i}{2e}\sum_{i=1}^2\epsilon_i\int_{r_i}^\infty ds\,
  \left[\frac{H'\!\bigl(z_i(r,s)\bigr)}{rs}
  +\frac{t_i^2}{r^2s^2}H''\!\bigl(z_i(r,s)\bigr)\right]\,.\label{eq:ar-cl-finite-e}
\end{split}
\end{equation}
This resulting configuration of the photon is plotted in Fig.\ref{pic:photon-configuration} for different values of the coupling $e$. We can see that the proposal in \cite{Csaki:2024ajo} that the photon forms vortex configurations with cores at the fermion insertions emerges only at large values of the coupling $e$.

\subsection{What Contributes to the First Chern Character?}
Having understood the final photon configuration, let's study its topological property. In this subsection, we will analyze its first Chern-character
\begin{equation}
    \text{Ch}_{1}=\frac{e}{4\pi}\int F=\frac{e}{4\pi}\int d\tau dr E_{r}\,.\label{eq:Ch1}
\end{equation}
The corresponding electric field of Equ.~(\ref{eq:atau-cl-finite-e}) and Equ.~(\ref{eq:ar-cl-finite-e}) is
\begin{equation}
    E_{r}=\frac{2\pi}{e\beta}\delta(r)+\frac{e}{16\pi^2 r^2}\sum_{i=1}^{2}Q_{\nu}(z_{i}(r,r_i))-\frac{ie}{16\pi^2 r^2}\sum_{i=1}^{2}\epsilon_i\int_{r_i}^{\infty}ds\frac{t_i}{rs}Q'_{\nu}(z_i(r,s))\,.\label{eq:Er}
\end{equation}
In the above equation, we have taken the $\beta\rightarrow\infty$ limit for the last two terms but not the first term. In fact, if we compute the Chern-character in Equ.~(\ref{eq:Ch1}) in the finite $\beta$ case before we take the $\beta\rightarrow\infty$ limit, the last two terms in Equ.~(\ref{eq:Er}) won't contribute as they are from the $\tau$-periodic modes of the fluctuations, and they must integrate to zero in $\tau$. The result is
\begin{equation}
    \text{Ch}_{1}=\frac{e}{4\pi}\int F=\frac{e}{4\pi}\int_{0}^{\beta} d\tau \int_0^{\infty}dr E_{r}=\frac{e}{4\pi}\frac{2\pi}{e\beta}\beta=\frac{1}{2}\,.\label{eq:Ch1a}
\end{equation}
However, if we take the $\beta\rightarrow\infty$ limit first and then compute the Chern-character Equ.~(\ref{eq:Ch1}), then the first term in Equ.~(\ref{eq:Er}) is zero and only the last two terms contribute. The result is
\begin{equation}
\begin{split}
    \text{Ch}_{1}&=\frac{e}{4\pi}\int F=\frac{e}{4\pi}\int_{-\infty}^{\infty} d\tau \int_0^{\infty}dr E_{r}\\&=\frac{e}{4\pi}\int_{-\infty}^{\infty} d\tau \int_0^{\infty}dr\Big[\frac{e}{16\pi^2 r^2}\sum_{i=1}^{2}Q_{\nu}(z_{i}(r,r_i))-\frac{ie}{16\pi^2 r^2}\sum_{i=1}^{2}\epsilon_i\int_{r_i}^{\infty}ds\frac{t_i}{rs}Q'_{\nu}(z_i(r,s))\Big]\\&=\sum_{i=1}^{2}\frac{1}{4}=\frac{1}{2}\,,\label{eq:Ch1b}
    \end{split}
\end{equation}
which is the same as Equ.~(\ref{eq:Ch1a}). However, we should notice that Equ.~(\ref{eq:Ch1a}) and Equ.~(\ref{eq:Ch1b}) got the same results from rather different contributions. The result in Equ.~(\ref{eq:Ch1a}) is purely from the leading order effect in the weak-coupling limit $e\rightarrow0$ but Equ.~(\ref{eq:Ch1b}) requires an all-order result in $e$.  More precisely, in the $\beta\rightarrow\infty$ limit, the asymptotic behavior of the photon in Equ.~(\ref{eq:atau-cl-finite-e}) and Equ.~(\ref{eq:ar-cl-finite-e}) at $r,\tau\rightarrow\infty$ is the same as Equ.~(\ref{eq:dk+dk}) for any values of $e$ but near $r=0$ we have
\begin{equation}
\lim_{r\rightarrow0}ea_{\tau}=0\,,\quad\lim_{r\rightarrow0}\lim_{e\rightarrow0}ea_{\tau} =-\sum_{i=1}^{2}\frac{1}{r_{i}-\epsilon_i\tau_i}\,.
\end{equation}
Thus, at finite $e$ we have
\begin{equation}
\begin{split}
    \text{Ch}_{1}&=\frac{e}{4\pi}\int F=\frac{e}{4\pi}\int_{\infty} a_{\text{cl}}-\frac{e}{4\pi}\int_{-\infty}^{\infty}d\tau a_{\tau,\text{cl}}(\tau,0)\\&=\frac{1}{4\pi}\int_{\infty}(d\kappa_1+d\kappa_2)-0\\&=\frac{1}{4\pi}(\pi+\pi)=\frac{1}{2}\,,
    \end{split}
\end{equation}
and we won't get the same result if we send $e\rightarrow0$ first.

\begin{figure}
    \centering
    \includegraphics[width=\linewidth]{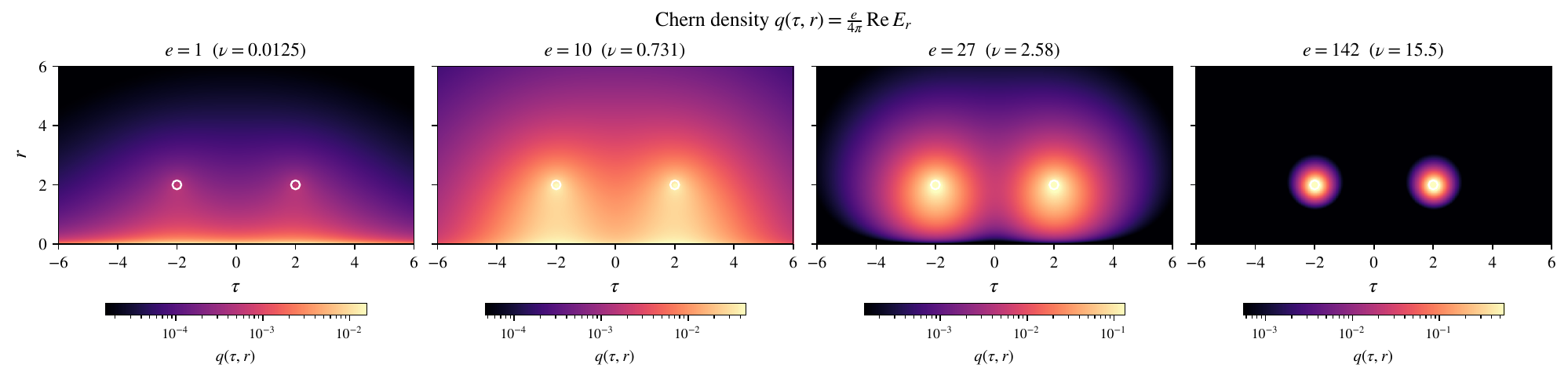}
    \caption{\small The Chern density $q(\tau,r)=\frac{e}{4\pi}\text{Re}\,E_r=\frac{e^2}{64\pi^3r^2}\sum_{i=1}^{2}Q_{\nu}\big(z_i(r,r_i)\big)$ from Equ.~(\ref{eq:Er}) in the $(\tau,r)$ plane at $\beta\rightarrow\infty$, for $e=1,10,27,142$ (left to right). Open circles mark the fermion insertions at $(\tau_1,r_1)=(-2,2)$ and $(\tau_2,r_2)=(2,2)$. The color scale is logarithmic and is set separately in each panel. At weak coupling the density is concentrated along the monopole core $r=0$. As $e$ increases it moves outward, and at large $e$ it is localized around the insertions. In every panel $q$ integrates to $\text{Ch}_1=\frac{1}{2}$.}
    \label{pic:chern_density_map}
\end{figure}

\begin{figure}
    \centering
    \includegraphics[width=\linewidth]{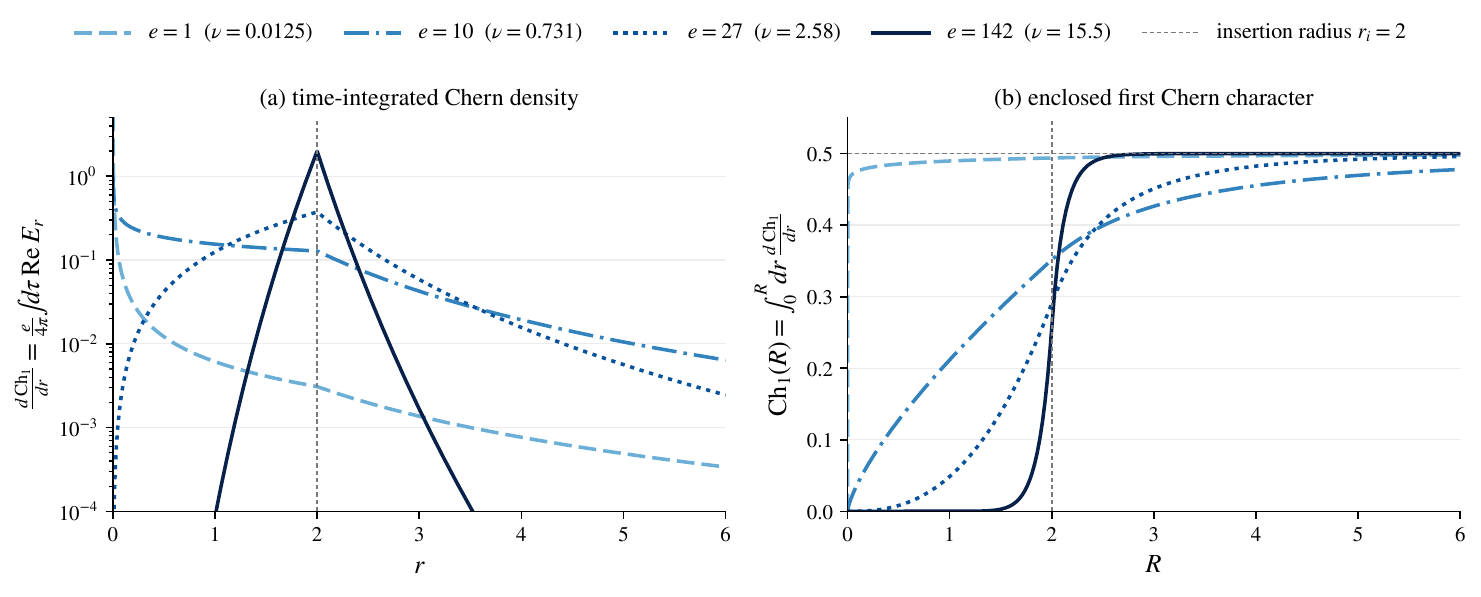}
    \caption{\small Radial distribution of the first Chern character of the photon saddle at $\beta\rightarrow\infty$, for $e=1,10,27,142$, with two fermion insertions at $(\tau_1,r_1)=(-2,2)$ and $(\tau_2,r_2)=(2,2)$. (a) The time-integrated Chern density $\frac{d\,\text{Ch}_1}{dr}=\frac{e}{4\pi}\int_{-\infty}^{\infty}d\tau\,\text{Re}\,E_r$ obtained from Equ.~(\ref{eq:Er}). The imaginary part of $E_r$ is odd in $\tau-\tau_i$ and integrates to zero. The contact term proportional to $\delta(r)$ is absent at $\beta\rightarrow\infty$. At small $e$ the density behaves as $r^{\nu-1}$ near the core, and at large $e$ it is sharply peaked at the insertion radius. (b) The enclosed first Chern character $\text{Ch}_1(R)=\int_0^R dr\,\frac{d\,\text{Ch}_1}{dr}$. Each insertion contributes $\frac{\nu+1}{4(2\nu+1)}(R/r_i)^{\nu}$ for $R<r_i$ and $\frac{1}{4}-\frac{\nu}{4(2\nu+1)}(r_i/R)^{\nu+1}$ for $R>r_i$, with $\nu(\nu+1)=\frac{e^2}{8\pi^2}$, so $\text{Ch}_1(R)\rightarrow\frac{1}{2}$ at large $R$ for every $e$. At fixed $R$ it tends to $\frac{1}{2}$ as $e\rightarrow0$, so the Chern character concentrates at the monopole core in the weak-coupling limit. The dashed vertical lines mark the insertion radius $r_i=2$.}
    \label{pic:chern_density_profiles}
\end{figure}

As a more intuitive way to see the $e\rightarrow0$ subtlety, we can determine where topological charge is localized for different values of $e$. Since the first Chern-Character is real, let's focus on the real part of Equ.~(\ref{eq:Er}) with the first term ignored. We can integrate this real part of \eqref{eq:Er} but with the $r$-integral restricted from $r=0$ to a fixed radius $R<r_i$. First, we have
\begin{equation}
    \Rint d \tau Q_{\nu} \left(\frac{t_i^2+r^2+r_i^2}{2rr_i}\right) = \frac{2\pi}{2\nu+1}\frac{r_<^{\nu+1}}{r_>^{\nu}}\,,\label{eq:density} 
\end{equation}
where $r_< = \mathrm{min}(r,r_i)$  and $r_>= \mathrm{max}(r,r_i)$. Then we integrate $r$ from $0$ to $R$, so we have $r_> = r_i,r_<=R$. Therefore, we get an expression for the topological charge inside $R$
\begin{equation}
    \mathrm{Ch_1}(R) = \frac{e^2}{64\pi^3}\frac{2\pi}{2\nu+1}\int_0^R dr \frac{r^{\nu-1}}{r_i^{\nu}} = \frac{\nu+1}{4(2\nu+1)}\left(\frac{R}{r_i}\right)^{\nu}\,.
\end{equation}
If we fix $R$ and take the $e \to 0$ limit first, then we have $\nu \approx e^2/8\pi^2 \to 0$ and so $(R/r_i)^{\nu} \to 1$, which implies that the total topological charge inside $R$ barely changes with $R$. Hence, all the topological charge, i.e. Ch$_1$, is localized very close to $r=0$.\footnote{We thank Zohar Komargodski for suggesting this analysis.} This can also be seen by directly plotting the real part of Equ.~(\ref{eq:Er}) and Equ.~(\ref{eq:density}). We plot them in Fig.\ref{pic:chern_density_map} and Fig.\ref{pic:chern_density_profiles} (a).

It is an interesting problem to understand why the leading order result in $e$ is enough to give the correct first Chern-character at finite $\beta$ but not at $\beta\rightarrow\infty$. This is in fact true for any higher isorotation instanton configurations in Equ.~(\ref{eq:configuration}) with first Chern-Character $-\frac{w}{2}$ in the corresponding anomalous fermion correlators. We leave this problem for future work.

\section{From Isorotation Instantons to the Winding Rotor}\label{sec:reducetorotor}
In this section, we provide a more direct translation from the  instanton analysis for the anomalous fermion correlators in Sec.~\ref{sec:directanalysisi} to the rotor model analysis in \cite{Geng:2026xob}. 

First, we note that these two analyses must give the same results in the limit we are considering, i.e. $e\rightarrow0$, $m_{W}\rightarrow\infty$ with $I=\frac{4\pi}{e^2m_{W}}$ fixed and $\beta$ is initially taken as finite and sent to infinite at the end. This is because the validity of the rotor model itself crucially relies on this limit \cite{Geng:2026xob}. More precisely, the rotor, a compact quantum mechanical degree of freedom $\alpha(t)=\alpha(t)+2\pi$, fully captures the dynamical part of the $\theta$ and $a_{\mu}$ system in the $e\rightarrow0$ limit. This is because the Gauss' law constraint of the $\theta$ and $a_{\mu}$ system is solved by
\begin{equation}
    \theta(\tau,r)=\hat{\alpha}(\tau)f(r)\,,\quad a_{0}(\tau,r)=0\,,\quad a_{r}(\tau,r)=-\frac{\hat{\alpha}(\tau)}{e}f'(r)\,,\label{eq:solmode}
\end{equation}
and this is how the rotor was introduced in \cite{Geng:2026xob}. In the $e\rightarrow0$ limit, the fermion decouples from the Gauss' law constraint so Equ.~(\ref{eq:solmode}) is the exact solution of the Gauss' law constraint. Therefore, turning on the fermion and coupling it to the configuration Equ.~(\ref{eq:solmode}) precisely captures the physics in the $e\rightarrow0$ limit of the full s-wave fermion, $\theta$ and $a_{\mu}$ system we studied in this paper.

Second, let's provide a more precise mapping to the fermion-rotor model. Substituting Equ.~(\ref{eq:solmode}) to Equ.~(\ref{eq:Euclideanatheta}), we get
\begin{equation}
    S_{\text{gauge}}^{E}=\frac{I}{2}\int_{0}^{\beta}d\tau \dot{\alpha}^2\,,\quad I=\frac{4\pi}{e^2 m_{W}}\,,
\end{equation}
which is indeed the classical action of the rotor in \cite{Geng:2026xob}. Substituting Equ.~(\ref{eq:solmode}) to Equ.~(\ref{eq:Gamma}), we get the fermion-induced quantum effective action
\begin{equation}
    \Gamma=\frac{N_f}{2}\sum_{n=1}^{\infty}n\alpha_{n}\alpha_{-n}\,,
\end{equation}
which precisely reproduces the fermion-induced quantum effective action of the rotor in \cite{Geng:2026xob}. In fact, the isorotation instanton solution Equ.~(\ref{eq:solution}) matches the on-shell winding rotor configuration in \cite{Geng:2026xob}
\begin{equation}
    \alpha_{w}(\tau)=\frac{2\pi \tau w}{\beta}\,.
\end{equation}
Furthermore, using Equ.~(\ref{eq:framefermion}) and substituting Equ.~(\ref{eq:solmode}) into the fermion zero-mode wavefunction Equ.~(\ref{eq:zeromoderesult}) gives
\begin{equation}
    \psi_{f,r}^{0}(\tau,x)=e^{\frac{i\theta(\tau,r_{m})}{2}\text{sign}(x)}\Psi_{f,r}^{0}(\tau,x)=\sqrt{\mu}e^{\frac{2\pi i}{\beta}(\tau-ix)(r+\frac{w}{2}\text{sign}(x))}e^{\frac{i}{2}\text{sign}(x)\alpha_0+i\text{sign}(x)\sum_{nx<0}\alpha_{n}e^{\frac{2\pi in}{\beta}(\tau-ix)}}\,,
\end{equation}
which is exactly the same as Equation. (3.67) in \cite{Geng:2026xob} with $q_{f}=\frac{1}{2}$. Finally, substituting Equ.~(\ref{eq:solmode}) into the Wilson line we used in Equ.~(\ref{eq:dressed2pt}), we get
\begin{equation}
    e^{\frac{ie}{2}\text{sign}(x_i)\int_{P_{L}}^{(\tau_i,|x_i|)}a}=e^{\frac{i}{2}\text{sign}(x_i)\alpha(\tau_{i})(1-f(|x_i|))}=1\,,
\end{equation}
which is consistent with the fact that in the calculations of the anomalous fermion correlators in \cite{Geng:2026xob} we don't do any Wilson-line dressing to the fermion. 

As a summary, all the ingredients in the fermion-rotor model in \cite{Geng:2026xob} have been reproduced from our instanton analysis.

\section{Uplifting the Rotor Resolution of the Monopole Unitarity Puzzle}\label{sec:resolveunitaritypuzzle}
What becomes of a single $s$-wave fermion after it hits the monopole? Consider an incoming fermion of flavor $g$ and electric charge $-\frac{e}{2}$. Due to the boundary condition for the fermions in the monopole background \cite{Geng:2026xob}, the outgoing fermion of the same flavor has charge $+\frac{e}{2}$, which seems to violate charge conservation if there is no electric charge deposited into the monopole. An outgoing anti-fermion has the right charge, but it belongs to the conjugate representation of the $SU(N_f)$ flavor group. For $N_f=2$ the doublet of the flavor $SU(2)$ and its conjugate are equivalent representations, so it seems to be fine for the outgoing fermion to be the anti-fermion. Nevertheless, for more than two flavors even a state with several ordinary outgoing particles would run into trouble. Charge conservation requires one more anti-fermion than fermion in the outgoing particles, so the generator $z=e^{\frac{2\pi i}{N_f}}$ of the $Z_{N_f}$ center of the flavor $SU(N_{f})$, which is free from the ABJ anomaly, acts on the outgoing state as $z^{*}=z^{-1}$. However, it acts on the incoming fermion by $z$. Where, then, is the outgoing state with the quantum numbers we started with? This is the monopole unitarity puzzle \cite{vanBeest:2023dbu,vanBeest:2023mbs,Loladze:2024ayk,Loladze:2025jsq}.

The low-energy BCFT description of the scattering process \cite{vanBeest:2023dbu,vanBeest:2023mbs} suggests that the incoming $-\frac{e}{2}$-charged fermion will be converted to an outgoing $\frac{e}{2}$-charged fermion dressed by a $-e$-charged topological twist line to the monopole core.\footnote{A recent test of the proposed outgoing state appears in \cite{Cordova:2026dtw}.} This proposal is confirmed in the rotor model in \cite{Loladze:2025jsq,Geng:2026xob}, with a long-standing energy conservation puzzle resolved in \cite{Geng:2026xob}. In this section, we will identify this topological line operator in terms of $a_\mu$ and $\theta$, and compute the amplitude for propagation into the resulting dressed outgoing state. This result provides a 4d uplift of the proposal \cite{vanBeest:2023dbu,vanBeest:2023mbs} for the monopole unitarity puzzle. We keep the number of flavors general throughout. For the four-dimensional $SU(2)$ theory, $N_f$ is even so that the fermion doublets are free of the $SU(2)$ global anomaly \cite{Geng:2026xob}.

\paragraph{Following the fermion through the core.}
On the unfolded line the fermion moves from $x<0$ to $x>0$. Its Heisenberg time evolution follows the equation of motion follows from Equ.~(\ref{eq:fermionunfolded1}),
\begin{equation}
    \big(i\partial_{+}-\frac{e}{2}\text{sign}(x)a_{t}(t,|x|)-\frac{e}{2}a_{r}(t,|x|)+\theta(t,r_{m})\delta(x)\big)\psi_{f}(t,x)=0\,.
\end{equation}
The fermion at $(t,x)$ passes through the core at time $t-x$. Integrating the equation along this trajectory gives
\begin{equation}
    \psi_{f}(t,x)=e^{\frac{if(x)}{2}\big(\theta(t-x,r_{m})-e\int_{(t-x,0)}^{(t,|x|)}a\big)}\psi_{f}^{s}(t-x)\,,\label{eq:Heisenbergpsi}
\end{equation}
Here $\psi_f^s(t-x)$ is smooth across the core. The line integral follows the trajectory on the physical half-line, through points $(t-x+\text{sign}(x)\rho,\rho)$ with $0\leq\rho\leq |x|$. Differentiating along the trajectory recovers the photon coupling in the equation of motion. The jump of $f(x)=\text{sign}(x)$ at $x=0$ gives the term proportional to $\theta(t,r_m)\delta(x)$. As a check, on the rotor configuration of Equ.~(\ref{eq:solmode}) we can do the radial integral before shrinking the core. This gives
\begin{equation}
    \psi_{f}(t,x)=e^{i\frac{\hat{\alpha}(t-x)}{2}f(x)}\psi^{s}_{f}(t-x)\,,\label{eq:dressfermionrotor}
\end{equation}
in agreement with the solution of the Heisenberg time-evolution of the fermion in \cite{Geng:2026xob}.

Let $X_2=(t_2,x_2)$ be on the incoming branch and $X_1=(t_1,x_1)$ on the outgoing branch, so $x_1>0>x_2$. We write $r_i=|x_i|$ and $P_i=(t_i,r_i)$. In the fermion-rotor model, i.e. from the result Equ.~(\ref{eq:dressfermionrotor}), the incoming and outgoing branches carry opposite phases $e^{\mp i\frac{\hat{\alpha}(t-x)}{2}}$. Therefore, relative to the incoming fermion, the outgoing fermion is dressed by an operator $\mathcal{T}=e^{i\hat{\alpha}(t-x)}$, which was found in \cite{Geng:2026xob} to be exactly the twist operator as proposed in \cite{vanBeest:2023dbu,vanBeest:2023mbs} in the low-energy limit. Comparing Equ.~(\ref{eq:dressfermionrotor}) and Equ.~(\ref{eq:Heisenbergpsi}), we can see that the uplift of the topological twist in our $a_{\mu}$ and $\theta$ theory is 
\begin{equation}
    \mathcal{T}(X_1)=\exp\!\bigg[i\theta(t_1-x_1,r_m)-ie\int_{(t_1-x_1,0)}^{(t_1,|x_1|)}a\bigg]\,.\label{eq:outgoingtwist}
\end{equation}
Under the gauge transformation $a\to a+d\delta$ with $\theta\rightarrow\theta-e\delta$, we have
\begin{equation}
    \mathcal{T}(X_{1}) \to e^{-ie\delta(t_1,r_1)}\mathcal{T}(X_1)\,,\label{eq:Tgauge}
\end{equation}
We note that the $\theta$ in Equ.~(\ref{eq:outgoingtwist}) at the endpoint inside the monopole core is crucial to ensure Equ.~(\ref{eq:Tgauge}). As a result, attaching $\mathcal{T}^{-1}(X_1)$ to the outgoing fermion, i.e. considering $\mathcal{T}^{-1}(X_1)\psi_{f}(X_1)$ for $x_1>0$, results in an operator that picks up a phase $e^{+ie\frac{\delta(P_1)}{2}}$ under the gauge transform. This charge transformation property is the same as the bare incoming fermion field, and meanwhile they are in the same representation under the flavor $SU(N_f)$. This suggests that the ingoing fermion might be converted to this dressed outgoing fermion.

To find out if the above speculation is true, we have to compute the following gauge invariant two-point function
\begin{equation}
    \mathcal{C}^{\text{tw}}_{fg}(X_1,X_2)=
    \Big\langle T\Big[\mathcal{T}^{-1}(X_1)\psi_f(X_1)
    e^{-\frac{ie}{2}\int_{X_2}^{X_1}a}\psi_g^\dagger(X_2)\Big]\Big\rangle\,.
    \label{eq:twistedfermion2pt}
\end{equation}
Here $\int_{X_2}^{X_1}a$ runs along the straight segment from $P_2$ to $P_1$. Its gauge variation cancels the phase $e^{ie[\delta(P_1)-\delta(P_2)]/2}$ of the two fields. This Wilson line plays a different physical role compared with the line operator $\mathcal{T}$. It is easy to show that for the rotor configuration Equ.~(\ref{eq:solmode})  $\int_{X_2}^{X_1}a=0$. In fact, it is easier for some of our computations if we go to the $\Psi_f$ frame for the fermion. In this frame, from Equ.~(\ref{eq:framefermion}), we have 
\begin{equation}
     \mathcal{C}^{\text{tw}}_{fg}(X_1,X_2)=
    \Big\langle T\Big[\mathcal{T}^{-1}(X_1)e^{i\frac{\theta(t_1,r_m)}{2}\text{sign}(x_1)}\Psi_f(X_1)
    e^{-\frac{ie}{2}\int_{X_2}^{X_1}a}e^{-i\frac{\theta(t_2,r_m)}{2}\text{sign}(x_2)}\Psi_g^\dagger(X_2)\Big]\Big\rangle\,.
    \label{eq:twistedfermion2ptPsi}
\end{equation}
\paragraph{Which winding sector contributes?}
There is an important difference between Equ.~(\ref{eq:twistedfermion2pt}) and the anomalous correlator in Sec.~\ref{sec:puttingtogether}. For $w<0$ there are $|w|$ independent $\Psi$ zero modes per flavor. For $w>0$ the zero modes belong to $\Psi^\dagger$ instead. Each zero mode requires one fermion insertion, while all remaining fermion fields contract in $\Psi,\Psi^\dagger$ pairs. Denoting the numbers of inserted fields by $n_\psi$ and $n_{\psi^\dagger}$, we obtain the selection rule
\begin{equation*}
 n_\psi-n_{\psi^\dagger}=-N_f w.
\end{equation*} The two-flavor insertion $\psi_1\psi_2$ in Equ.~(\ref{eq:dressed2pt}) supplies precisely the two $\Psi$ factors needed at $w=-1$. Here we insert one $\psi_f$ and one $\psi_g^\dagger$. Both Wilson factors and $\theta$ are bosonic, so the excess is zero. \emph{Only $w=0$ contributes to the dressed propagator} Equ.~(\ref{eq:twistedfermion2pt}). The selection rule holds already at finite $\beta$ and $e$. The path integral still sums over fluctuations of the photon and the Goldstone boson $\theta$ within the $w=0$ class.

\paragraph{The fermion propagator in a fixed background.}
For convenience, let's go to the Euclidean signature with a compact time direction $\tau=\tau+\beta$, with $X_i=(\tau_i,x_i)$, $P_i=(\tau_i,r_i)$ and $\epsilon_i=\text{sign}(x_i)$. We consider the anti-periodic spin-structure for the fermions. For a fixed $a_\mu$ and $\theta$ configuration, the fermionic path integral in the $\Psi$ variables gives $\delta_{fg}(D^{-1})$ with two fermion insertions as in Equ.~(\ref{eq:twistedfermion2ptPsi}). Using Equ.~(\ref{eq:Drho}) with $\rho=1$ and $w=0$, we have
\begin{equation}
(D^{-1})=e^{-s(X_1)}D_{0}^{-1}e^{s(X_2)}=e^{-s(X_1)}G_{12}^{E,\beta}e^{s(X_2)},
\end{equation}
where $D_0=\partial_\tau-i\partial_x$, $s=e(\sigma+i\lambda)/2$ and $G_{12}^{E,\beta}$ is the free antiperiodic propagator of a chiral fermion. This implies
\begin{equation}
\begin{split}
 \big\langle T_\tau\Psi_f(X_1)\Psi_g^\dagger(X_2)\big\rangle_{a,\theta}
 =\delta_{fg}\,G^{E,\beta}_{12} e^{-\frac{ie}{2}[\lambda(X_1)-\lambda(X_2)]
              -\frac{e}{2}[\sigma(P_1)-\sigma(P_2)]}\,.
 \label{eq:fixedbackgroundtwist}
\end{split}
\end{equation}

\paragraph{Averaging over the photon and $\theta$.}
Now we have to consider the path integral over different configurations of $a_{\mu}$ and $\theta$. Including the fermion determinants, we have the following full expression for Equ.~(\ref{eq:twistedfermion2pt})
\begin{equation}
 \mathcal{C}^{\text{tw},E}_{fg}(X_1,X_2)=
 \frac{\displaystyle\int \frac{Da_{\mu}D\theta}{\text{Vol}(U(1))}
 e^{-S_{\mathrm{eff},N_f}^{(2)}}\mathcal{T}^{-1}(X_1)e^{-\frac{ie}{2}\int_{X_2}^{X_1}a}
 \big\langle T_\tau\psi_f(X_1)\psi_g^\dagger(X_2)\big\rangle_{a,\theta}}
 {\displaystyle\int \frac{Da_{\mu}D\theta}{\text{Vol}(U(1))}e^{-S_{\mathrm{eff},N_f}^{(2)}}}\,,
 \label{eq:twistedatheta}
\end{equation}
where
\begin{equation*}
S_{\mathrm{eff},N_f}^{(2)}
=S_{\mathrm{gauge}}^{(2)}
+\frac{N_f e^2}{8\pi}\int_0^\beta d\tau\int_0^\infty dr\,(\partial_i\sigma)^2,
\end{equation*}
which has included the contributions from the fermion determinants (see Appendix.~\ref{sec:derivation1}). It is easy to get $\big\langle T_\tau\psi_f(X_1)\psi_g^\dagger(X_2)\big\rangle_{a,\theta}$ from Equ.~(\ref{eq:fixedbackgroundtwist}). To combine the last three factors in the numerator of Equ.~(\ref{eq:twistedatheta}), let's first write the inverse twist in our current Euclidean signature,
\begin{equation}
    \mathcal{T}^{-1}(X_1)=
    e^{-i\theta(\tau_1,r_m)+ie\lambda(P_1)+e[\sigma(P_1)-\sigma(\tau_1-ix_1,0)]}\,,
    \label{eq:euclideantwist}
\end{equation}
where the last term encodes when the outgoing fermion crossed the core. It is easy to see that all the $\lambda$ and $\theta$ dependence in the last three factors in the numerator of Equ.~(\ref{eq:twistedatheta}) mutually cancel. As a result, we have
\begin{equation}
\begin{split}
   & \mathcal{T}^{-1}(X_1)e^{-\frac{ie}{2}\int_{X_2}^{X_1}a}
 \big\langle T_\tau\psi_f(X_1)\psi_g^\dagger(X_2)\big\rangle_{a,\theta}\equiv e^{\int d\tau dr\,J_{\text{tw}}\sigma}\delta_{fg}\,G^{E,\beta}_{12}\\
    &=e^{\frac{e}{2}\bigg[\sigma(P_1)+\sigma(P_2)-2\sigma(\tau_1-ix_1,0)-i\int_{X_2}^{X_1}*d\sigma\bigg]}\delta_{fg}\,G^{E,\beta}_{12}\,.
    \label{eq:twistedsource}
    \end{split}
\end{equation}
The functional integrals over $a_{\mu}$ and $\theta$ can be done following the same steps in  Appendix.~\ref{sec:derivation3}. Following \textbf{Step One} to \textbf{Step Three} there, we have
\begin{equation}
 \mathcal{C}^{\text{tw},E}_{fg}(X_1,X_2)
 =\delta_{fg}G^{E,\beta}_{12}
 \frac{\int D\sigma\,e^{-S_{\mathrm{eff},N_f}[\sigma]+\int J_{\text{tw}}\sigma}}
      {\int D\sigma\,e^{-S_{\mathrm{eff},N_f}[\sigma]}}
 =\delta_{fg}G^{E,\beta}_{12}
 e^{\frac12\int J_{\text{tw}}G_{\sigma,N_f} J_{\text{tw}}}\,,
 \label{eq:twistedgaussian}
\end{equation}
where $S_{\text{eff},N_{f}}[\sigma]$ is a general $N_{f}$ version of Equ.~(\ref{eq:Seffsigma}) and $G_{\sigma,N_f}$ is the corresponding Green's function. It is easy to see that we have
\begin{equation}
    \begin{split}
        S_{\text{eff}}[\sigma]=&\int d\tau dr\Big[2\pi r^2(\partial^2\sigma)^2+ \frac{e^2N_f}{8\pi}(\partial_i\sigma)^2\\&+4\pi g^2(r)(\partial_{i}\sigma)^2-16\pi g(r)g'(r)\partial_{\tau}\sigma (\tau,r)T_{\perp}^{-1}(gg'\partial_{\tau}\sigma)(\tau,r)\Big]\,.\label{eq:SeffsigmaNf}
    \end{split}
\end{equation}
The $\sigma$ path integral can be computed following the same method as in \textbf{Step Four} in appendix ~\ref{sec:derivation3}. The result in the weak-coupling $e\rightarrow0$ and low-energy limit is
\begin{equation}
    \mathcal{C}^{\text{tw},E}_{fg}(X_1,X_2)
 =\delta_{fg}G^{E,\beta}_{12}
 e^{\frac12\int J_{\text{tw}}G^{\perp}_{\sigma,N_f} J_{\text{tw}}}\,\label{eq:Cresult1}
\end{equation}
where
\begin{equation}
G_{\sigma,N_f}^{\perp}(\tau,r;\tau',r')\simeq
\frac{2}{e^2}\sum_{n=1}^\infty
\frac{e^{-k_n(r+r')}\cos[k_n(\tau-\tau')]}
     {\tfrac{N_f}{2}n+\tfrac{4\pi^2 I}{\beta}n^2}.\label{eq:GsigmaNf}
\end{equation}
In Equ.~(\ref{eq:Cresult1}), each cosine of Equ.~(\ref{eq:GsigmaNf}) pairs the mode functions $h_{n,\pm}(\tau,r)=e^{-k_nr\pm ik_n\tau}$ with opposite signs of the frequency. Since the mode functions obeys $*dh_{n,\pm}=\mp i\,dh_{n,\pm}$, the Wilson integral of each mode reduces to an endpoint difference. Substituting this observation into Equ.~(\ref{eq:twistedsource}) gives
\begin{equation}
\begin{split}
 \int d\tau dr\,J_{\text{tw}} h_{n,-}
 &=e\big[h_{n,-}(P_1)-h_{n,-}(\tau_1-ix_1,0)\big]=0\,,\\
 \int d\tau dr\,J_{\text{tw}} h_{n,+}
 &=e\big[h_{n,+}(P_2)-h_{n,+}(\tau_1-ix_1,0)\big]\,.
 \label{eq:twistedmodes}
\end{split}
\end{equation}
The first line vanishes because $r_1=x_1$. The value of $h_{n,-}$ at the outgoing point is $e^{-ik_n\tau_1-k_nx_1}$, which is exactly the same as its value at the core at time $\tau_1-ix_1$. Thus every frequency pair contributes a product with one zero factor to $\int J_{\text{tw}}G_{\sigma,N_f}^{\perp}J_{\text{tw}}$. We emphasize that the proper twist dressing by $\mathcal{T}^{-1}$, i.e. Equ.~(\ref{eq:euclideantwist}), is crucial for these cancellations. Therefore, we finally get a very simple result back in the Lorentzian signature
\begin{equation}
    \mathcal{C}^{\text{tw}}_{fg}(X_1,X_2)=\delta_{fg}G_{12}
    =\frac{\delta_{fg}}{2\pi i}\,
    \frac{1}{(t_1-t_2)-(x_1-x_2)-i\epsilon^{+}\text{sign}(t_1-t_2)}\,.
    \label{eq:twistedpropagator}
\end{equation}

\paragraph{The implication to the outgoing state.}
The pole of $t_2$ in Equ.~(\ref{eq:twistedpropagator}) is at the travel time from $X_2$ through the monopole to $X_1$, and its residue is the free fermion residue. An incoming fermion of flavor $g$ thus propagates into $\mathcal T^{-1}\psi_g$ with the same propagator as a free fermion. This is the single-fermion amplitude of Equation. (3.13) and Equation. (3.14) in \cite{Loladze:2025jsq}, now obtained from the complete $a_\mu$ and $\theta$ theory. The dressed propagator in Equ.~(\ref{eq:twistedpropagator}) has an entirely non-instantonic origin. The outgoing operator $\mathcal T^{-1}\psi_g$ and the incoming insertion $\psi_g^\dagger$ supply one fermion and one conjugate fermion, so only $w=0$ configurations contribute. The same monopole also supports the nonzero-winding configurations that generate the anomalous correlator in Sec.~\ref{sec:puttingtogether}.

Which winding sector contributes depends on how we interpolate the outgoing state. To see this, take $N_f=4$ and an incoming fermion of flavor one. In the infrared theory, $\mathcal T^2$ has the same quantum numbers as operator $\psi_1\psi_2\psi_3\psi_4$ \cite{Loladze:2025jsq}. It follows that $\mathcal T\psi_2^\dagger\psi_3^\dagger\psi_4^\dagger$ and $\mathcal T^{-1}\psi_1$ interpolate the same infrared state, up to the normalization of the composite operator. They both carry an electric charge $-e/2$. With the three-fermion operator at $X_1$, the correlator $\langle\psi_{1}^{\dagger}\mathcal T\psi_2^\dagger\psi_3^\dagger\psi_4^\dagger\rangle$ now contains one conjugate fermion of each flavor.\footnote{Here we ignored the Wilson line dressing. At finite $e$, one should also dress the operators using appropriate Wilson lines to ensure gauge invariance.} These four insertions saturate the four zero modes in the $w=+1$ sector. Thus, the same twist-dressed outgoing state can be probed by the zero-winding propagator computed here or by a correlator in the one-instanton sector.\footnote{We thank Valentin V. Khoze for pointing out this fact.}

\section{Conclusions and Discussions}\label{sec:conclusion}

The compact rotor that describes low-energy fermion scattering in the fermion-rotor model has a direct realization in the fields of a smooth 't Hooft--Polyakov monopole. The phase of the charged $W$-boson field in the monopole core can wind around the Euclidean time circle. This winding configuration sources a radial electric field and gives a finite-action isorotation instanton. With the BPS monopole profiles held fixed, these configuration solves the equations of motion of the gauge field even in the absence of fermion insertions. In the limit $e\to0$, $m_W\to\infty$ at fixed $I=4\pi/(e^2m_W)$, the isorotation instanton field configurations reduce to the winding rotor configurations $\alpha_w(\tau)=2\pi w\tau/\beta$ studied in \cite{Geng:2026xob}. Both the classical action and the quantum effective action of the gauge fields induced by the fermions reduce to those of the rotor. The correspondence extends to the individual fermion zero-mode wavefunctions, which explains why the two descriptions give the same anomalous Callan--Rubakov correlators.

The electric field in the anomalous fermion correlators illustrate both the power and the limits of the rotor description. Anomalous fermion correlators are nonzero, when the fermion insertions saturate the zero modes of an instanton. At finite Euclidean period $\beta$, the winding field $E_r=-\frac{2\pi w}{e\beta}\delta(r)$ in the point-core limit accounts for the entire first Chern character, $\mathrm{Ch}_1=-\frac{w}{2}$. The field sourced by the fermion insertions has zero integrated electric flux. If we first take $\beta\to\infty$, the winding field vanishes on every fixed time interval. The field sourced by the fermion insertions then supplies the full electric flux. The weak-coupling expansion of the electric field is nonuniform near $r=0$, and recovering the integrated flux requires retaining the finite-$e$ field there. It would be interesting to follow this redistribution of flux at large but finite $\beta$ and understand how the leading rotor configuration already captures the answer.

The phase of the charged $W$-boson field also tells us how to follow a single fermion through the monopole core. The outgoing fermion of the same flavor as the incoming fermion carries the opposite electric charge. In the rotor model, the proposed outgoing fermion state, therefore, includes a twist that supplies the mismatched charge. In the gauge theory description, we find that the twist $\mathcal T$ combines the $W$-boson phase at the time the fermion crosses the core, where the $W$-boson is condensed, with a Wilson line along its outgoing trajectory. The dressed operator $\mathcal T^{-1}\psi_f$ carries the same electric charge $-\frac{e}{2}$ as the incoming fermion and transforms in the same flavor representation. A second Wilson line joining the two insertions makes the propagator from an incoming fermion to the dressed outgoing fermion gauge invariant. In the weak-coupling, point-core limit followed by $\beta\to\infty$, this propagator reduces to the free fermion propagator $\delta_{fg}G_{12}$. Its pole occurs at the travel time from the incoming insertion through the monopole to the outgoing insertion, with the residue of a free chiral fermion.

This amplitude has a non-instantonic origin. For any even $N_f$, the dressed propagator contains one fermion and one conjugate fermion, so the zero-mode selection rule $n_\psi-n_{\psi^\dagger}=-N_f w$ selects $w=0$ already at finite $e$ and $\beta$. The $W$-boson phase at the time of core crossing can fluctuate in this sector even though its net winding vanishes. This gives a four-dimensional realization of the dressed channel proposed to resolve the monopole unitarity puzzle in \cite{Maldacena:1995pq,vanBeest:2023dbu,vanBeest:2023mbs,Loladze:2024ayk,Loladze:2025jsq}. For two flavors, an outgoing anti-fermion of the other flavor also has the required quantum numbers. Determining how these two operators overlap with asymptotic states would clarify whether the anomalous correlator and the dressed propagator probe the same physical final state.

\section*{Acknowledgments}
We thank Shi Chen, Diego García-Sepúlveda, Tony Gherghetta, Yuta Hamada, Valentin V. Khoze, Ziming Ji, Yikun Jiang, Zhihan Liu, Vazha Loladze, Vinicius Nevoa, Takemichi Okui, Lisa Randall, Matt Reece, John Terning, David Tong, Huy Tran, Mithat \"{U}nsal, Huangyu Xiao, Juven Wang for helpful discussions. We thank Yuta Hamada, Zohar Komargodski, Valentin V. Khoze, Zhihan Liu and David Tong for comments and suggestions on the draft. We thank ChatGPT and Claude for the assistance in clarifying the status of this problem and the relevant literature, the editing of the draft and various calculations. HG is supported by the Gravity, Spacetime, and Particle Physics (GRASP) Initiative from Harvard University.

\appendix

\section{Fermion Determinant and the Quantum Effective Action}\label{sec:derivation1}
In this appendix, we explain the derivation of Equ.~(\ref{eq:Gamma}) and provide the argument for its exactness.

The fermion determinant in Equ.~(\ref{eq:Gamma}) can be computed using the unfolded description Equ.~(\ref{eq:fermionunfolded1}). For convenience, let's define
\begin{equation}
    V(t,x)=\frac{e}{2}\big(\text{sign}(x)\tilde{a}_{t}(t,|x|)+\tilde{a}_{r}(t,|x|)\big)\,.
\end{equation}
Therefore, we have
\begin{equation}
    \frac{\det^{N_{f}}(i\partial_{+}-V)}{\det^{N_{f}} i\partial_{+}}=e^{N_{f}\Tr\log(1+i\partial_{+}^{-1}V)}=e^{i\Gamma[\tilde{a}]}\,.
\end{equation}
The exponential can be computed using the connected Feynman diagrams. In this calculation there are only one-loop Feynman diagrams but there are diagrams with different number of the vertices $V(t,x)$. In the first order, we have
\begin{equation}
    \Gamma^{(1)}[\tilde{a}]=iN_{f}V(0,0)\int\frac{dpdp^{0}}{(2\pi)^2}\frac{1}{p^{0}-p+i\epsilon^{+} \text{sign}(p)}=0\,,
\end{equation}
for which we used
\begin{equation}
    \int_{-\infty}^{\infty} dp_{0}\frac{1}{p^{0}-p+i\epsilon^{+}\text{sign}(p)}=\int_{-\infty}^{\infty} dp_{0}\text{PV}\frac{1}{p_{0}}-i\pi\text{sign}(p)=-i\pi\text{sign}(p)\,,\quad \int_{-\infty}^{\infty}dp\text{ }\text{sign}(p)=0\,.
\end{equation}
In the second order, we have
\begin{equation}
    \begin{split}
        \Gamma^{(2)}[\tilde{a}]=\frac{iN_{f}}{2}\int\frac{d\omega dk}{(2\pi)^2}V(-\omega,-k)V(\omega,k)\int\frac{dp^0 dp}{(2\pi)^2}\Pi(p^0,p,\omega,k)\,,
    \end{split}
\end{equation}
where we have
\begin{equation}
\begin{split}
    \int\frac{dp^0 dp}{(2\pi)^2}\Pi(p^0,p,\omega,k)&=\int\frac{dp^0 dp}{(2\pi)^2}\frac{1}{(p^0-p+i\epsilon^{+}\text{sign}(p))(p^{0}+\omega-p-k+i\epsilon^{+}\text{sign}(p+k))}\,,\\&=i\int\frac{dp}{2\pi}\frac{\Theta(-p)-\Theta(-p-k)}{\omega-k-i\epsilon^{+}(\text{sign}(p)-\text{sign}(p+k))}\,,\\&=\frac{i}{2\pi}\frac{k}{\omega-k+i\epsilon^{+}\text{sign}(k)}\,.
    \end{split}
\end{equation}
Thus, we have
\begin{equation}
       \Gamma^{(2)}[\tilde{a}]=-\frac{N_{f}}{4\pi}\int_{-\infty}^{\infty}\frac{d\omega }{2\pi}\int_{-\infty}^{\infty}\frac{dk}{2\pi}V(-\omega,-k)\frac{k}{\omega-k+i\epsilon^{+}\text{sign}(k)}V(\omega,k)\,.
\end{equation}
In terms of the folded fields $\tilde{a}_{\mu}(t,r)$, we have
\begin{equation}
    V(\omega,k)=e\int_{0}^{\infty}dr\Big[\cos(kr)\tilde{a}_{r}(\omega,r)-i\sin(kr)\tilde{a}_{t}(\omega,r)\Big]\,,
\end{equation}
and for convenience let's define
\begin{equation}
    R(\omega,k)=\sqrt{\frac{2}{\pi}}\frac{e}{2}\int_{0}^{\infty}dr\cos(kr)\tilde{a}_{r}(\omega,r)\,,\quad T(\omega,k)=\sqrt{\frac{2}{\pi}}\frac{e}{2}\int_{0}^{\infty}dr\sin(kr)\tilde{a}_{t}(\omega,r)\,.
\end{equation}
Hence, we have
\begin{equation}
       \Gamma^{(2)}[\tilde{a}]=-\frac{N_{f}}{4\pi}\int_{-\infty}^{\infty}\frac{d\omega }{2\pi}\int_{0}^{\infty}dk\Big[\frac{k|R(\omega,k)-i T(\omega,k)|^2}{\omega-k+i\epsilon^{+}}-\frac{k|R(\omega,k)+iT(\omega,k)|^2}{\omega+k-i\epsilon^{+}}\Big]\,.
\end{equation}
Adding a counter term $\Gamma_{\text{ct}}[\tilde{a}]=-\frac{N_{f}}{2\pi}\int\frac{d\omega}{2\pi}\int_{0}^{\infty}dk |R(\omega,k)|^2$, we have
\begin{equation}
\begin{split}
    \Gamma^{(2)}_{\text{reg}}[\tilde{a}]&=-\frac{N_{f}}{2\pi}\int_{-\infty}^{\infty}\frac{d\omega }{2\pi}\int_{0}^{\infty}dk\Big[\frac{\omega^2|R(\omega,k)|^2+ k^2|T(\omega,k)|^2+i\omega k\big(T^{*}R-R^{*}T\big)(\omega,k)}{\omega^2-k^2+i\epsilon^{+}}\Big]\,,\\&=-\frac{N_{f}}{2\pi}\int_{-\infty}^{\infty}\frac{d\omega }{2\pi}\int_{0}^{\infty}dk\Big[|R(\omega,k)|^2-|T(\omega,k)|^2+\frac{|i\omega T-kR|^2(\omega,k)}{\omega^2-k^2+i\epsilon^{+}}\Big]\,.
    \end{split}
\end{equation}
As a result, in the real space we have
\begin{equation}
    \Gamma^{(2)}_{\text{reg}}=-\frac{N_{f}e^2}{8\pi}\int_{r\geq0} dtdr\tilde{a}_{\mu}(\eta^{\mu\nu}-\partial^{\mu}\frac{1}{\Box_{D}}\partial^{\nu})\tilde{a}_{\nu}(t,r)\,,
\end{equation}
where we have the Dirichlet Green's function
\begin{equation}
    G_{D}(t,r,t',r')=\frac{1}{\Box_{D}}(t,r,t',r')=\int\frac{d\omega}{2\pi}e^{-i\omega(t-t')}\int_{0}^{\infty}\frac{2dk}{\pi}\frac{\sin(kr)\sin(kr')}{\omega^2-k^2+i\epsilon^{+}}\,.
\end{equation}
Furthermore, at higher orders, we have
\begin{equation}
    \Gamma^{(n\geq3)}[\tilde{a}]=0\,.
\end{equation}
This can be seen following the argument in \cite{Geng:2026xob}. We have
\begin{equation}
    \Gamma^{(n)}[\tilde{a}]=\frac{(-1)^{n}i^{n+1}N_{f}}{n}\int_{\mathbb{R}^{2n}} dX_{1}dX_{2}\cdots dX_{n}V(X_{1})G_{12}V(X_{2})\cdots G_{n(n-1)}V(X_{n})G_{n1}\,,\label{eq:Gamman}
\end{equation}
where we denote $X_{i}=(t_{i},x_{i})$ and
\begin{equation}
G_{ij}=\frac{1}{2\pi i}\frac{1}{(t_{i}-t_{j})-(x_{i}-x_{j})-i\epsilon^{+}\text{sign}(t_{i}-t_{j})}\equiv\frac{1}{2\pi i}\frac{1}{D^{\epsilon}_{ij}}\,.
\end{equation}
The expression Equ.~(\ref{eq:Gamman}) can be equivalent written in an ordered form using the following trick
\begin{equation}
\begin{split}
     \Gamma^{(n)}[\tilde{a}]&=\frac{(-1)^{n}i^{n+1}N_{f}}{n}\sum_{\sigma\in S_{n}}\int_{D_{\sigma}} dX_{1}dX_{2}\cdots dX_{n}V(X_{1})G_{12}V(X_{2})\cdots G_{(n-1)n}V(X_{n})G_{n1}\,,\\&=\frac{(-1)^{n}i^{n+1}N_{f}}{n}\sum_{\sigma\in S_{n}}\int_{D_{\sigma}}\prod_{i}dX_{i}F(X_{1},X_{2},\cdots,X_{n})\,,
     \end{split}
\end{equation}
where $D_{\sigma}$ is the subregion of $\mathbb{R}^{2n}$ that obeys $t_{\sigma(1)}>t_{\sigma(2)}>\cdots>t_{\sigma(n)}$. Now we can define
\begin{equation}
    Y_{i}=X_{\sigma(i)}\,,
\end{equation}
which gives
\begin{equation}
    \int_{D_{\sigma}}\prod_{i}dX_{i}F(X_{1},X_{2},\cdots,X_{n})=\int_{O_{n}}\prod_{i}dY_{i}F(Y_{\sigma^{-1}(1)},Y_{\sigma^{-1}(2)},\cdots,Y_{\sigma^{-1}(n)})\,,
\end{equation}
where $O_{n}$ is the subregion of $\mathbb{R}^{2n}$ such that $s_{1}>s_{2}>\cdots>s_{n}$ with $Y_{i}=(s_{i},y_{i})$. Summing over the permutation, we have
\begin{equation}
    \sum_{\sigma\in S_{n}}\int_{D_{\sigma}}\prod_{i}dX_{i}F(X_{1},X_{2},\cdots,X_{n})=\int_{O_{n}}\prod_{i}dY_{i}V(Y_{i})\sum_{\rho\in S_{n}}G_{\rho(1)\rho(2)}\cdots G_{\rho(n-1)\rho(n)}G_{\rho(n)\rho(1)}\,.\label{eq:target0}
\end{equation}
Now let's focus on the permutation sum
\begin{equation}
\begin{split}
    &\sum_{\rho\in S_{n}}G_{\rho(1)\rho(2)}\cdots G_{\rho(n-1)\rho(n)}G_{\rho(n)\rho(1)}=\sum_{S}G_{S(1)S(2)}\cdots G_{S(n-1)S(n)}G_{S(n)S(1)}\,,\\&=\sum_{S}\sum_{i=1,\cdots,n-1}G_{S(1)S(2)}\cdots G_{S(i-1)S(i)}  G_{S(i)n}G_{nS(i+1)}G_{S(i+1)S(i+2)}\cdots G_{S(n-1)S(n)}G_{S(n)S(1)}\,,\label{eq:sumorder}
    \end{split}
\end{equation}
where $S\in \{\text{n-vertex circle}\}$. The following identity is important for us
\begin{equation}
    G_{S(i)n}G_{nS(i+1)}=G_{S(i)S(i+1)}\big(G_{S(i)n}-G_{S(i+1)n}\big)+R^{\epsilon}_{S(i)S(i+1),n}\,,\label{eq:identity}
\end{equation}
where the remainder term $R^{\epsilon}_{S(i),S(i+1),n}$ is of order $\mathcal{O}(\epsilon^{+})$. It is easy to see that plugging Equ.~(\ref{eq:identity}) into Equ.~(\ref{eq:sumorder}) results in only the remainder terms surviving the sum. The remainder terms are of order $\mathcal{O}(\epsilon^{+})$, so it is tempting to say that they will be zero in the limit $\epsilon^{+}\rightarrow0$. However, we have to ensure that the integrals won't give factors of inverse powers of $\epsilon^{+}$. Thus, it will take some extra effort to establish the vanishing of Equ.~(\ref{eq:target0}) and thus $\Gamma^{(n\geq3)}[\tilde{a}]$. Since $\epsilon^{+}$ is a length scale, to ensure that there is no inverse powers of $\epsilon^{+}$ generated by the integral, i.e. not UV singularity, it is enough to focus on compact supported and smooth configurations of $V(t,x)$.

Without loss of generality, let's consider the contribution from $R^{\epsilon}_{ij,n}$ to the result with $s_i>s_j>s_n$.\footnote{Remember that we always have $s_i>s_n$ and $s_j>s_n$.} In this case, we have
\begin{equation}
    R^{\epsilon}_{ij,n}=-\frac{i\epsilon^{+}}{D^{\epsilon}_{ij}D^{\epsilon}_{in}D^{\epsilon}_{jn}}\,.
\end{equation}
Let's define
\begin{equation}
    Q_{\epsilon}(s_{i},y_{i},s_{j},y_{j};s_{n})=\int_{-\infty}^{\infty} dy_{n}\frac{V(s_{n},y_{n})}{D^{\epsilon}_{in}D^{\epsilon}_{jn}}\,,
\end{equation}
with which we have
\begin{equation}
    \int dy_{n}V(s_{n},y_{n})R^{\epsilon}_{ij,n}=\epsilon^{+}G^{\epsilon}_{ij}Q_{\epsilon}(s_{i},y_{i},s_{j},y_{j};s_{n})\,.
\end{equation}
Let's define
\begin{equation}
    I_{\epsilon}^{S}(s_{1},\cdots,s_{n})=\epsilon^{+}\int_{\mathbb{R}^{n-1}}d^{n-1}y\prod_{a=1}^{n-1}V(s_{a},y_{a})Q_{\epsilon}(s_{i},y_{i},s_{j},y_{j};s_{n})G_{S(1)S(2)}\cdots G_{S(n-1)S(n)}G_{S(n)S(1)}\,.\label{eq:IS}
\end{equation}
The total contributions from the remainders to Equ.~(\ref{eq:target0}) are the time integral of $I^{S}_{\epsilon}(s_{1},\cdots,s_{n})$ under the constraint $s_{1}>s_{2}>\cdots >s_{n}$ with a sum over the circles $S$. For generality, it is enough to consider a particular $S$. First, we consider the regularity of $Q_{\epsilon}$ as $\epsilon^{+}\rightarrow0$. We can write $Q_{\epsilon}$ as
\begin{equation}
    Q_{\epsilon}=-\int_{0}^{1}du\int_{0}^{\infty} dk k e^{-\epsilon^{+}k}e^{-ik(s_u-s_n-y_u)}V(s_n,k)\,,
\end{equation}
where
\begin{equation}
    s_u=u s_i+(1-u)s_j\,,\quad y_u=uy_i+(1-u)y_j\,,
\end{equation}
and 
\begin{equation}
    V(s_n,k)=\int_{-\infty}^{\infty} dy e^{-iky}V(s_n,y)\,.
\end{equation}
Thus, we have
\begin{equation}
    |\partial_{y_{i}}^{r_i}\partial_{y_{j}}^{r_{j}}Q_{\epsilon}|\leq\int_{0}^{\infty}dk k^{r_{i}+r_{j}+1}|V(s_{n},k)|\,.\label{eq:bound1}
\end{equation}
Therefore, for smooth and compactly supported $V(t,x)$ whose Fourier transform decreases faster than any power of $k$, every bound in Equ.~(\ref{eq:bound1}) is finite and independent of $\epsilon^{+}$. Therefore, $Q_{\epsilon}$ is also a smooth and compactly supported function. The spatial integrals in Equ.~(\ref{eq:IS}) can be transformed into momentum space integrals by noticing that
\begin{equation}
    G_{ij}=\text{sign}(s_{i}-s_{j})\int_{0}^{\infty}\frac{dp}{2\pi}e^{-\epsilon^{+}p}e^{-ip\text{ sign}(s_{i}-s_{j})s_{ij}+ip\text{ sign}(s_{i}-s_{j})y_{ij}}.
\end{equation}
Therefore, we have
\begin{equation}
   | I^{S}_{\epsilon}(s_1,\cdots,s_{n})|\leq\epsilon^{+}\int_{\mathbb{R}^{n-1}}d^{n-1}pF(s_{1},\cdots,s_{n},q_1(p),\cdots,q_{n}(p))e^{-\epsilon^{+}(p_1+\cdots+p_{n-1})}=\epsilon^{+}C_{n}\,,
\end{equation}
where $F(s_1,\cdots,s_{n},q_{1}(p),\cdots,q_{n}(p))$ is the Fourier transform of $\prod_{a=1}^{n-1}V(s_a,y_a)Q_{\epsilon}(s_{i},y_i,s_{j},y_j,s_{n})$, $q_{a}(p)$'s are linear functions of $p_{a}$'s with an empty kernel for $p_{a}\geq0$\footnote{The empty kernel implies that when any $p_{a}$ becomes large, there must be at least one $q_{b}$ that becomes large correspondingly. This ensures the finiteness of the integral.} and $C_{n}$ is a finite number. This is because, for smooth and compactly supported $V(t,x)$, the Fourier transform $F(s_1,\cdots,s_{n},p_{1},\cdots,p_{n})$ decreases faster than any power of $p$, and so the momentum integral must be finite. Hence, the restricted time integral of $I^{S}_{\epsilon}$ cannot generate any UV singularity as inverse powers of $\epsilon^{+}$.\footnote{Note that $\epsilon^{+}$ is a length scale.} As a result, in the $\epsilon^{+}\rightarrow0$ limit, the remainders don't contribute at all to Equ.~(\ref{eq:target0}), and so we have proved that
\begin{equation}
    \Gamma^{(n\geq3)}[\tilde{a}]=0\,.
\end{equation}

In summary, with a proper counter term added, we have the exact result for the quantum effective action
\begin{equation}
    \Gamma[\tilde{a}]=\Gamma^{(2)}[\tilde{a}]_{\text{reg}}=-\frac{N_{f}e^2}{8\pi}\int_{r\geq0} dtdr\tilde{a}_{\mu}(\eta^{\mu\nu}-\partial^{\mu}\frac{1}{\Box_{D}}\partial^{\nu})\tilde{a}_{\nu}(t,r)\,.
\end{equation}

\section{Fermion Determinant in the Isorotation Instanton Background}\label{sec:derivation2}
In Appendix.~\ref{sec:derivation1}, we derived the fermion determinant around an empty background with $\tilde{a}_{\mu}(t,x)$ fluctuations. In these cases, the calculation is straightforward as there are no fermion zero modes. However, the results cannot be extrapolated directly to the cases with isorotation instantons, which are the primary focus of this paper. In this section, we will generalize the derivation and the results to these cases.

We will do the calculation in the Euclidean signature, which is the place where the isorotation instantons in Sec.~\ref{sec:abelianinstanton} inhabit. We are interested in the determinant of the following operator from Sec.~\ref{sec:zeromodes}
\begin{equation}
    D\equiv\partial_{\tau}-i\partial_{x}-\frac{2\pi w \tau}{\beta}\delta(x)+i\frac{e}{2}(\partial_{\tau}\lambda-\partial_{x}\sigma)+\frac{e}{2}(\partial_{x}\lambda+\partial_{\tau}\sigma)\,,
\end{equation}
with $w<0$. As we have learned in Sec.~\ref{sec:zeromodes}, this operator contains zero modes. Thus, we are interested in the determinant of this operator in the vector space with the zero modes projected out. More precisely, we are interested in
\begin{equation}
    \frac{\det'D}{\det D_{0}}\,,
\end{equation}
where $D_{0}=\partial_{\tau}-i\partial_{x}$ and each determinant is a result of a path integral with the path integral defined by the Gaussian integration measure. This is what would appear in the calculation of the anomalous fermion correlators in Sec.~\ref{sec:puttingtogether}. For convenience, let's define
\begin{equation}
    s=h+il=\frac{e}{2}(\sigma+i\lambda)\,,\quad D_{w}=D_{0}-\frac{2\pi w\tau}{\beta}\delta(x)\,, \quad D_{0}s=\delta V\,,\label{eq:sDD}
\end{equation}
which implies that
\begin{equation}
    D=D_{w}+\delta V=e^{-s}D_{w}e^{s}\,.
\end{equation}
We will start with considering the following operators
\begin{equation}
    D_{\rho}\equiv e^{-\rho s}D_{w}e^{\rho s}\,,\quad 0\leq\rho\leq1\,,\label{eq:Drho}
\end{equation}
and the zero modes projected out determinant $\det'D_{\rho}$. 

Since we are projecting out the zero modes in $\det'D$, let's first carefully work out the normalizations of the zero modes. The zero modes of $D_{\rho}$ are
\begin{equation}
    \Psi_{f,r}^{0}(\tau,x)=\sqrt{\mu}e^{-\rho s(\tau,x)}e^{i\frac{\pi w(\tau-ix)}{\beta}f(x)+i\frac{2\pi (\tau-ix)}{\beta}r}\,,,\quad\frac{w}{2}<r<-\frac{w}{2}\,.
\end{equation}
For a general profile of the fermion field $\Psi_{f}(\tau,x)$, we expand it into the eigenmodes of the operator $D_{\rho}^{\dagger}D_{\rho}$\footnote{The reason we use $D_{\rho}^{\dagger}D_{\rho}$ instead of $D_{\rho}$ is that the former is a normal operator whose (normalizable) eigenvectors are guaranteed to be orthonormal. Moreover, $D_{\rho}^{\dagger}D_{\rho}$ shares the same zero modes as $D_{\rho}$.}
\begin{equation}
    \Psi_{f}(\tau,x)=\Psi_{f,\text{zero}}(\tau,x)+\Psi_{f,\text{nonzero}}(\tau,x)\,.
\end{equation}
The zero modes part is
\begin{equation}
    \Psi_{f,\text{zero}}(\tau,x)=\sum_{r}c_{f,r}\Psi_{f,r}^{0}(\tau,x)\,,
\end{equation}
where $c_{f,r}$ are dimensionless Grassmann numbers. The dimensionless Gaussian normalization is defined using the norm
\begin{equation}
    (\Psi_{f},\Psi_{f})=\mu'\int_{0}^{\beta}d\tau\int_{-\infty}^{\infty} dx\Psi^{\dagger}_{f}\Psi_{f}(\tau,x)\,,\label{eq:Gaussiannorm}
\end{equation}
where $\mu'$ is another mass scale to set the dimension correct. Under this Gaussian measure we have the Gram matrix of the zero modes
\begin{equation}
    G_{rr'}^{f}[\rho s]=\mu'\int_{0}^{\beta}d\tau\int_{-\infty}^{\infty}dx\Psi_{f,r}^{0*}(\tau,x)\Psi_{f,r'}^{0}(\tau,x)=\mu\mu'\int d\tau dxe^{-2\rho h(\tau,x)}e^{\frac{2\pi w}{\beta}|x|+\frac{2\pi}{\beta}(r+r')x+\frac{2\pi i}{\beta}(r'-r)\tau}\,.\label{eq:Gram}
\end{equation}
As a special case, when $\rho=0$, i.e. for the operator $D_{w}$, we have
\begin{equation}
    G_{rr'}^{f}[0]=\frac{\mu\mu' w\beta^2}{4\pi(r-\frac{w}{2})(r+\frac{w}{2})}\delta_{rr'}\,.\label{eq:Grr'}
\end{equation}
Thus, the projector onto the zero modes space is
\begin{equation}
    P_{\rho}(\tau,x;\tau',x')=\mu'\sum_{r,r'}\Psi_{f,r}^{0}(\tau,x)\big(G^{f}[\rho s]^{-1}\big)_{r,r'}\Psi^{0*}_{f,r'}(\tau',x')\,,
\end{equation}
which acts on a test function $u(\tau,x)$ as 
\begin{equation}
   (P_{\rho}u)(\tau,x)= \int d\tau'dx'P_{\rho}(\tau,x;\tau',x')u(\tau',x')\,,
\end{equation}
and the trace of this projector is
\begin{equation}
    \Tr P_{\rho}=\int d\tau dxP_{\rho}(\tau,x;\tau,x)=\tr (G^{f}[\rho s]^{-1}G^{f}[\rho s])=-w\,.
\end{equation}
Furthermore, we have
\begin{equation}
    \frac{1}{2}\partial_{\rho}\log \det G^{f}[\rho s]=-\Tr (P_{\rho}h)\,.\label{eq:drhologG}
\end{equation}

Now let's study the nonzero modes. Let's assume that the nonzero eigenmodes of $D_{\rho}^{\dagger}D_{\rho}$ are $u_{a}$, i.e. we have
\begin{equation}
    D_{\rho}^{\dagger}D_{\rho}u_{a}=d^2_{a} u_{a}\,.
\end{equation}
Let's normalized these modes under the Gaussian norm Equ.~(\ref{eq:Gaussiannorm})
\begin{equation}
    \mu' \int d\tau dx u_{a}^{*}u_{b}(\tau,x)=\delta_{ab}\,.
\end{equation}
Let's define
\begin{equation}
    v_{a}=\frac{D_{\rho}u_{a}}{d_{a}}\,,\label{eq:v}
\end{equation}
for which we have
\begin{equation}
    D_{\rho}^{\dagger}v_{a}=d_a u_{a}\,,\quad\mu'\int d\tau dxv_{a}^{*}v_{b}=\delta_{ab}
\end{equation}
Thus, for the nonzero mode part of $\Psi_{f}$, we can expand
\begin{equation}
    \Psi_{f,\text{nonzero}}(\tau,x)=\sum_{a}b_{f,a}u_{a}(\tau,x)\,,
\end{equation}
and for $\Psi_{f}^{\dagger}(\tau,x)$ there is no zero modes (as $w<0$) so we can expand it as
\begin{equation}
    \Psi_{f}^{\dagger}(\tau,x)=\sum_{a}\bar{b}_{f,a}v^{*}_{a}(\tau,x)\,,
\end{equation}
where $b_{a}$ and $\bar{b}_{a}$ are both dimensionless Grassmann numbers. As an implication, $\det'D_{\rho}$ is of the form
\begin{equation}
    \det\nolimits' D_{\rho}=\prod_{a}\int d\bar{b}_{a}db_{a}e^{-\frac{d_{a}}{\mu'}\bar{b}_{a}b_{a}}=\prod_{a}\frac{d_{a}}{\mu'}\,,\label{eq:detinb}
\end{equation}
where we used
\begin{equation}
    \int d\tau dx v^{*}_{b}D_{\rho}u_{a}=\int d\tau dx d_{a}v_{b}^{*}v_{a}=\frac{d_{a}}{\mu'}\delta_{ab}\,.
\end{equation}
We should note that the result Equ.~(\ref{eq:detinb}) in fact doesn't have a definite sign. This is because in the definition of $v_{a}$ in Equ.~(\ref{eq:v}), we can equally use $-d_{a}$ in the denominator. Therefore, we had better consider $|\det' D_{\rho}|$.

Now let's compute $|\det'D_{\rho}|$. We have
\begin{equation}
    \partial_{\rho}\log |\det\nolimits'D_{\rho}|=\text{Re}\Tr D_{\rho}^{-1}\partial_{\rho} D_{\rho}\,,
\end{equation}
where $D_{\rho}^{-1}$ is only defined in the space with the zero modes of $D_{\rho}$ projected out. From the definition Equ.~(\ref{eq:Drho}), we have
\begin{equation}
    \partial_{\rho}D_{\rho}=[D_{\rho},s]\,.
\end{equation}
Thus, using the heat kernel regularization we have
\begin{equation}
\begin{split}
    \partial_{\rho}\log |\det\nolimits'D_{\rho}|&=\text{Re}\Tr D_{\rho}^{-1}[D_{\rho},s]=\lim_{\epsilon\rightarrow0}\text{Re}\Tr\Big[s\Big(e^{-\epsilon D_{\rho}^{\dagger}D_{\rho}}-e^{-\epsilon D_{\rho}D_{\rho}^{\dagger}}\Big)\Big]-\text{Re}\Tr P_{\rho}s\,,\\&=\lim_{\epsilon\rightarrow0}\Tr\Big[h\Big(e^{-\epsilon D_{\rho}^{\dagger}D_{\rho}}-e^{-\epsilon D_{\rho}D_{\rho}^{\dagger}}\Big)\Big]-\Tr P_{\rho}h\,.\label{eq:drhologD}
    \end{split}
\end{equation}
We have
\begin{equation}
\begin{split}
D_{\rho}D_{\rho}^{\dagger}&=-\Big[\partial_{x}-i\frac{2\pi w\tau}{\beta}\delta(x)+i\rho(\partial_xl+\partial_\tau h)\Big]^2-\Big[\partial_{\tau}+i\rho(\partial_{\tau}l-\partial_{x}h)\Big]^2-\frac{2\pi w}{\beta}\delta(x)+\rho\partial^{i}\partial_{i}h\,,\\
    D_{\rho}^{\dagger}D_{\rho}&=-\Big[\partial_{x}-i\frac{2\pi w\tau}{\beta}\delta(x)+i\rho(\partial_xl+\partial_\tau h)\Big]^2-\Big[\partial_{\tau}+i\rho(\partial_{\tau}l-\partial_{x}h)\Big]^2+\frac{2\pi w}{\beta}\delta(x)-\rho\partial^{i}\partial_{i}h\,,
    \end{split}
\end{equation}
which implies that the heat kernel obeys
\begin{equation}
    \lim_{\epsilon\rightarrow0}\Big(e^{-\epsilon D_{\rho}^{\dagger}D_{\rho}}-e^{-\epsilon D_{\rho}D_{\rho}^{\dagger}}\Big)(\tau,x;\tau,x)=-\frac{w}{\beta}\delta(x)+\frac{\rho\partial^{i}\partial_{i}h(\tau,x)}{2\pi}\,.\label{eq:heatkernel}
\end{equation}

Combining Equ.~(\ref{eq:drhologG}), Equ.~(\ref{eq:drhologD}) and Equ.~(\ref{eq:heatkernel}) we have
\begin{equation}
    \partial_{\rho}\log|\det\nolimits'D_{\rho}|=\int d\tau dxh(\tau,x)\Big(-\frac{w}{\beta}\delta(x)+\frac{\rho\partial^{i}\partial_{i}h(\tau,x)}{2\pi}\Big)+\frac{1}{2}\partial_{\rho}\log\det G^{f}[\rho s]\,.
\end{equation}
We can integrate $\rho$ from $0$ to $1$ to get
\begin{equation}
    \frac{|\det'D|\sqrt{\det G^{f}[0]}}{|\det' D_{w}|\sqrt{\det G^{f}[s]}}=e^{-\frac{w}{\beta}\int d\tau h(\tau,0)+\frac{1}{4\pi}\int d\tau dx h\partial^{i}\partial_{i}h}\,,
\end{equation}
which implies that
\begin{equation}
    \frac{|\det'D|}{|\det D_{0}|\sqrt{\det G^{f}[s]}}=\frac{|\det'D_{w}|}{|\det D_{0}|\sqrt{\det G^{f}[0]}}e^{-\frac{w}{\beta}\int d\tau h(\tau,0)+\frac{1}{4\pi}\int d\tau dx h\partial^{i}\partial_{i}h}\,.
\end{equation}
Now we need $\det G^{f}[0]$ and $\frac{|\det'D_{w}|}{|\det D_{0}|}$. They are computed in the Appendix. B of \cite{Geng:2026xob}. Here we just cite the result\footnote{In fact, in this paper our $\det G^{f}[0]$ is $(\mu\mu')^{-w}$ times that in \cite{Geng:2026xob} as from Equ.~(\ref{eq:Grr'}) our $G^{f}_{r,r'}[0]$ is $\mu\mu'$ times that in \cite{Geng:2026xob}. Furthermore, our $\frac{|\det'D_{w}|}{|\det D_{0}|}$ is $\mu'^{-w}$ of that in \cite{Geng:2026xob}.}
\begin{equation}
    \frac{|\det'D_{w}|}{|\det D_{0}|\sqrt{\det G^{f}[0]}}=(\mu\beta)^{\frac{w}{2}}\,.
\end{equation}

In summary, we have
\begin{equation}
    \frac{\det'D}{\det D_{0}}=e^{i\varphi_{w}}(\mu\beta)^{\frac{w}{2}}\sqrt{\det G^{f}[s]}e^{-\frac{ew}{2\beta}\int d\tau \sigma(\tau,0)-\frac{e^2}{16\pi}\int d\tau dx \partial^{i}\sigma\partial_{i}\sigma}\,,\label{eq:resultderivation2}
\end{equation}
where $e^{i\varphi_{w}}$ is an undetermined phase factor that is related to the ambiguity in the sign of $d_{a}$ in Equ.~(\ref{eq:v}) and we used Equ.~(\ref{eq:sDD}).

\section{The Gaussian Path Integral in the $e\rightarrow0$ Limit}\label{sec:derivation3}
In this section, we explain the computation of the two path integrals in the numerator and denominator of Equ.~(\ref{eq:Catheta}). We will set up and simplify the calculation and at the end work out the finally result in the $e\rightarrow0$ limit. The calculations will be extended to the finite $e$ case will be explained in Appendix.~\ref{sec:derivation4}.

Let's split the relevant fields as follows
\begin{equation}
    \begin{split}
\delta a_{r}(\tau,r)&=\bar{a}_{r}(r)+\delta a_{r}^{\perp}(\tau,r)\,,\quad\bar{a}_{r}(r)=\int_{0}^{\beta}\frac{d\tau}{\beta} \delta a_{r}(\tau,r)\,,\\\delta\theta(\tau,r)&=\bar{\theta}(r)+\delta\theta^{\perp}(\tau,r)\,,\quad\bar{\theta}(r)=\int_{0}^{\beta}\frac{d\tau}{\beta} \delta \theta(\tau,r)\,,\\\lambda(\tau,r)&=\bar{\lambda}(r)+\lambda^{\perp}(\tau,r)\,,\quad\bar{\lambda}(r)=\int_{0}^{\beta}\frac{d\tau}{\beta} \lambda(\tau,r)\,,\label{eq:decomp}
    \end{split}
\end{equation}
where the $\perp$-fields all have a zero time average. From Equ.~(\ref{eq:introducelambdasigma}), we have
\begin{equation}
    \bar{a}_{r}(r)=\partial_{r}\bar{\lambda}(r),\label{eq:baralambda}
\end{equation}
for which we used the fact that $\sigma(\tau,r)$ is periodic under $\tau\rightarrow\tau+\beta$. Since $\lambda(x)$ is a odd function, we have $\bar{\lambda}(0)=0$\,, which using Equ.~(\ref{eq:baralambda}) implies
\begin{equation}
    \bar{\lambda}(P_{L})=\int_{0}^{\infty}dr \bar{a}_{r}(r)\,.
\end{equation}
The second line of Equ.~(\ref{eq:Catheta}) can be computed in the following four steps:

\begin{itemize}
    \item \textbf{Step one}: The integrations of $\bar{a}_{r}$ and $\bar{\theta}$.
    
    Beside $\bar{\lambda}(P_{L})$ in $\lambda(P_{L})$, $\bar{a}_{r}$ and $\bar{\theta}$ only appear in $S_{\text{eff}}^{(2)}$ as
    \begin{equation}
        S_{r,0}[\bar{a}_{r},\bar{\theta}]=4\pi\beta\int_{0}^{\infty}drg^{2}(r)\bigg(\bar{a}_{r}+\frac{\partial_{r}\bar{\theta}}{e}\bigg)^2\,.
    \end{equation}
    Thus, we have the contribution to the second line of Equ.~(\ref{eq:Catheta}) from the $\bar{a}_r$ and $\bar{\theta}$ sector as
    \begin{equation}
        I=\frac{\int D\bar{a}_rD\bar{\theta}e^{-S_{r,0}[\bar{a}_r,\bar{\theta}]-\frac{ieQ}{2}\int_0^{\infty}dr\bar{a}_r}}{\int D\bar{a}_rD\bar{\theta}e^{-S_{r,0}[\bar{a}_r,\bar{\theta}]}}\,.
    \end{equation}
The integrals can be computed by changing to variables from $(\bar{a}_r,\bar{\theta})$ to $(u,\bar{\theta})=(\bar{a}_r+\frac{\partial_r \bar{\theta}}{e},\bar{\theta})$, for which the Jacobian is one. Hence, we have
\begin{equation}
\begin{split}
    I&=\frac{\int Du D\bar{\theta}e^{-4\pi\beta\int_0^\infty drg^2(r)u(r)^2-\frac{ieQ}{2}\int_0^{\infty}dru(r)+i\frac{Q}{2}(\bar{\theta}(\infty)-\bar{\theta}(0))}}{\int Du D\bar{\theta}e^{-4\pi\beta\int_0^\infty drg^2(r)u(r)^2}}\,,\\&=\frac{\int Du e^{-4\pi\beta\int_0^\infty drg^2(r)u(r)^2-\frac{ieQ}{2}\int_0^{\infty}dru(r)}\int D\bar{\theta}e^{i\frac{Q}{2}(\bar{\theta}(\infty)-\bar{\theta}(0))}}{\int Du e^{-4\pi\beta\int_0^\infty drg^2(r)u(r)^2}\int D\bar{\theta}}\,,\\&=e^{-\frac{e^2Q^2}{64\pi\beta}\int_{0}^{\infty}\frac{dr}{g^2(r)}}\frac{\int D\bar{\theta}e^{i\frac{Q}{2}(\bar{\theta}(\infty)-\bar{\theta}(0))}}{\int D\bar{\theta}}\,,\label{eq:integral}
    \end{split}
\end{equation}
where the Gaussian integral over $u(r)$ is localized to
\begin{equation}
    u_{\text{cl}}(r)=-\frac{iQe}{16\pi \beta g^{2}(r)}\,.\label{eq:Gaussiansaddle1}
\end{equation}

Using the fact that $g(r)=\frac{m_{W}r}{\sinh m_{W}r}$, we have 
\begin{equation}
    \int_{0}^{\infty}\frac{dr}{g^{2}(r)}=\lim_{L\rightarrow\infty}\frac{e^{2m_{W}L}}{8m_{W}^{3}L^2}\rightarrow\infty\,.
\end{equation}
Therefore, as a result $e^{-\frac{e^2Q^2}{64\pi\beta}\int_{0}^{\infty}\frac{dr}{g^2(r)}}=\delta_{Q,0}$ which implies that
\begin{equation}
    I=\delta_{Q,0}\,,
\end{equation}
because the $\bar{\theta}$ integrals cancel in the numerator and denominator. This result means that the electric charge must be conserved.
    \item \textbf{Step Two}: Simplifying the remaining integrals with $Q=0$.
With the above result from Step One, we have the second line of Equ.~(\ref{eq:Catheta}) simplified as follows
\begin{equation}
    \begin{split}
        &\frac{\int\frac{D\delta a_{\mu}D\delta\theta}{\text{Vol}(U(1))}e^{-S_{\text{eff}}^{(2)}}e^{\frac{iQ}{2}\delta\theta(\tau_{*},r_{m})} e^{\frac{e}{\beta}\int d\tau\sigma(\tau,0)-\frac{e}{2}(\sigma(P_1)+\sigma(P_2))-\frac{ieQ}{2}\lambda(P_{L})+\frac{ie}{2}\sum_{i=1}^{2}\epsilon_{i}\int_{P_{L}}^{\tau_i,|x_i|} *d\sigma}}{\int \frac{D\delta a_{\mu}D\delta\theta}{\text{Vol}(U(1))} e^{-S^{(2)}_{\text{eff}}}}\,,\\&=\frac{\int\frac{D\delta a_{r}^{\perp}D\delta\theta^{\perp}D\delta a_{\tau}}{\text{Vol}(U(1))}e^{-S_{\text{eff}}^{(2)}[\delta a_{r}^{\perp},\delta a_{\tau},\delta\theta^{\perp}]} e^{\frac{e}{\beta}\int d\tau\sigma(\tau,0)-\frac{e}{2}(\sigma(P_1)+\sigma(P_2))+\frac{ie}{2}\sum_{i=1}^{2}\epsilon_{i}\int_{P_{L}}^{\tau_i,|x_i|} *d\sigma}}{\int \frac{D\delta a_{r}^{\perp}D\delta\theta^{\perp}D\delta a_{\tau}}{\text{Vol}(U(1))} e^{-S^{(2)}_{\text{eff}}[\delta a_{r}^{\perp},\delta a_{\tau},\delta\theta^{\perp}]}}\,.\label{eq:target2}
    \end{split}
\end{equation}
We have the effective action
\begin{equation}
\begin{split}
    S^{(2)}_{\text{eff}}[\delta a_{r}^{\perp},\delta a_{\tau},\delta\theta^{\perp}]&=\int d\tau dr\Big[2\pi r^2(\partial_{\tau}\delta a_{r}^{\perp}-\partial_{r}\delta a_{\tau})^2+\frac{4\pi g^2(r)}{e^2}(\partial_{i}\delta\theta^{\perp}+e\delta a_{i}^{(\perp)})^2\Big]\\&+\frac{e^2}{4\pi}\int d\tau dr (\partial_i\sigma)^2\,,
    \end{split}
\end{equation}
where we denoted $\delta a_{i}^{(\perp)}=(\delta a_{\tau},\delta a_{r})$. For convenience, let's define 
\begin{equation}
    b^{\perp}(\tau,r)=\delta\theta^{\perp}(\tau,r)-\delta\theta^{\perp}(\tau,r_{m})+e\lambda^{\perp}(\tau,r)\,,
\end{equation}
which obeys\footnote{Remember that $r_{m}\rightarrow0$, $\lambda(\tau,x)$ is odd so $\lambda(\tau,0)=0$ and the definitions in Equ.~(\ref{eq:decomp}).}
\begin{equation}
    b^{\perp}(\tau,0)=0\,,\quad \int_{0}^{\beta} d\tau b^{\perp}(\tau,r)=0\,.
\end{equation}
Therefore, using Equ.~(\ref{eq:introducelambdasigma}), we have
\begin{equation}
\begin{split}
    &S[\sigma,b^{\perp}]\equiv S^{(2)}_{\text{eff}}[\delta a_{r}^{\perp},\delta a_{\tau},\delta\theta^{\perp}]\\&=\int d\tau dr\Big[2\pi r^2(\partial^2\sigma)^2+\frac{4\pi g^2(r)}{e^2}\Big((\partial_{\tau}b^{\perp}-e\partial_{r}\sigma)^2+(\partial_{r}b^{\perp}+e\partial_{\tau}\sigma)^2\Big)+ \frac{e^2}{4\pi}(\partial_i\sigma)^2\Big]\,.\label{eq:Sefffinal}
    \end{split}
\end{equation}
Now we can change the integration variable from $(\delta a_r^{\perp},\delta\theta^{\perp},\delta a_{\tau}^{\perp})$ to $(b^{\perp},\lambda^{\perp},\sigma)$. The Jacobian is a pure differential operator and the Jacobian in the numerator of Equ.~(\ref{eq:target2}) will be canceled from that in the denominator. Furthermore, with Equ.~(\ref{eq:Sefffinal}), it is easy to see that the integrands in Equ.~(\ref{eq:target2}) are independent of $\lambda^{\perp}(\tau,r)$. Therefore, the integral $\int D\lambda^{\perp}$ cancels $\text{Vol}(U(1))$.\footnote{More precisely, it should be $\int \frac{D\lambda^{\perp}D\bar{\theta}}{\text{Vol}(U(1))}=1$. Remember that we conclude Step One as $\frac{\int D\bar{\theta}}{\int D\bar{\theta}}=1$ and in fact we can restore it here.} As a result, now Equ.~(\ref{eq:target2}), i.e. the second line of Equ.~(\ref{eq:Catheta}), becomes
\begin{equation}
    \frac{\int D\sigma Db^{\perp}e^{-S[\sigma,b^{\perp}]}e^{\frac{e}{\beta}\int d\tau\sigma(\tau,0)-\frac{e}{2}(\sigma(P_1)+\sigma(P_2))+\frac{ie}{2}\sum_{i=1}^{2}\epsilon_{i}\int_{P_{L}}^{\tau_i,|x_i|} *d\sigma}}{\int D\sigma Db^{\perp}e^{-S[\sigma,b^{\perp}]}}\equiv \frac{\int D\sigma Db^{\perp}e^{-S[\sigma,b^{\perp}]}e^{\int d\tau dr J\sigma}}{\int D\sigma Db^{\perp}e^{-S[\sigma,b^{\perp}]}}\,,\label{eq:target3}
\end{equation}
where for convenience we introduced the source function $J(\tau,r)$ to represent various $\sigma$ insertions.

    \item\textbf{Step Three}: The integration of $b^{\perp}$.
    
We can proceed with the calculations by computing Equ.~(\ref{eq:target3}). We will first do the $b^{\perp}$ integral in this step, and then the $\sigma$ integral in the next step. The $b^\perp$ integrals are the same for the numerator and denominator, so we just have to compute it once. For convenience, let's define the differential operator
\begin{equation}
    T_{\perp}=-\partial_{\tau}g^2(r)\partial_{\tau}-\partial_{r}g^2(r)\partial_{r}\,,
\end{equation}
where $\perp$ denotes the fact that this differential operator acts on the space of functions $b^{\perp}(\tau,r)$, i.e. periodic in $\tau\rightarrow\tau+\beta$ with no $\tau$-independent modes. The $b^{\perp}$ integral is Gaussian and it localizes to
\begin{equation}
    b^{\perp}_{\text{cl}}(\tau,r)=2e T^{-1}_{\perp}(gg'\partial_{\tau}\sigma)(\tau,r)\,,\label{eq:Gaussiansaddle2}
\end{equation}
and it gives the final effective action for $\sigma$ as
\begin{equation}
    \begin{split}
        S_{\text{eff}}[\sigma]=&\int d\tau dr\Big[2\pi r^2(\partial^2\sigma)^2+ \frac{e^2}{4\pi}(\partial_i\sigma)^2\\&+4\pi g^2(r)(\partial_{i}\sigma)^2-16\pi g(r)g'(r)\partial_{\tau}\sigma (\tau,r)T_{\perp}^{-1}(gg'\partial_{\tau}\sigma)(\tau,r)\Big]\,.\label{eq:Seffsigma}
    \end{split}
\end{equation}
Hence, Equ.~(\ref{eq:target3}) becomes
\begin{equation}
    \frac{\int D\sigma e^{-S_{\text{eff}}[\sigma]}e^{\int d\tau dr J\sigma}}{\int D\sigma e^{-S_{\text{eff}}[\sigma]}}\,,\label{eq:target4}
\end{equation}
where the last term is a non-local piece. 

\item \textbf{Step Four}: The integration of $\sigma$.

Now we are in the last step of the computation of the second line of Equ.~(\ref{eq:Catheta}). We will perform the $\sigma$ integral in Equ.~(\ref{eq:target4}). This integral is Gaussian, so its result must be of the following form
\begin{equation}
     \frac{\int D\sigma e^{-S_{\text{eff}}[\sigma]}e^{\int d\tau dr J\sigma}}{\int D\sigma e^{-S_{\text{eff}}[\sigma]}}=e^{\frac{1}{2}\int d\tau dxd\tau' dx' J(\tau,x)G_{\sigma}(\tau,x; \tau',x')J(\tau',x')}\,.\label{eq:sigma}
\end{equation}
Thus, our goal is to determine the kernel $G_{\sigma}$. This kernel can be obtained by analyzing the variation of the effective action $S_{\text{eff}}[\sigma]$. From Equ.~(\ref{eq:Sefffinal}), we have
\begin{equation}
    \begin{split}
        \delta S_{\text{eff}}[\sigma]=\int d\tau dx (\mathcal{K}\sigma)\delta\sigma+4\pi\int d\tau\Bigg[r^2 (\partial^2\sigma)\partial_{r}\delta\sigma-\bigg(\partial_{r}(r^2\partial^2\sigma)-(2g^2+\frac{e^2}{8\pi^2})\partial_{r}\sigma\bigg)\delta\sigma\Bigg]\Bigg\vert_{0}^{\infty}\,,\label{eq:deltaS}
    \end{split}
\end{equation}
where we defined
\begin{equation}
    (\mathcal{K}\sigma)=4\pi \partial^2\big(r^2\partial^2\sigma\big)-\frac{e^2}{2\pi}\partial^2\sigma-8\pi\partial_{i}(g^2\partial^i\sigma)+32\pi gg'\partial_{\tau}\Big(T_{\perp}^{-1}\big(gg'\partial_{\tau}\sigma\big)\Big)\,.\label{eq:Ksigma}
\end{equation}
In our cases, there is no source localized at $r=0$ for $J(\tau,x)$, i.e. no fermion insertion at $r=0$, thus from Equ.~(\ref{eq:deltaS}) we have the boundary condition at $r=0$ for regular configurations of $\sigma(\tau,r)$ 
\begin{equation}
    \partial_{r}\sigma(\tau,0)=0\,.\label{eq:Nbc}
\end{equation}
That is $\sigma(\tau,r)$ obeys the Neumann boundary condition at $r=0$. This boundary condition was proposed in \cite{Csaki:2024ajo} by a different consideration. To proceed, we split $\sigma(\tau,r)$ in the same manner as Equ.~(\ref{eq:decomp})
\begin{equation}
    \sigma(\tau,r)=\bar{\sigma}(r)+\sigma^{\perp}(\tau,r)\,,\quad \bar{\sigma}=\int_{0}^{\beta}\frac{d\tau}{\beta}\sigma(\tau,r)\,.
\end{equation}
Under this decomposition, Equ.~(\ref{eq:Ksigma}) becomes
\begin{equation}
\begin{split}
    (\mathcal{K}\sigma)=&4\pi \partial^2\big(r^2\partial^2\sigma^{\perp}\big)-\frac{e^2}{2\pi}\partial^2\sigma^{\perp}+8\pi T_{\perp}\sigma^{\perp}+32\pi gg'\partial_{\tau}\Big(T_{\perp}^{-1}\big(gg'\partial_{\tau}\sigma^{\perp}\big)\Big)\\&+4\pi \partial_{r}^2(r^2\partial^2_r \bar{\sigma}(r))-\frac{e^2}{2\pi}\bar{\sigma}''(r)-8\pi\partial_r(g^2\bar{\sigma}'(r))\,.\label{eq:Ksigmatot}
    \end{split}
\end{equation}
Let's define a differential operator $A$ as
\begin{equation}
    A=-\partial_{i}\frac{1}{g^2}\partial^{i}\,,
\end{equation}
from which we have
\begin{equation}
    T_{\perp}+4gg'\partial_{\tau}T^{-1}_{\perp}gg'\partial_{\tau}=\partial^2A^{-1}_{\perp}\partial^2\,.
\end{equation}
As a result, we have
\begin{equation}
    \begin{split}
        (\mathcal{K}_{\perp}\sigma^{\perp})=&4\pi \partial^2\big(r^2\partial^2\sigma^{\perp}\big)-\frac{e^2}{2\pi}\partial^2\sigma^{\perp}+8\pi T_{\perp}\sigma^{\perp}+32\pi gg'\partial_{\tau}\Big(T_{\perp}^{-1}\big(gg'\partial_{\tau}\sigma^{\perp}\big)\Big)\,,\\=&4\pi\partial^2(r^2+2A_{\perp}^{-1})\big(\partial^2-\frac{e^2}{8\pi^2}(r^2+2A_{\perp}^{-1})^{-1}\big)\sigma\,,
    \end{split}
\end{equation}
which together with Equ.~(\ref{eq:Nbc}) implies
\begin{equation}
    \begin{split}
G_{\sigma}^{\perp}&=\mathcal{K_{\perp}}^{-1}=\frac{1}{4\pi}\partial^{-2}\big((r^2+2A_{\perp}^{-1})-\frac{e^2}{8\pi^2}\partial^{-2}\big)^{-1}\partial^{-2}\big\vert_{N}\,,
\label{eq:Gsigmaperp}
    \end{split}
\end{equation}
where we use the subindex $N$ to denote the Neumann boundary condition at $r=0$. Now we want to take the weak-coupling limit $e^2\rightarrow0$ and the low energy limit that $m_{W}\rightarrow\infty$ by first keeping $I=\frac{4\pi}{e^2 m_{W}}$ fixed.\footnote{The $I$ here should not be confused with Equ.~(\ref{eq:integral}).} This enables us to match everything to the rotor model calculation in \cite{Geng:2026xob}. From Equ.~(\ref{eq:Gsigmaperp}), we have the equation
\begin{equation}
    \Big((r^2+2A_{\perp}^{-1})\partial^2-\frac{e^2}{8\pi^2}\Big)G_{\sigma}^{\perp}=\frac{1}{4\pi}\partial^{-2}\,.\label{eq:equG}
\end{equation}
This equation can be made a slightly more local equation for $G_{\sigma}^{\perp}$ if one applies $A_{\perp}$ both sides
\begin{equation}
    A_{\perp}\Big[(r^2\partial^2-\frac{e^2}{8\pi^2})G_{\sigma}^{\perp}-\frac{1}{4\pi}\partial^{-2}\Big]+2\partial^2 G_{\sigma}^{\perp}=0\,.\label{eq:target5}
\end{equation}
Let's first simplify this equation with the above weak-coupling and low energy limits carefully taken. For this purpose, we will study the near core behavior of the function $G_{\sigma}$. This is because outside the core $A_{\perp}$ is exponentially large\footnote{This is because $\frac{1}{g(r)}=\frac{\sinh m_{W}r}{m_{W}r}$.} so Equ.~(\ref{eq:target5}) can be approximated as
\begin{equation}
    r^2\partial^2 G_{\sigma}^{\perp}=\frac{e^2}{8\pi^2}G_{\sigma}^{\perp}+\frac{1}{4\pi}\partial^{-2}\bigg\vert_{N,\perp}\,,\label{eq:target6}
\end{equation}
and the near core behavior supplies a boundary condition for Equ.~(\ref{eq:target6}) which in fact could also further simplify Equ.~(\ref{eq:target6}). For convenience, let's denote $D_{N}^{\perp}(\tau-\tau',r,r')=\partial^{-2}(\tau,r;\tau',r')\big\vert_{N,\perp}$ and $z=m_{W}r$. We are free to set $\tau'=0$ hereafter and restore it at the end. The near core expansion for $r$ can be organized either as an expansion in powers of $r$ or an expansion in powers of $\frac{1}{m_{W}}$. For convenience, we will do the $\frac{1}{m_{W}}$ expansion with $z=m_{W}r$ first fixed.\footnote{The near-core region is reflected by the fact that $\frac{\sinh z}{z}$ is $\mathcal{O}(1)$.} This is because this expansion can be extrapolated to the outside-core regime with $z\gg1$ while $m_{W}$ is large. We can expand $G_{\sigma}$ as
\begin{equation}
    G_{\sigma}^{\perp}(\tau,\frac{z}{m_W},r')=G_{\sigma}(\tau,0,r')+\frac{c(\tau,r')}{m_{W}}F(z)+\mathcal{O}(\frac{1}{m_{W}^{2}})\,.\label{eq:Gexpansion}
\end{equation}
We will try to determine $c(\tau,r')$, we have $F(0)=0$ and the Neumann boundary condition implies $F'(0)=0$.The differential operator $A_{\perp}$ and $r^2\partial^2$ can be written as
\begin{equation}
    A_{\perp}=-m_{W}^2\partial_{z}\bigg(\frac{\sinh z}{z}\bigg)^2\partial_{z}-\bigg(\frac{\sinh z}{z}\bigg)^2\partial_{\tau}^2\,,\quad r^2\partial^2= z^2\partial_{z}^2+\frac{z^2}{m_{W}^2}\partial_{\tau}^2\,.
\end{equation}
Therefore, from Equ.~(\ref{eq:target5}), to leading order in $m_{W}$ we have
\begin{equation}
    -\partial_{z}\Big[\bigg(\frac{\sinh z}{z}\bigg)^2\partial_{z}(z^2 F''(z))\Big]+2F''(z)=0\,,
\end{equation}
which, together with $F(0)=0$ and $F'(0)=0$, implies
\begin{equation}
    F(z)=\log\frac{\sinh z}{z}\,.
\end{equation}
Therefore, to leading order in $\frac{1}{m_{W}}$ we have
\begin{equation}
    \partial^2 G_{\sigma}^{\perp}(\tau,\frac{z}{m_{W}},r')=m_{W}c(\tau,r') F''(z)\,,
\end{equation}
and\footnote{Here we used the following equation
\begin{equation}
    -\partial_{z}\Big[\bigg(\frac{\sinh z}{z}\bigg)^2\partial_{z}\frac{1}{2}\bigg(\frac{\sinh z}{z}\bigg)^{-2}\Big]=F''(z)\,.
\end{equation}}
\begin{equation}
    A_{\perp}^{-1}\partial^{2}G_{\sigma}^{\perp}=\frac{c(\tau,r')}{2m_{W}}\bigg(\frac{\sinh z}{z}\bigg)^{-2}\,.
\end{equation}

The above two equations imply that to leading order in $\frac{1}{m_{W}}$, we have
\begin{equation}
    (r^2+2A_{\perp}^{-1})\partial^2 G_{\sigma}^{\perp}=\frac{c(\tau,r')}{m_{W}}\,.
\end{equation}
Therefore, from Equ.~(\ref{eq:equG}), we have
\begin{equation}
    c(\tau,r')=\frac{1}{2\pi I}G^{\perp}_{\sigma}(\tau,0,r')+\frac{m_{W}}{4\pi}D^{\perp}_{N}(\tau,0,r')+\mathcal{O}(1)\,.\label{eq:cG}
\end{equation}
Now, we can match the above near-core behaviors to the outside-core regime. Extrapolate the above results to the regime $z\gg1$, we have
\begin{equation}
    \partial_{r}G_\sigma(\tau,r,r')|_{r=0}=c(\tau,r')\big(1-\frac{1}{m_{W}r}+\mathcal{O}(e^{-2m_{W}r})\big)\,,\label{eq:partialrG}
\end{equation}
and using Equ.~(\ref{eq:cG}) we have\footnote{Note that here $r=0$ really means $r=r_{m}$ where $r_m$ is small but $m_{W}r_m\gg1$.}
\begin{equation}
    \big(\partial_{r}-\frac{1}{2\pi I}\big) G^{\perp}_{\sigma}(\tau,0,r')=\frac{m_{W}}{4\pi} D^{\perp}_{N}(\tau,0,r')=\frac{1}{e^2 I} D^{\perp}_{N}(\tau,0,r')\,.
\end{equation}
As a result, outside the core we have
\begin{equation}
\begin{split}
    r^2\partial^2 G_{\sigma}^{\perp}(\tau,r,r')=\frac{e^2}{8\pi^2}G_{\sigma}^{\perp}(\tau,r,r')+\frac{1}{4\pi}D^{\perp}_{N}(\tau,r,r')\,,\\ \big(\partial_{r}-\frac{1}{2\pi I}\big) G^{\perp}_{\sigma}(\tau,r,r')|_{r=0}=\frac{1}{e^2 I} D^{\perp}_{N}(\tau,0,r')\,.\label{eq:PDEGoutside}
    \end{split}
\end{equation}
In fact, the boundary condition implies that in the weak-coupling limit $e\rightarrow0$, we have $G_{\sigma}^{\perp}=\mathcal{O}(e^{-2})$. Thus, to leading order in $e$ and outside the core we have
\begin{equation}
    \partial^2 G_{\sigma}^{\perp}(\tau,r,r')=0\,,\quad \big(\partial_{r}-\frac{1}{2\pi I}\big) G^{\perp}_{\sigma}(\tau,r,r')|_{r=0}=\frac{1}{e^2 I} D^{\perp}_{N}(\tau,0,r')\,.\label{eq:target7}
\end{equation}
It is easy to solve the Equ.~(\ref{eq:target7}) and the boundary condition in momentum space and obtain
\begin{equation}
    G_{\sigma}^{\perp}(\tau,r,r')=\frac{2}{e^2}\sum_{n=1}^{\infty}\frac{e^{-\frac{2\pi n}{\beta}(r+r')}\cos\frac{2\pi n(\tau-\tau')}{\beta}}{n+\frac{4\pi^2 I}{\beta}n^2}\,.\label{eq:Gout}
\end{equation}
This solution accurately captures $G_{\sigma}^{\perp}$ outside the core, which is enough to accurately match our results to \cite{Csaki:2024ajo}. This result implies that
\begin{equation}
    \int d\tau dr d\tau' dr'\frac{1}{2}JG_{\sigma}^{\perp}J(\tau,r; \tau',r')=\sum_{n=1}^{\infty}\frac{e^{-\frac{2\pi n\big(r_1+r_2+i(\epsilon_1\tau_1+\epsilon_2\tau_2)\big)}{\beta}}}{n+\frac{4\pi^2 I}{\beta}n^2}\,.
\end{equation}
However, this is not yet Equ.~(\ref{eq:sigma}) as we still have to deal with the contributions from $\bar{\sigma}(r)$\,. From Equ.~(\ref{eq:Ksigmatot}), it is easy to see that the effective action $S_{\text{eff}}[\sigma]$ depends on $\bar{\sigma}(r)$ only through $\bar{\sigma}'(r)$. Moreover, from Equ.~(\ref{eq:target3}), the integral $\int drd\tau J\sigma$ can be written as a one-dimensional integral
\begin{equation}
    \int J\bar{\sigma}(r)d\tau dr=\frac{e}{2}\int_{0}^{\infty}j_{0}(r)\bar{\sigma}'(r)\,.\label{eq:barsigmasource}
\end{equation}
Hence, the integral $\int D\bar{\sigma}$ can be written as the integral $\int D\bar{\sigma}'$ and the result is of order $\mathcal{O}(e^2)$, which can thus be ignored in the weak-coupling limit $e\rightarrow0$. In summary, in the weak-coupling $e\rightarrow0$ and low energy $m_{W}\rightarrow\infty$ limit with $I=\frac{4\pi}{e^2 m_{W}}$ fixed, we have
\begin{equation}
    \begin{split}
        \frac{\int D\sigma e^{-S_{\text{eff}}[\sigma]}e^{\int d\tau dr J\sigma}}{\int D\sigma e^{-S_{\text{eff}}[\sigma]}}&=e^{\frac{1}{2}\int d\tau dxd\tau' dx' J(\tau,x)G_{\sigma}(\tau,x;\tau',x')J(\tau',x')}\,,\\&=e^{\sum_{n=1}^{\infty}\frac{e^{-\frac{2\pi n\big(r_1+r_2+i(\epsilon_1\tau_1+\epsilon_2\tau_2)\big)}{\beta}}}{n+\frac{4\pi^2 I}{\beta}n^2}}\,.
    \end{split}
\end{equation}
\end{itemize}

Finally, putting everything together, we have the anomalous two-point correlator
\begin{equation}
    \mathcal{C}(X_1,X_2)=\frac{e^{i\varphi_2}}{\beta}\delta_{Q,0}e^{-\frac{\pi\big(r_1+r_2+i(\epsilon_1\tau_1+\epsilon_2\tau_2)\big)}{\beta}-\frac{2\pi^2 I}{\beta}+\sum_{n=1}^{\infty}\frac{e^{-\frac{2\pi n\big(r_1+r_2+i(\epsilon_1\tau_1+\epsilon_2\tau_2)\big)}{\beta}}}{n+\frac{4\pi^2 I}{\beta}n^2}}\,,
\end{equation}
Furthermore, in the weak-coupling limit, the Gaussian integral of $\sigma$ localizes to
\begin{equation}
\begin{split}
    \sigma_{\text{cl}}(\tau,r)=\sigma_{\text{cl}}^{\perp}(\tau,r)=\int d\tau' dr'G_{\sigma}(\tau,r;\tau', r')J(\tau',r')=-\frac{1}{e}\sum_{i=1}^{2}\sum_{n=1}^{\infty}\frac{e^{-\frac{2\pi n\big(r+r_i-i\epsilon_i(\tau-\tau_i)\big)}{\beta}}}{n+\frac{4\pi^2 I}{\beta}n^2}\,.\label{eq:Gaussiansaddle3}
    \end{split}
\end{equation}

\section{The Gaussian Integral for Finite $e$}\label{sec:derivation4}

In this section, let's extend the calculations in Appendix.~\ref{sec:derivation3} to all orders in $e$. We are only interested in the resulting configurations of $a_\mu$ and $\theta$. For this purpose, we need both $\bar{\sigma}_{\text{cl}}(r)$ and the $\sigma_{\text{cl}}^{\perp}(r,\tau)$. 

Let's first work out $\bar{\sigma}_{\text{cl}}(r)$. From the second line of Equ.~(\ref{eq:Ksigmatot}) and Equ.~(\ref{eq:barsigmasource}) we have
\begin{equation}
    \Big[-\partial_rr^2\partial_r+2g^2(r)+\frac{e^2}{8\pi^2}\Big]\bar{\sigma}'_{\text{cl}}(r)=\frac{e}{8\pi\beta}j_{0}(r)\,,\label{eq:ODEbarsigma}
\end{equation}
In our outside-core IR limit, we have $g(r)=0$, which implies
\begin{equation}
    \Big[-\partial_rr^2\partial_r+\frac{e^2}{8\pi^2}\Big]\bar{\sigma}'_{\text{cl}}(r)=\frac{e}{8\pi\beta}j_{0}(r)\,.\label{eq:ODEbarsigma1}
\end{equation}
This is a one-dimensional Green's function problem. The homogeneous equation of Equ.~(\ref{eq:ODEbarsigma1}) has two solutions $r^{\nu}$ and $r^{-\nu-1}$ with $\nu(\nu+1)=\frac{e^2}{8\pi^2}$. Their weighted Wronskian is
\begin{equation}
    r^2\Big(r^{\nu}\partial_{r}r^{-\nu-1}-r^{-\nu-1}\partial_r r^{\nu}\Big)=-(2\nu+1)\,.
\end{equation}
As a result, we have the normalizable solution of Equ.~(\ref{eq:ODEbarsigma1})
\begin{equation}
    \bar{\sigma}'_{\text{cl}}(r)=\frac{e}{8\pi\beta}\frac{1}{2\nu+1}\Big(\int_{0}^{r}r^{-\nu-1}s^{\nu}j_{0}(s)ds+\int_{r}^{\infty}r^{\nu}s^{-\nu-1}j_{0}(s)ds\Big)\,.
\end{equation}
This implies that
\begin{equation}
    \bar{\sigma}_{\text{cl}}(r)=\frac{e}{8\pi\beta}\frac{1}{2\nu+1}\int_{0}^{r}dt\Big(\int_{0}^{t}t^{-\nu-1}s^{\nu}j_{0}(s)ds+\int_{t}^{\infty}t^{\nu}s^{-\nu-1}j_{0}(s)ds\Big)\,.
\end{equation}
Therefore, we have
\begin{equation}
    \bar{\sigma}_{\text{cl}}(r)=-\frac{\pi}{e\beta}\sum_{i=1}^{2}\min(r,r_i)\Big[1-\frac{1}{2\nu+1}\bigg(\frac{\min(r,r_i)}{\max(r,r_i)}\bigg)^{\nu}\Big]\,.\label{eq:barsigmacl}
\end{equation}

Now let's try to work out $\sigma_{\text{cl}}^{\perp}$ to all orders in $e$. We will first work out $G_{\sigma}^{\perp}$ and then determine $\sigma_{\text{cl}}^{\perp}$ from it. Thus, we start by studying Equ.~(\ref{eq:PDEGoutside}) to all orders in $e$. Let's define
\begin{equation}
    \mathcal{P}(\tau,r,r')\equiv D_{N}^{\perp}(\tau,r,r')+\frac{e^2}{2\pi}G_{\sigma}^{\perp}(\tau,r,r')\,.
\end{equation}
Thus, Equ.~(\ref{eq:PDEGoutside}) becomes
\begin{equation}
    \partial^2 G_{\sigma}^{\perp}=\frac{\mathcal{P}}{4\pi r^2}\,,
\end{equation}
which implies
\begin{equation}
    (\partial^2-\frac{e^2}{8\pi^2 r^2})\mathcal{P}(\tau,r,r')=\delta(\tau)\delta(r-r')\,.
\end{equation}
Furthermore, the boundary condition becomes
\begin{equation}
    (\partial_{r}-\frac{1}{2\pi I})\mathcal{P}(\tau,r,r')\big\vert_{r=0}=0\,,
\end{equation}
which can be further simplified in our limit $\frac{r+r_{i}}{I},\frac{\tau-\tau_{i}}{I},\frac{r}{I}\gg1$ as
\begin{equation}
    \mathcal{P}(\tau,r,r')\big\vert_{r=0}=0\,,
\end{equation}
In summary, we have
\begin{equation}
    (\partial^2-\frac{e^2}{8\pi^2 r^2})\mathcal{P}(\tau,r,r')=\delta(\tau)\delta(r-r')\,,\quad\mathcal{P}(\tau,r,r')\big\vert_{r=0}=0\,,
\end{equation}
and 
\begin{equation}
    G_{\sigma}^{\perp}=\frac{2\pi}{e^2}(\mathcal{P}-D_{N}^{\perp})\,,
\end{equation}
which is the same system of equations as in Section 3.3.1 of \cite{Csaki:2024ajo}. The solution is
\begin{equation}
    G_{\sigma}^{\perp}(\tau,r;\tau',r')=-\frac{1}{e^2}Q_{\nu}\Big(\frac{(\tau-\tau')^2+r^2+r'^2}{2rr'}\Big)-\frac{1}{2e^2}\log\Big((\tau-\tau')^2+(r-r')^2\Big)\Big((\tau-\tau')^2+(r+r')^2\Big)\,,
\end{equation}
where again $\nu(\nu+1)=\frac{e^2}{8\pi^2}$ and $Q_{\nu}$ is the Legendre function of the second kind. With $G_{\sigma,\text{out}}^{\perp}$ obtained, we can compute $\sigma_{\text{cl}}^{\perp}$ from Equ.~(\ref{eq:Gaussiansaddle3}) as
\begin{equation}
    \begin{split}
\sigma^{\perp}_{\text{cl}}(\tau,r)=&\frac{1}{e}\sum_{i=1}^{2}\log(r+r_i-i\epsilon_i (\tau-\tau_{i}))+\frac{1}{2e}\sum_{i=1}^2 (Q_{\nu}-Q_0)(\frac{(\tau-\tau_i)^2+r^2+r_i^2}{2r_i r})\\&-\frac{i}{2e}\sum_{i=1}^{2}\epsilon_{i}(\tau-\tau_{i})\int_{r_i}^{\infty}\frac{ds}{rs}(Q'_{\nu}-Q'_0)(\frac{(\tau-\tau_i)^2+r^2+s^2}{2s r})\,.\label{eq:sigmaperpcl}
    \end{split}
\end{equation}
where we used the following shorthand notations
\begin{equation}
t_i\equiv\tau-\tau_i\,,\quad
z_i(u,s)\equiv\frac{t_i^2+u^2+s^2}{2us},\quad
H(z)\equiv Q_\nu(z)-Q_0(z),\quad
\nu\equiv\frac{\sqrt{1+e^2/(2\pi^2)}-1}{2}.
\end{equation}

\bibliographystyle{JHEP}

\bibliography{main}

@article{tHooft:1974kcl,
    author = "'t Hooft, Gerard",
    editor = "Taylor, J. C.",
    title = "{Magnetic Monopoles in Unified Gauge Theories}",
    reportNumber = "CERN-TH-1876",
    doi = "10.1016/0550-3213(74)90486-6",
    journal = "Nucl. Phys. B",
    volume = "79",
    pages = "276--284",
    year = "1974"
}

@article{Polyakov:1974ek,
    author = "Polyakov, Alexander M.",
    editor = "Taylor, J. C.",
    title = "{Particle Spectrum in Quantum Field Theory}",
    reportNumber = "PRINT-74-1566 (LANDAU-INST)",
    journal = "JETP Lett.",
    volume = "20",
    pages = "194--195",
    year = "1974"
}

@article{vanBeest:2023dbu,
    author = "van Beest, Marieke and Boyle Smith, Philip and Delmastro, Diego and Komargodski, Zohar and Tong, David",
    title = "{Monopoles, scattering, and generalized symmetries}",
    eprint = "2306.07318",
    archivePrefix = "arXiv",
    primaryClass = "hep-th",
    doi = "10.1007/JHEP03(2025)014",
    journal = "JHEP",
    volume = "03",
    pages = "014",
    year = "2025"
}

@article{Brennan:2023tae,
    author = "Brennan, T. Daniel",
    title = "{A new solution to the Callan Rubakov effect}",
    eprint = "2309.00680",
    archivePrefix = "arXiv",
    primaryClass = "hep-th",
    doi = "10.1007/JHEP11(2024)170",
    journal = "JHEP",
    volume = "11",
    pages = "170",
    year = "2024"
}

@article{Csaki:2024ajo,
    author = "Cs{\'a}ki, Csaba and Ovadia, Rotem and Telem, Ofri and Terning, John and Yankielowicz, Shimon",
    title = "{Abelian instantons and monopole scattering}",
    eprint = "2406.13738",
    archivePrefix = "arXiv",
    primaryClass = "hep-th",
    doi = "10.1007/JHEP11(2024)165",
    journal = "JHEP",
    volume = "11",
    pages = "165",
    year = "2024"
}

@article{Loladze:2024ayk,
    author = "Loladze, Vazha and Okui, Takemichi",
    title = "{Monopole-Fermion Scattering and the Solution to the Semiton{\textendash}Unitarity Puzzle}",
    eprint = "2408.04577",
    archivePrefix = "arXiv",
    primaryClass = "hep-th",
    reportNumber = "KEK-TH-2644",
    doi = "10.1103/PhysRevLett.134.051602",
    journal = "Phys. Rev. Lett.",
    volume = "134",
    number = "5",
    pages = "051602",
    year = "2025"
}

@article{Hamada:2026jgj,
    author = "Hamada, Yuta",
    title = "{A Rotor-Dressed Semiton State in a Monopole--Fermion Model}",
    eprint = "2608.18345",
    archivePrefix = "arXiv",
    primaryClass = "hep-th",
    reportNumber = "KEK-TH-2862, RIKEN-iTHEMS-Report-26",
    month = "8",
    year = "2026"
}

@article{Hamada:2022eiv,
    author = "Hamada, Yuta and Kitahara, Teppei and Sato, Yoshiki",
    title = "{Monopole-fermion scattering and varying Fock space}",
    eprint = "2208.01052",
    archivePrefix = "arXiv",
    primaryClass = "hep-th",
    reportNumber = "KEK-TH-2423, YITP-22-44, TU-1156",
    doi = "10.1007/JHEP11(2022)116",
    journal = "JHEP",
    volume = "11",
    pages = "116",
    year = "2022"
}

@article{Loladze:2025jsq,
    author = "Loladze, Vazha and Okui, Takemichi and Tong, David",
    title = "{Dynamics of the fermion-rotor system}",
    eprint = "2508.21059",
    archivePrefix = "arXiv",
    primaryClass = "hep-th",
    doi = "10.1007/JHEP01(2026)052",
    journal = "JHEP",
    volume = "01",
    pages = "052",
    year = "2026"
}

@article{Polchinski:1984uw,
    author = "Polchinski, Joseph",
    title = "{Monopole Catalysis: The Fermion Rotor System}",
    reportNumber = "HUTP-84-A005",
    doi = "10.1016/0550-3213(84)90398-5",
    journal = "Nucl. Phys. B",
    volume = "242",
    pages = "345--363",
    year = "1984"
}

@article{vanBeest:2023mbs,
    author = "van Beest, Marieke and Boyle Smith, Philip and Delmastro, Diego and Mouland, Rishi and Tong, David",
    title = "{Fermion-monopole scattering in the Standard Model}",
    eprint = "2312.17746",
    archivePrefix = "arXiv",
    primaryClass = "hep-th",
    doi = "10.1007/JHEP08(2024)004",
    journal = "JHEP",
    volume = "08",
    pages = "004",
    year = "2024"
}

@article{Bogojevic:2024xtx,
    author = "Bogojevic, S. and Burgess, C. P.",
    title = "{On the EFT of dyon-monopole catalysis}",
    eprint = "2407.20146",
    archivePrefix = "arXiv",
    primaryClass = "hep-th",
    doi = "10.1007/JHEP12(2024)011",
    journal = "JHEP",
    volume = "12",
    pages = "011",
    year = "2024"
}

@article{Callan:1982au,
    author = "Callan, Jr., Curtis G.",
    title = "{Dyon-Fermion Dynamics}",
    reportNumber = "Print-82-0476 (PRINCETON)",
    doi = "10.1103/PhysRevD.26.2058",
    journal = "Phys. Rev. D",
    volume = "26",
    pages = "2058--2068",
    year = "1982"
}

@article{Callan:1982ah,
    author = "Callan, Jr., Curtis G.",
    title = "{Disappearing Dyons}",
    reportNumber = "Print-82-0006 (PRINCETON)",
    doi = "10.1103/PhysRevD.25.2141",
    journal = "Phys. Rev. D",
    volume = "25",
    pages = "2141",
    year = "1982"
}

@article{Koundouros:2026rnb,
    author = "Koundouros, George and Tong, David",
    title = "{Fermions Scattering Off Non-Abelian Rotors}",
    eprint = "2610.31780",
    archivePrefix = "arXiv",
    primaryClass = "hep-th",
    month = "10",
    year = "2026"
}

@article{Ohmori:2026tip,
    author = "Ohmori, Kantaro and Watanabe, Masataka and Wei, Pengcheng and Zheng, Yunqin",
    title = "{Intertwining Defects and Fermion-Boundary Scattering from TQFT}",
    eprint = "2610.31737",
    archivePrefix = "arXiv",
    primaryClass = "hep-th",
    reportNumber = "RIKEN-iTHEMS-Report-26",
    month = "10",
    year = "2026"
}

@article{Arias-Tamargo:2026kbv,
    author = "Arias-Tamargo, Guillermo and Boyle Smith, Philip and Moulan, Rishi and Vel{\'a}squez Cotini Hutt, Max",
    title = "{Twisted scattering from Chern-Simons theory}",
    eprint = "2610.30232",
    archivePrefix = "arXiv",
    primaryClass = "hep-th",
    reportNumber = "IFT-UAM/CSIC-26-155, Imperial-TP-2026-RM-1",
    month = "10",
    year = "2026"
}

@article{Sarma:2026bqi,
    author = "Sarma, Abhijat and Xu, Cenke and Wang, Chong",
    title = "{Field Theory of the Gutzwiller Projection}",
    eprint = "2610.27050",
    archivePrefix = "arXiv",
    primaryClass = "cond-mat.str-el",
    month = "10",
    year = "2026"
}

@article{Craig:2026rdf,
    author = "Craig, Nathaniel and Sehayek, Dan",
    title = "{Monopole Catalysis from Standard Model Anomalies}",
    eprint = "2610.07150",
    archivePrefix = "arXiv",
    primaryClass = "hep-ph",
    month = "10",
    year = "2026"
}

@article{Harder:2026csj,
    author = "Harder, Sven and Jacobson, Theodore and Sun, Zhengdi",
    title = "{Tilts from 2-Groups}",
    eprint = "2608.04248",
    archivePrefix = "arXiv",
    primaryClass = "hep-th",
    month = "8",
    year = "2026"
}

@article{Lu:2026itw,
    author = "Lu, Zhiyao and Shao, Shu-Heng",
    title = "{Fermionic Villain model with exact lattice chiral symmetries}",
    eprint = "2608.02728",
    archivePrefix = "arXiv",
    primaryClass = "hep-th",
    reportNumber = "MIT-CTP/6081",
    month = "8",
    year = "2026"
}

@article{Zakharov:2026nly,
    author = "Zakharov, V. A. and Ueda, Atsushi and Verstraete, Frank and Beenakker, C. W. J.",
    title = "{Symmetric mass generation of interacting chiral fermions on a one-dimensional lattice without fermion doubling}",
    eprint = "2606.24713",
    archivePrefix = "arXiv",
    primaryClass = "hep-th",
    doi = "10.1103/2v9h-25qs",
    journal = "Phys. Rev. Res.",
    volume = "8",
    number = "4",
    pages = "043009",
    year = "2026"
}

@article{Freivogel:2026ujn,
    author = "Freivogel, Ben and Fumagalli, Alessandro and Toma{\v{s}}evi{\'c}, Marija",
    title = "{How traversable is a traversable wormhole?}",
    eprint = "2606.12528",
    archivePrefix = "arXiv",
    primaryClass = "hep-th",
    reportNumber = "CERN-TH-2026-117",
    month = "6",
    year = "2026"
}

@article{Delgado:2026lwj,
    author = "Delgado, Antonio and Koren, Seth",
    title = "{Quark-lepton color-flavor unification}",
    eprint = "2605.30413",
    archivePrefix = "arXiv",
    primaryClass = "hep-ph",
    doi = "10.1103/9h7r-2zpr",
    journal = "Phys. Rev. D",
    volume = "114",
    number = "7",
    pages = "075021",
    year = "2026"
}

@article{Wei:2026fsn,
    author = "Wei, Pengcheng and Zheng, Yunqin",
    title = "{Non-invertible Symmetries in Weyl Fermions, and Applications to Fermion-Boundary Scattering Problem}",
    eprint = "2605.19363",
    archivePrefix = "arXiv",
    primaryClass = "hep-th",
    month = "5",
    year = "2026"
}

@article{Copetti:2026ncv,
    author = "Copetti, Christian",
    title = "{When Symmetries Twist: Anomaly Inflow on Monodromy Defects}",
    eprint = "2605.16482",
    archivePrefix = "arXiv",
    primaryClass = "hep-th",
    month = "5",
    year = "2026"
}

@article{Antinucci:2026uuh,
    author = "Antinucci, Andrea and Copetti, Christian and Galati, Giovanni and Rizi, Giovanni",
    title = "{A Twist on Scattering from Defect Anomalies}",
    eprint = "2605.13961",
    archivePrefix = "arXiv",
    primaryClass = "hep-th",
    month = "5",
    year = "2026"
}

@article{Arias-Tamargo:2026urw,
    author = "Arias-Tamargo, Guillermo and Boyle Smith, Philip and Mouland, Rishi and Vel{\'a}squez Cotini Hutt, Maxwell L.",
    title = "{Non-Invertible Symmetries and Boundaries for Two-Dimensional Fermions}",
    eprint = "2605.13952",
    archivePrefix = "arXiv",
    primaryClass = "hep-th",
    month = "5",
    year = "2026"
}

@article{Tizzano:2026rgr,
    author = "Tizzano, Luigi",
    title = "{Comments on Symmetry Operators, Asymptotic Charges and Soft Theorems}",
    eprint = "2604.06088",
    archivePrefix = "arXiv",
    primaryClass = "hep-th",
    reportNumber = "CERN-TH-2026-083",
    month = "4",
    year = "2026"
}

@article{Choi:2026oqz,
    author = "Choi, Gongjun and Hong, Sungwoo and Koren, Seth",
    title = "{Global Structure, Non-Invertible PQ Symmetry, and the DFSZ Domain Wall Problem}",
    eprint = "2603.26867",
    archivePrefix = "arXiv",
    primaryClass = "hep-ph",
    month = "3",
    year = "2026"
}

@article{Tachikawa:2026cxd,
    author = "Tachikawa, Yuji and Tsuji, Keita and Watanabe, Masataka",
    title = "{What happens to wavepackets of fermions when scattered by the Maldacena-Ludwig wall?}",
    eprint = "2603.25508",
    archivePrefix = "arXiv",
    primaryClass = "hep-th",
    doi = "10.1007/JHEP10(2026)140",
    journal = "JHEP",
    volume = "10",
    pages = "140",
    year = "2026"
}

@article{Guo:2026mcc,
    author = "Guo, Hengyuan and Evslin, Jarah and Bolognesi, Stefano",
    title = {{(De-)Exciting the third P{\"o}schl-Teller kink}},
    eprint = "2603.12590",
    archivePrefix = "arXiv",
    primaryClass = "hep-th",
    doi = "10.1007/JHEP09(2026)152",
    journal = "JHEP",
    volume = "09",
    pages = "152",
    year = "2026"
}

@article{Kaidi:2026urc,
    author = "Kaidi, Justin",
    title = "{Introduction to Generalized Symmetries}",
    eprint = "2603.08798",
    archivePrefix = "arXiv",
    primaryClass = "hep-th",
    month = "3",
    year = "2026"
}

@article{Bartsch:2026wqq,
    author = "Bartsch, Thomas and Gai, Yuhan and Schafer-Nameki, Sakura",
    title = "{Beyond Wigner: Non-Invertible Symmetries Preserve Probabilities}",
    eprint = "2602.07110",
    archivePrefix = "arXiv",
    primaryClass = "quant-ph",
    month = "2",
    year = "2026"
}

@article{Wei:2025zyd,
    author = "Wei, Pengcheng and Zheng, Yunqin",
    title = "{On the Absence of Symmetric Simple Conformal Boundary Conditions}",
    eprint = "2512.23976",
    archivePrefix = "arXiv",
    primaryClass = "hep-th",
    month = "12",
    year = "2025"
}

@article{Bah:2025zzk,
    author = "Bah, Ibrahima and Razamat, Shlomo S. and Shemesh, Michal and Tillim, Hannah",
    title = "{Global symmetries: locality, unitarity, and regularity}",
    eprint = "2511.11343",
    archivePrefix = "arXiv",
    primaryClass = "hep-th",
    month = "11",
    year = "2025"
}

@article{Ueda:2025ecm,
    author = "Ueda, Atsushi and Linden, Vic Vander and De Vos, Boris and Lootens, Laurens and Haegeman, Jutho and Fendley, Paul and Verstraete, Frank",
    title = "{Perfect particle transmission through duality defects}",
    eprint = "2510.26780",
    archivePrefix = "arXiv",
    primaryClass = "hep-th",
    doi = "10.1038/s41567-026-03390-5",
    journal = "Nature Phys.",
    volume = "22",
    number = "10",
    pages = "1684--1690",
    year = "2026"
}

@article{Hong:2025qbw,
    author = "Hong, Sungwoo and Kim, Hyungyu and Lee, Sung Mook and Seo, Dongmin",
    title = "{Multi-instantons, multi-axions, and non-invertible symmetries in 4d QFT}",
    eprint = "2510.18404",
    archivePrefix = "arXiv",
    primaryClass = "hep-th",
    reportNumber = "CERN-TH-2025-204",
    doi = "10.1007/JHEP03(2026)204",
    journal = "JHEP",
    volume = "03",
    pages = "204",
    year = "2026"
}

@article{Choi:2025vxr,
    author = "Choi, Gongjun and Gherghetta, Tony and Terning, John",
    title = "{Noninvertible chiral symmetry and axions under electromagnetic duality}",
    eprint = "2509.14395",
    archivePrefix = "arXiv",
    primaryClass = "hep-th",
    reportNumber = "FTPI-MINN-25-12, UMN-TH-4509/25",
    doi = "10.1103/vdcp-k462",
    journal = "Phys. Rev. D",
    volume = "112",
    number = "9",
    pages = "095023",
    year = "2025"
}

@phdthesis{Derda:2025flq,
    author = "Derda, Maria Dominika",
    title = "{Soft Theorems from Spontaneous Symmetry Breaking}",
    doi = "10.7907/0erh-pe17",
    school = "Caltech",
    year = "2025"
}

@article{Berean-Dutcher:2025ohp,
    author = "Berean-Dutcher, Jonah and Derda, Maria and Parra-Martinez, Julio",
    title = "{Soft theorems from higher symmetries}",
    eprint = "2505.03566",
    archivePrefix = "arXiv",
    primaryClass = "hep-th",
    reportNumber = "CALT-TH 2025-013",
    doi = "10.1007/JHEP03(2026)193",
    journal = "JHEP",
    volume = "03",
    pages = "193",
    year = "2026"
}

@article{Lu:2025rwd,
    author = "Lu, Da-Chuan and Xu, Fu and You, Yi-Zhuang",
    title = "{Strange correlator and string order parameter for non-invertible symmetry protected topological phases in 1+1d}",
    eprint = "2505.00673",
    archivePrefix = "arXiv",
    primaryClass = "cond-mat.str-el",
    month = "5",
    year = "2025"
}

@article{Candela:2025gwp,
    author = "Candela, Pablo M. and Khoze, Valentin V. and Turner, Jessica",
    title = "{Monopoles at future neutrino detectors}",
    eprint = "2504.14918",
    archivePrefix = "arXiv",
    primaryClass = "hep-ph",
    reportNumber = "IPPP/25/20",
    doi = "10.1007/JHEP07(2025)034",
    journal = "JHEP",
    volume = "07",
    pages = "034",
    year = "2025"
}

@article{Shimamori:2025ntq,
    author = "Shimamori, Soichiro and Yamaguchi, Satoshi",
    title = "{Boundary scattering and non-invertible symmetries in 1 + 1 dimensions}",
    eprint = "2504.08375",
    archivePrefix = "arXiv",
    primaryClass = "hep-th",
    reportNumber = "OU-HET 1270",
    doi = "10.1007/JHEP02(2026)088",
    journal = "JHEP",
    volume = "02",
    pages = "088",
    year = "2026"
}

@article{Wen:2025thg,
    author = "Wen, Rui",
    title = "{Topological Holography for 2+1-D Gapped and Gapless Phases with Generalized Symmetries}",
    eprint = "2503.13685",
    archivePrefix = "arXiv",
    primaryClass = "hep-th",
    month = "3",
    year = "2025"
}

@article{Xu:2025hfs,
    author = "Xu, Ling-Xiao",
    title = "{Staggered Fermions with Chiral Anomaly Cancellation}",
    eprint = "2501.10837",
    archivePrefix = "arXiv",
    primaryClass = "hep-lat",
    month = "1",
    year = "2025"
}

@phdthesis{RiedelGarding:2025vqd,
    author = "Riedel G{\r{a}}rding, Elias",
    title = "{Aspects of generalised symmetries of four-dimensional field theories}",
    school = "Uppsala University, Disciplinary Domain of Science and Technology, Mathematics and Computer Science, Department of Mathematics.",
    year = "2025"
}

@phdthesis{ihojin:2025pjj,
    author = "Hojin Lee",
    title = "{Classical Observables from Quantum Field Theory: From Scattering Amplitudes to Binary Dynamics}",
    school = "Seoul Natl. U.",
    year = "2025"
}

@phdthesis{Platschorre:2025byo,
    author = "Platschorre, Arthur",
    title = "{The QCD axion, generally}",
    doi = "10.5287/ora-ga0krpxzz",
    school = "Oxford University, University of Oxford",
    year = "2025"
}

@article{McCullough:2024evr,
    author = "McCullough, Matthew",
    title = "{In Pursuit of New Paradigms: TASI 2024}",
    eprint = "2412.15744",
    archivePrefix = "arXiv",
    primaryClass = "hep-ph",
    month = "12",
    year = "2024"
}

@article{Schafer-Nameki:2024wvw,
    author = "Schafer-Nameki, Sakura",
    title = "{Formal theory at ICHEP 2024}",
    eprint = "2412.21007",
    archivePrefix = "arXiv",
    primaryClass = "hep-ph",
    reportNumber = "Proceedings of ICHEP 2024, Prague",
    doi = "10.22323/1.476.0026",
    journal = "PoS",
    volume = "ICHEP2024",
    pages = "026",
    year = "2024"
}

@article{Delgado:2024pcv,
    author = "Delgado, Antonio and Koren, Seth",
    title = "{Non-invertible Peccei-Quinn symmetry, natural 2HDM alignment, and the visible axion}",
    eprint = "2412.05362",
    archivePrefix = "arXiv",
    primaryClass = "hep-ph",
    doi = "10.1007/JHEP02(2025)178",
    journal = "JHEP",
    volume = "02",
    pages = "178",
    year = "2025"
}

@article{Kristjansen:2024map,
    author = "Kristjansen, Charlotte and Zarembo, Konstantin",
    title = "{{\textquoteright}t Hooft loops in N=4 super-Yang-Mills}",
    eprint = "2412.01972",
    archivePrefix = "arXiv",
    primaryClass = "hep-th",
    doi = "10.1007/JHEP02(2025)179",
    journal = "JHEP",
    volume = "02",
    pages = "179",
    year = "2025"
}

@article{DelZotto:2024ngj,
    author = "Del Zotto, Michele and Dell'Acqua, Matteo and Riedel G{\r{a}}rding, Elias",
    title = "{The Higher Structure of Symmetries of Axion-Maxwell Theory}",
    eprint = "2411.09685",
    archivePrefix = "arXiv",
    primaryClass = "hep-th",
    doi = "10.1007/s00220-026-05671-9",
    journal = "Commun. Math. Phys.",
    volume = "407",
    number = "8",
    pages = "170",
    year = "2026"
}

@phdthesis{Rizi:2024gsj,
    author = "Rizi, Giovanni",
    title = "{Symmetries and their Holographic Aspects in Quantum Field Theory}",
    school = "SISSA, Trieste",
    year = "2024"
}

@article{Hook:2024vhf,
    author = "Hook, Anson and Ristow, Clayton",
    title = "{Dyonic bound states}",
    eprint = "2409.07549",
    archivePrefix = "arXiv",
    primaryClass = "hep-th",
    doi = "10.1007/JHEP03(2025)042",
    journal = "JHEP",
    volume = "03",
    pages = "042",
    year = "2025"
}

@article{Bharadwaj:2024gpj,
    author = "Bharadwaj, Sriram and Niro, Pierluigi and Roumpedakis, Konstantinos",
    title = "{Non-invertible defects on the worldsheet}",
    eprint = "2408.14556",
    archivePrefix = "arXiv",
    primaryClass = "hep-th",
    doi = "10.1007/JHEP03(2025)164",
    journal = "JHEP",
    volume = "03",
    pages = "164",
    year = "2025"
}

@article{Copetti:2024dcz,
    author = "Copetti, Christian and Cordova, Lucia and Komatsu, Shota",
    title = "{S-matrix bootstrap and non-invertible symmetries}",
    eprint = "2408.13132",
    archivePrefix = "arXiv",
    primaryClass = "hep-th",
    doi = "10.1007/JHEP03(2025)204",
    journal = "JHEP",
    volume = "03",
    pages = "204",
    year = "2025"
}

@article{Bhardwaj:2024ydc,
    author = "Bhardwaj, Lakshya and Inamura, Kansei and Tiwari, Apoorv",
    title = "{Fermionic non-invertible symmetries in (1+1)d: Gapped and gapless phases, transitions, and symmetry TFTs}",
    eprint = "2405.09754",
    archivePrefix = "arXiv",
    primaryClass = "hep-th",
    doi = "10.21468/SciPostPhys.18.6.194",
    journal = "SciPost Phys.",
    volume = "18",
    number = "6",
    pages = "194",
    year = "2025"
}

@article{Garner:2024tis,
    author = "Garner, Niklas and Paquette, Natalie M.",
    title = "{Scattering off of twistorial line defects}",
    eprint = "2408.11092",
    archivePrefix = "arXiv",
    primaryClass = "hep-th",
    doi = "10.1007/JHEP05(2025)228",
    journal = "JHEP",
    volume = "05",
    pages = "228",
    year = "2025"
}

@article{Copetti:2024onh,
    author = "Copetti, Christian",
    title = "{Defect charges, gapped boundary conditions, and the symmetry TFT}",
    eprint = "2408.01490",
    archivePrefix = "arXiv",
    primaryClass = "hep-th",
    doi = "10.1007/JHEP04(2026)055",
    journal = "JHEP",
    volume = "04",
    pages = "055",
    year = "2026"
}

@article{Koren:2024xof,
    author = "Koren, Seth and Martin, Adam",
    title = "{Fractionally charged particles at the energy frontier: The SM gauge group and one-form global symmetry}",
    eprint = "2406.17850",
    archivePrefix = "arXiv",
    primaryClass = "hep-ph",
    doi = "10.21468/SciPostPhys.18.1.004",
    journal = "SciPost Phys.",
    volume = "18",
    number = "1",
    pages = "004",
    year = "2025"
}

@article{Bolognesi:2024kkb,
    author = "Bolognesi, Stefano and Bucciotti, Bruno and Luzio, Andrea",
    title = "{Monopole-fermion scattering in a chiral gauge theory}",
    eprint = "2406.15552",
    archivePrefix = "arXiv",
    primaryClass = "hep-th",
    doi = "10.1103/PhysRevD.110.125017",
    journal = "Phys. Rev. D",
    volume = "110",
    number = "12",
    pages = "125017",
    year = "2024"
}

@phdthesis{Onder:2024vmb,
    author = "Onder, Kaan",
    title = "{Dynamics of Chiral Fermions}",
    doi = "10.17863/CAM.109064",
    school = "Cambridge U.",
    year = "2024"
}

@article{Khoze:2024hlb,
    author = "Khoze, Valentin V.",
    title = "{Monopoles and fermions in the Standard Model}",
    eprint = "2405.18689",
    archivePrefix = "arXiv",
    primaryClass = "hep-ph",
    reportNumber = "IPPP/24/VVK, IPPP/24/78",
    doi = "10.1007/JHEP09(2024)146",
    journal = "JHEP",
    volume = "09",
    pages = "146",
    year = "2024"
}

@article{Gutperle:2024vyp,
    author = "Gutperle, Michael and Li, Yan-Yan and Rathore, Dikshant and Roumpedakis, Konstantinos",
    title = "{Non-invertible symmetries in S$_{N}$ orbifold CFTs and holography}",
    eprint = "2405.15693",
    archivePrefix = "arXiv",
    primaryClass = "hep-th",
    doi = "10.1007/JHEP09(2024)110",
    journal = "JHEP",
    volume = "09",
    pages = "110",
    year = "2024"
}

@article{Zeng:2024tuq,
    author = "Zeng, Meng and Xu, Fu and Lu, Da-Chuan and You, Yi-Zhuang",
    title = "{Optical Conductivity in Symmetric Mass Generation Insulators}",
    eprint = "2405.05339",
    archivePrefix = "arXiv",
    primaryClass = "cond-mat.str-el",
    month = "5",
    year = "2024"
}

@article{Kan:2024fuu,
    author = "Kan, Naoto and Kawabata, Kohki and Wada, Hiroki",
    title = "{Symmetry fractionalization and duality defects in Maxwell theory}",
    eprint = "2404.14481",
    archivePrefix = "arXiv",
    primaryClass = "hep-th",
    reportNumber = "OU-HET-1232",
    doi = "10.1007/JHEP10(2024)238",
    journal = "JHEP",
    volume = "10",
    pages = "238",
    year = "2024"
}

@article{Li:2024nuo,
    author = "Li, Hao-Lin and Xu, Ling-Xiao",
    title = "{Understanding the SM gauge group from SMEFT}",
    eprint = "2404.04229",
    archivePrefix = "arXiv",
    primaryClass = "hep-ph",
    doi = "10.1007/JHEP07(2024)199",
    journal = "JHEP",
    volume = "07",
    pages = "199",
    year = "2024"
}

@phdthesis{Nagoya:2024gtq,
    author = "Nagoya, Yuta",
    title = "{Non-invertible duality defect and non-commutative fusion algebra}",
    doi = "10.18910/96386",
    school = "Osaka U.",
    year = "2024"
}

@article{Nardoni:2024sos,
    author = "Nardoni, Emily and Sacchi, Matteo and Sela, Orr and Zafrir, Gabi and Zheng, Yunqin",
    title = "{Dimensionally reducing generalized symmetries from (3+1)-dimensions}",
    eprint = "2403.15995",
    archivePrefix = "arXiv",
    primaryClass = "hep-th",
    doi = "10.1007/JHEP07(2024)110",
    journal = "JHEP",
    volume = "07",
    pages = "110",
    year = "2024"
}

@article{Copetti:2024rqj,
    author = "Copetti, Christian and Cordova, Lucia and Komatsu, Shota",
    title = "{Noninvertible Symmetries, Anomalies, and Scattering Amplitudes}",
    eprint = "2403.04835",
    archivePrefix = "arXiv",
    primaryClass = "hep-th",
    doi = "10.1103/PhysRevLett.133.181601",
    journal = "Phys. Rev. Lett.",
    volume = "133",
    number = "18",
    pages = "181601",
    year = "2024"
}

@article{Bhardwaj:2024qrf,
    author = "Bhardwaj, Lakshya and Pajer, Daniel and Schafer-Nameki, Sakura and Warman, Alison",
    title = "{Hasse diagrams for gapless SPT and SSB phases with non-invertible symmetries}",
    eprint = "2403.00905",
    archivePrefix = "arXiv",
    primaryClass = "cond-mat.str-el",
    doi = "10.21468/SciPostPhys.19.4.113",
    journal = "SciPost Phys.",
    volume = "19",
    number = "4",
    pages = "113",
    year = "2025"
}

@article{DelZotto:2024tae,
    author = "Del Zotto, Michele and Meynet, Shani Nadir and Moscrop, Robert",
    title = "{Remarks on geometric engineering, symmetry TFTs and anomalies}",
    eprint = "2402.18646",
    archivePrefix = "arXiv",
    primaryClass = "hep-th",
    doi = "10.1007/JHEP07(2024)220",
    journal = "JHEP",
    volume = "07",
    pages = "220",
    year = "2024"
}

@article{Cordova:2024ypu,
    author = "Cordova, Clay and Hong, Sungwoo and Koren, Seth",
    title = "{Noninvertible Peccei-Quinn Symmetry and the Massless Quark Solution to the Strong CP Problem}",
    eprint = "2402.12453",
    archivePrefix = "arXiv",
    primaryClass = "hep-ph",
    doi = "10.1103/PhysRevX.15.031011",
    journal = "Phys. Rev. X",
    volume = "15",
    number = "3",
    pages = "031011",
    year = "2025"
}

@phdthesis{Gould:2024yzt,
    author = "Gould, Dewi Sid William",
    title = "{Generalized Symmetries in String Theory Realizations of Quantum Field Theories}",
    doi = "10.5287/ora-bpjnrodnz",
    year = "2024"
}

@phdthesis{Choi:2024bcq,
    author = "Choi, Yichul",
    title = "{Generalized Symmetries in Quantum Field Theory and Particle Physics}",
    school = "SUNY, Stony Brook",
    year = "2024"
}

@phdthesis{Bogojevic:2024kch,
    author = "Bogojevic, Sara",
    title = "{Magnetic monopoles and dyons: The low-energy perspective}",
    school = "McMaster University",
    year = "2024"
}

@article{Bhardwaj:2023bbf,
    author = "Bhardwaj, Lakshya and Bottini, Lea E. and Pajer, Daniel and Schafer-Nameki, Sakura",
    title = "{The club sandwich: Gapless phases and phase transitions with non-invertible symmetries}",
    eprint = "2312.17322",
    archivePrefix = "arXiv",
    primaryClass = "hep-th",
    doi = "10.21468/SciPostPhys.18.5.156",
    journal = "SciPost Phys.",
    volume = "18",
    number = "5",
    pages = "156",
    year = "2025"
}

@article{Davighi:2023mzg,
    author = "Davighi, Joe and Lohitsiri, Nakarin and Poovuttikul, Napat",
    title = "{A non-perturbative mixed anomaly and fractional hydrodynamic transport}",
    eprint = "2311.18023",
    archivePrefix = "arXiv",
    primaryClass = "hep-th",
    reportNumber = "CERN-TH-2023-213",
    doi = "10.1007/JHEP03(2024)119",
    journal = "JHEP",
    volume = "03",
    pages = "119",
    year = "2024"
}

@article{Choi:2023vgk,
    author = "Choi, Yichul and Lu, Da-Chuan and Sun, Zhengdi",
    title = "{Self-duality under gauging a non-invertible symmetry}",
    eprint = "2310.19867",
    archivePrefix = "arXiv",
    primaryClass = "hep-th",
    reportNumber = "YITP-SB-2023-33",
    doi = "10.1007/JHEP01(2024)142",
    journal = "JHEP",
    volume = "01",
    pages = "142",
    year = "2024"
}

@article{Bhardwaj:2023idu,
    author = {Bhardwaj, Lakshya and Bottini, Lea E. and Pajer, Daniel and Sch{\"a}fer-Nameki, Sakura},
    title = "{Gapped phases with non-invertible symmetries: (1+1)d}",
    eprint = "2310.03784",
    archivePrefix = "arXiv",
    primaryClass = "hep-th",
    doi = "10.21468/SciPostPhys.18.1.032",
    journal = "SciPost Phys.",
    volume = "18",
    number = "1",
    pages = "032",
    year = "2025"
}

@article{Aharony:2023amq,
    author = "Aharony, Ofer and Cuomo, Gabriel and Komargodski, Zohar and Mezei, M{\'a}rk and Raviv-Moshe, Avia",
    title = "{Phases of Wilson lines: conformality and screening}",
    eprint = "2310.00045",
    archivePrefix = "arXiv",
    primaryClass = "hep-th",
    doi = "10.1007/JHEP12(2023)183",
    journal = "JHEP",
    volume = "12",
    pages = "183",
    year = "2023"
}

@phdthesis{Galati:2023yxy,
    author = "Galati, Giovanni",
    title = "{Aspects of (generalized) symmetries}",
    school = "SISSA, Italy, SISSA, Trieste",
    year = "2023"
}

@article{Nagoya:2023zky,
    author = "Nagoya, Yuta and Shimamori, Soichiro",
    title = "{Non-invertible duality defect and non-commutative fusion algebra}",
    eprint = "2309.05294",
    archivePrefix = "arXiv",
    primaryClass = "hep-th",
    reportNumber = "OU-HET-1202",
    doi = "10.1007/JHEP12(2023)062",
    journal = "JHEP",
    volume = "12",
    pages = "062",
    year = "2023"
}

@article{Cordova:2023her,
    author = "Cordova, Clay and Hong, Sungwoo and Wang, Lian-Tao",
    title = "{Axion domain walls, small instantons, and non-invertible symmetry breaking}",
    eprint = "2309.05636",
    archivePrefix = "arXiv",
    primaryClass = "hep-ph",
    doi = "10.1007/JHEP05(2024)325",
    journal = "JHEP",
    volume = "05",
    pages = "325",
    year = "2024"
}

@article{Antinucci:2023ezl,
    author = "Antinucci, Andrea and Benini, Francesco and Copetti, Christian and Galati, Giovanni and Rizi, Giovanni",
    title = "{Anomalies of non-invertible self-duality symmetries: fractionalization and gauging}",
    eprint = "2308.11707",
    archivePrefix = "arXiv",
    primaryClass = "hep-th",
    month = "8",
    year = "2023"
}

@article{Cordova:2023bja,
    author = "Cordova, Clay and Hsin, Po-Shen and Zhang, Carolyn",
    title = "{Anomalies of non-invertible symmetries in (3+1)d}",
    eprint = "2308.11706",
    archivePrefix = "arXiv",
    primaryClass = "hep-th",
    doi = "10.21468/SciPostPhys.17.5.131",
    journal = "SciPost Phys.",
    volume = "17",
    number = "5",
    pages = "131",
    year = "2024"
}

@article{Khoze:2023kiu,
    author = "Khoze, Valentin V.",
    title = "{Scattering amplitudes of fermions on monopoles}",
    eprint = "2308.09401",
    archivePrefix = "arXiv",
    primaryClass = "hep-th",
    reportNumber = "IPPP/23/XX, IPPP/23/87",
    doi = "10.1007/JHEP11(2023)214",
    journal = "JHEP",
    volume = "11",
    pages = "214",
    year = "2023"
}

@inproceedings{Shao:2023gho,
    author = "Shao, Shu-Heng",
    title = "{What's Done Cannot Be Undone: TASI Lectures on Non-Invertible Symmetries}",
    booktitle = "{Theoretical Advanced Study Institute in Elementary Particle Physics 2023}: {Aspects of Symmetry}",
    eprint = "2308.00747",
    archivePrefix = "arXiv",
    primaryClass = "hep-th",
    reportNumber = "YITP-SB-2023-19",
    month = "8",
    year = "2023"
}

@article{Sun:2023xxv,
    author = "Sun, Zhengdi and Zheng, Yunqin",
    title = "{When are duality defects group-theoretical?}",
    eprint = "2307.14428",
    archivePrefix = "arXiv",
    primaryClass = "hep-th",
    doi = "10.1007/JHEP10(2025)104",
    journal = "JHEP",
    volume = "10",
    pages = "104",
    year = "2025"
}

@article{Cordova:2023ent,
    author = "Cordova, Clay and Ohmori, Kantaro",
    title = "{Quantum duality in electromagnetism and the fine structure constant}",
    eprint = "2307.12927",
    archivePrefix = "arXiv",
    primaryClass = "hep-th",
    doi = "10.1103/PhysRevD.109.105019",
    journal = "Phys. Rev. D",
    volume = "109",
    number = "10",
    pages = "105019",
    year = "2024"
}

@article{Cvetic:2023pgm,
    author = {Cveti{\v{c}}, Mirjam and Heckman, Jonathan J. and H{\"u}bner, Max and Torres, Ethan},
    title = "{Generalized symmetries, gravity, and the swampland}",
    eprint = "2307.13027",
    archivePrefix = "arXiv",
    primaryClass = "hep-th",
    doi = "10.1103/PhysRevD.109.026012",
    journal = "Phys. Rev. D",
    volume = "109",
    number = "2",
    pages = "026012",
    year = "2024"
}

@article{Bhardwaj:2023kri,
    author = "Bhardwaj, Lakshya and Bottini, Lea E. and Fraser-Taliente, Ludovic and Gladden, Liam and Gould, Dewi S. W. and Platschorre, Arthur and Tillim, Hannah",
    title = "{Lectures on generalized symmetries}",
    eprint = "2307.07547",
    archivePrefix = "arXiv",
    primaryClass = "hep-th",
    doi = "10.1016/j.physrep.2023.11.002",
    journal = "Phys. Rept.",
    volume = "1051",
    pages = "1--87",
    year = "2024"
}

@article{Chen:2023czk,
    author = "Chen, Shi and Tanizaki, Yuya",
    title = "{Solitonic symmetry as non-invertible symmetry: cohomology theories with TQFT coefficients}",
    eprint = "2307.00939",
    archivePrefix = "arXiv",
    primaryClass = "hep-th",
    reportNumber = "YITP-23-59",
    month = "7",
    year = "2023"
}

@article{Chen:2023hmm,
    author = "Chen, Jiunn-Wei and Hsieh, Chang-Tse and Matsudo, Ryutaro",
    title = "{Boundary condition and reflection anomaly in $2+1$ dimensions}",
    eprint = "2306.10845",
    archivePrefix = "arXiv",
    primaryClass = "hep-th",
    doi = "10.21468/SciPostPhys.17.2.068",
    journal = "SciPost Phys.",
    volume = "17",
    number = "2",
    pages = "068",
    year = "2024"
}

@article{Garner:2023izn,
    author = "Garner, Niklas and Paquette, Natalie M.",
    title = "{Twistorial monopoles {\&} chiral algebras}",
    eprint = "2305.00049",
    archivePrefix = "arXiv",
    primaryClass = "hep-th",
    doi = "10.1007/JHEP08(2023)088",
    journal = "JHEP",
    volume = "08",
    pages = "088",
    year = "2023"
}

@article{Brennan:2023kpw,
    author = "Brennan, T. Daniel and Hong, Sungwoo and Wang, Lian-Tao",
    title = "{Coupling a Cosmic String to a TQFT}",
    eprint = "2302.00777",
    archivePrefix = "arXiv",
    primaryClass = "hep-ph",
    doi = "10.1007/JHEP03(2024)145",
    journal = "JHEP",
    volume = "03",
    pages = "145",
    year = "2024"
}

@article{Wiesiolek:2022oeb,
    author = "Wiesiolek, Weronika and Couvreur, Romain and Chernyak, Dmitry and Lootens, Laurens and Verstraete, Frank",
    title = "{What is the group of a quantum group? From $SL_q(2)$ to MPO representations of $SL(2)$}",
    eprint = "2202.06937",
    archivePrefix = "arXiv",
    primaryClass = "cond-mat.stat-mech",
    month = "2",
    year = "2022"
}

@article{Csaki:2020inw,
    author = "Csaki, Csaba and Hong, Sungwoo and Shirman, Yuri and Telem, Ofri and Terning, John and Waterbury, Michael",
    title = "{Scattering amplitudes for monopoles: pairwise little group and pairwise helicity}",
    eprint = "2009.14213",
    archivePrefix = "arXiv",
    primaryClass = "hep-th",
    doi = "10.1007/JHEP08(2021)029",
    journal = "JHEP",
    volume = "08",
    pages = "029",
    year = "2021"
}

@article{Csaki:2020yei,
    author = "Cs{\'a}ki, Csaba and Hong, Sungwoo and Shirman, Yuri and Telem, Ofri and Terning, John",
    title = "{Completing Multiparticle Representations of the Poincar{\'e} Group}",
    eprint = "2010.13794",
    archivePrefix = "arXiv",
    primaryClass = "hep-th",
    doi = "10.1103/PhysRevLett.127.041601",
    journal = "Phys. Rev. Lett.",
    volume = "127",
    number = "4",
    pages = "041601",
    year = "2021"
}

@article{Csaki:2021ozp,
    author = "Cs{\'a}ki, Csaba and Shirman, Yuri and Telem, Ofri and Terning, John",
    title = "{Pairwise Multiparticle States and the Monopole Unitarity Puzzle}",
    eprint = "2109.01145",
    archivePrefix = "arXiv",
    primaryClass = "hep-th",
    doi = "10.1103/PhysRevLett.129.181601",
    journal = "Phys. Rev. Lett.",
    volume = "129",
    number = "18",
    pages = "181601",
    year = "2022"
}

@article{Csaki:2022tvb,
    author = "Cs{\'a}ki, Csaba and Dong, Zi-Yu and Telem, Ofri and Terning, John and Yankielowicz, Shimon",
    title = "{Dressed vs. pairwise states, and the geometric phase of monopoles and charges}",
    eprint = "2209.03369",
    archivePrefix = "arXiv",
    primaryClass = "hep-th",
    doi = "10.1007/JHEP02(2023)211",
    journal = "JHEP",
    volume = "02",
    pages = "211",
    year = "2023"
}

@article{Csaki:2022ebw,
    author = "Csaki, Csaba and Telem, Ofri and Terning, John",
    title = "{Partially celestial states and their scattering amplitudes}",
    eprint = "2212.08672",
    archivePrefix = "arXiv",
    primaryClass = "hep-th",
    doi = "10.1103/PhysRevD.109.105020",
    journal = "Phys. Rev. D",
    volume = "109",
    number = "10",
    pages = "105020",
    year = "2024"
}

@article{Maldacena:1995pq,
    author = "Maldacena, Juan Martin and Ludwig, A. W. W.",
    title = "{Majorana fermions, exact mapping between quantum impurity fixed points with four bulk fermion species, and solution of the 'unitarity puzzle'}",
    eprint = "cond-mat/9502109",
    archivePrefix = "arXiv",
    doi = "10.1016/S0550-3213(97)00596-8",
    journal = "Nucl. Phys. B",
    volume = "506",
    pages = "565--588",
    year = "1997"
}

@article{Rubakov:1981rg,
  author  = "Rubakov, V. A.",
  title   = "{Superheavy Magnetic Monopoles and Proton Decay}",
  journal = "JETP Lett.",
  volume  = "33",
  pages   = "644--646",
  year    = "1981",
  note    = "[Pisma Zh. Eksp. Teor. Fiz. 33 (1981), 658--660]"
}

@article{Rubakov:1982fp,
  author  = "Rubakov, V. A.",
  title   = "{Adler-Bell-Jackiw Anomaly and Fermion Number Breaking
             in the Presence of a Magnetic Monopole}",
  journal = "Nucl. Phys. B",
  volume  = "203",
  pages   = "311--348",
  year    = "1982",
  doi     = "10.1016/0550-3213(82)90034-7"
}

@article{tHooft:1976snw,
  title = {Computation of the {Quantum} {Effects} {Due} to a {Four}-{Dimensional} {Pseudoparticle}},
  volume = {14},
  copyright = {http://link.aps.org/licenses/aps-default-license},
  issn = {0556-2821},
  url = {https://link.aps.org/doi/10.1103/PhysRevD.14.3432},
  doi = {10.1103/PhysRevD.14.3432},
  language = {en},
  number = {12},
  urldate = {2025-03-27},
  journal = {Physical Review D},
  author = {'t Hooft, Gerard},
  year = {1976},
  pages = {3432--3450},
}

@article{Cordova:2026dtw,
    author = "C{\'o}rdova, Clay and Garc{\'\i}a-Sep{\'u}lveda, Diego and Wang, Lian-Tao and Wang, Yen-Chieh",
    title = "{Monopole-Fermion Scattering from Twisted Conformal Boundary States}",
    eprint = "2610.40779",
    archivePrefix = "arXiv",
    primaryClass = "hep-th",
    month = "10",
    year = "2026"
}

@article{Lee:1997vp,
    author = "Lee, Ki-Myeong and Yi, Piljin",
    title = "{Monopoles and instantons on partially compactified D-branes}",
    eprint = "hep-th/9702107",
    archivePrefix = "arXiv",
    reportNumber = "CU-TP-817",
    doi = "10.1103/PhysRevD.56.3711",
    journal = "Phys. Rev. D",
    volume = "56",
    pages = "3711--3717",
    year = "1997"
}

@article{Cordova:2022ieu,
  title = {Noninvertible {Chiral} {Symmetry} and {Exponential} {Hierarchies}},
  volume = {13},
  url = {http://arxiv.org/abs/2205.06243},
  doi = {10.1103/PhysRevX.13.011034},
  number = {1},
  urldate = {2024-12-15},
  journal = {Phys. Rev. X},
  publisher = {arXiv},
  author = {Cordova, Clay and Ohmori, Kantaro},
  month = jan,
  year = {2023},
  pages = {011034},
}

@article{Kraan:1998pm,
    author = "Kraan, Thomas C. and van Baal, Pierre",
    title = "{Periodic instantons with nontrivial holonomy}",
    eprint = "hep-th/9805168",
    archivePrefix = "arXiv",
    reportNumber = "INLO-PUB-5-98",
    doi = "10.1016/S0550-3213(98)00590-2",
    journal = "Nucl. Phys. B",
    volume = "533",
    pages = "627--659",
    year = "1998"
}

@article{Harrington:1978ve,
    author = "Harrington, Barry J. and Shepard, Harvey K.",
    title = "{Periodic Euclidean Solutions and the Finite Temperature Yang-Mills Gas}",
    reportNumber = "Print-77-0685 Rev. (NEW HAMPSHIRE), PRINT-77-0685 (NEW-HAMPSHIRE)",
    doi = "10.1103/PhysRevD.17.2122",
    journal = "Phys. Rev. D",
    volume = "17",
    pages = "2122",
    year = "1978"
}

@article{Heidenreich:2023pbi,
  title = {Non-standard axion electrodynamics and the dual {Witten} effect},
  volume = {01},
  url = {http://arxiv.org/abs/2309.07951},
  doi = {10.1007/JHEP01(2024)120},
  urldate = {2025-07-16},
  journal = {JHEP},
  publisher = {arXiv},
  author = {Heidenreich, Ben and McNamara, Jacob and Reece, Matthew},
  month = jan,
  year = {2024},
  pages = {120},
}

@article{Unsal:2008ch,
    author = "Unsal, Mithat and Yaffe, Laurence G.",
    title = "{Center-stabilized Yang-Mills theory: Confinement and large N volume independence}",
    eprint = "0803.0344",
    archivePrefix = "arXiv",
    primaryClass = "hep-th",
    reportNumber = "SLAC-PUB-13144, NSF-KITP-08-16",
    doi = "10.1103/PhysRevD.78.065035",
    journal = "Phys. Rev. D",
    volume = "78",
    pages = "065035",
    year = "2008"
}

@article{Unsal:2007jx,
    author = "Unsal, Mithat",
    title = "{Magnetic bion condensation: A New mechanism of confinement and mass gap in four dimensions}",
    eprint = "0709.3269",
    archivePrefix = "arXiv",
    primaryClass = "hep-th",
    reportNumber = "SLAC-PUB-12825",
    doi = "10.1103/PhysRevD.80.065001",
    journal = "Phys. Rev. D",
    volume = "80",
    pages = "065001",
    year = "2009"
}

@article{Unsal:2007vu,
    author = "Unsal, Mithat",
    title = "{Abelian duality, confinement, and chiral symmetry breaking in QCD(adj)}",
    eprint = "0708.1772",
    archivePrefix = "arXiv",
    primaryClass = "hep-th",
    reportNumber = "SLAC-PUB-12726",
    doi = "10.1103/PhysRevLett.100.032005",
    journal = "Phys. Rev. Lett.",
    volume = "100",
    pages = "032005",
    year = "2008"
}

@article{Poppitz:2012sw,
    author = {Poppitz, Erich and Sch{\"a}fer, Thomas and Unsal, Mithat},
    title = "{Continuity, Deconfinement, and (Super) Yang-Mills Theory}",
    eprint = "1205.0290",
    archivePrefix = "arXiv",
    primaryClass = "hep-th",
    doi = "10.1007/JHEP10(2012)115",
    journal = "JHEP",
    volume = "10",
    pages = "115",
    year = "2012"
}

@article{Poppitz:2008hr,
    author = "Poppitz, Erich and Unsal, Mithat",
    title = "{Index theorem for topological excitations on R**3 x S**1 and Chern-Simons theory}",
    eprint = "0812.2085",
    archivePrefix = "arXiv",
    primaryClass = "hep-th",
    reportNumber = "SLAC-PUB-13488",
    doi = "10.1088/1126-6708/2009/03/027",
    journal = "JHEP",
    volume = "03",
    pages = "027",
    year = "2009"
}

@article{Poppitz:2021cxe,
    author = "Poppitz, Erich",
    title = "{Notes on Confinement on R3 {\texttimes} S1: From Yang{\textendash}Mills, Super-Yang{\textendash}Mills, and QCD (adj) to QCD(F)}",
    eprint = "2111.10423",
    archivePrefix = "arXiv",
    primaryClass = "hep-th",
    doi = "10.3390/sym14010180",
    journal = "Symmetry",
    volume = "14",
    number = "1",
    pages = "180",
    year = "2022"
}

@article{Geng:2026xob,
    author = "Geng, Hao and Wang, Zekai",
    title = "{Fermion$\text{-}$Monopole Scattering: A Unified Perspective}",
    eprint = "2611.07001",
    archivePrefix = "arXiv",
    primaryClass = "hep-th",
    month = "11",
    year = "2026"
}

@article{Khoze:2026ueo,
    author = "Khoze, Valentin V.",
    title = "{Monopole catalysis with massive fermions: the fate of the twisted sector}",
    eprint = "2611.17253",
    archivePrefix = "arXiv",
    primaryClass = "hep-ph",
    reportNumber = "IPPP/26/82",
    month = "11",
    year = "2026"
}

@article{Tong:2026apr,
    author = "Tong, David",
    title = "{What Comes Out Of Monopole-Fermion Scattering?}",
    eprint = "2611.17416",
    archivePrefix = "arXiv",
    primaryClass = "hep-th",
    month = "11",
    year = "2026"
}

@article{OBrien:2026bje,
    author = "O'Brien, Oliver and Ueda, Atsushi and Granet, Etienne and Dreyer, Henrik and Verstraete, Frank",
    title = "{Monopoles, Scattering and Generalized Symmetries on a Quantum Computer}",
    eprint = "2611.07960",
    archivePrefix = "arXiv",
    primaryClass = "quant-ph",
    month = "11",
    year = "2026"
}

@article{Csaki:2026pyv,
    author = "Cs{\'a}ki, Csaba and Kiriliuk, Larissa and Liu, Zhihan and Ovadia, Rotem",
    title = "{Bring Your Own Instanton: Monopole Catalysis from Sourced SU(2) Instantons}",
    eprint = "2611.28208",
    archivePrefix = "arXiv",
    primaryClass = "hep-th",
    month = "11",
    year = "2026"
}

@article{callan_monopole_nodate,
  title = {Monopole {Catalysis} {S}-{Matrix}},
  author = {Callan, Curtis G.},
}

\end{document}